\documentclass[12pt, a4paper]{article}
\pdfoutput=1
\usepackage{amsmath}
\usepackage{amssymb}
\usepackage{amsfonts}

\usepackage[font=small,labelfont=bf,labelsep=period]{caption}

\usepackage{graphicx}
\usepackage{color}

\newcommand{\fslash}[1]{\slash\hspace{-7pt}#1}

\usepackage[square,numbers,compress]{natbib}

\usepackage{hyperref}

\hypersetup{
	colorlinks=true,
	linkcolor=blue,
	linktocpage=true,
	citecolor=bvC,
    urlcolor=ao,
	pdftitle={RR-Photons: a point!}}

\newcommand{\vol}{{\mathcal V}}

\newcommand{\sgn}{{\mathrm{sgn}}}
\newcommand{\one}{{1\hspace{-3.2pt}\mathrm I}}

\newcommand{\tr}{\mathrm{Tr}}
\newcommand{\ap}{{\alpha^\prime}}

\newcommand{\vev}[1]{\langle#1\rangle}

\newcommand{\ol}[1]{\overline #1}

\newcommand{\im}{{\Im m}}
\newcommand{\re}{{\Re e}}
\newcommand{\ab}{{(\alpha\beta)}}
\newcommand{\str}{\mathrm{STr}}
\newcommand{\tz}{{T^6/\mathbb Z_4}}
\newcommand{\gs}{{g_s}}
\newcommand{\go}{{g_o}}
\newcommand{\Mp}{{M_P}}

\newcommand{\be}{\begin{equation}}
\newcommand{\ee}{\end{equation}}

\newcommand{\ket}[1]{|#1\rangle}

\usepackage{xcolor}
\definecolor{bvC}{rgb}{0.55, 0.0, 0.55}
\definecolor{maldive}{rgb}{.28,.82,.52}
\definecolor{brown}{HTML}{792500}
\definecolor{pine}{HTML}{008B72}
\definecolor{mygreen}{rgb}{0.4, 0.69, 0.2}
\definecolor{red2}{rgb}{0.59, 0.0, 0.09}
\definecolor{lg}{rgb}{0.5, 0.5, 0.5}
\definecolor{bvC}{rgb}{0.55, 0.0, 0.55}
\definecolor{ao}{rgb}{0.0, 0.5, 0.0}

\definecolor{brightgreen}{rgb}{0.4, 1.0, 0.0}

\newcommand{\ie}{{\em i.e.} }
\newcommand{\eg}{{\em e.g.} }
\newcommand{\cf}{{\em cf.} }

\counterwithin{equation}{section}

\begin{document}

\thispagestyle{empty}

\rightline{}

\begin{center}
{\huge {\bf RR-Photons: \textit{\`a point!}}\\[12pt]}
\bigskip
\bigskip

{\bf Jonathan Steiner}\footnote{\href{mailto:steiner@thphys.uni-heidelberg.de}{steiner@thphys.uni-heidelberg.de}}

\bigskip
\vspace{0.2cm}
{\it Institute for Theoretical Physics, Heidelberg University,\\ Philosophenweg 19, 69120 Heidelberg, Germany }\\[5pt]

\bigskip
\bigskip
\end{center}

\begin{center}
\begin{minipage}[h]{15.0cm} 
This article investigates the kinetic mixing between (Ramond-Ramond) closed string and open string $U(1)$s by performing string amplitude computations. The focus lies on fractional D3-branes at point-like singularities in the $T^6/\mathbb Z_4$ orbifold. A correction to the gauge kinetic function involving brane scalars and complex-structure moduli is found, which upon SUSY breaking can indeed induce the above mentioned kinetic mixing. Interestingly, the involved states can be sequestered from each other. The result passes two consistency checks. Finally, implications for phenomenology are discussed.
\end{minipage}
\end{center}

\newpage

%----------------------------------------------------------------------%
%  Resetting of counters                                               %
%----------------------------------------------------------------------%
%\setcounter{page}{1}
\pagestyle{plain}
\renewcommand{\thefootnote}{\arabic{footnote}}
\setcounter{footnote}{0}
%----------------------------------------------------------------------%
%  Paper begins                                                        %
%----------------------------------------------------------------------%

%\renewcommand{\baselinestretch}{1.5}

%%%%%%%%%%%%%%%%%%%%%%%%%%%%%%%%%%%%%%%%%%%%%%%%%%%

\tableofcontents

\section{Introduction}
\label{sec:introduction}

The large number of low energy effective field theories (EFTs) derived from string theory (ST), according to \cite{Taylor:2015xtz} as many as $10^{272^\prime000}$, makes extracting precise predictions from one specific model somewhat meaningless.
It is much more reasonable to study specific examples in the hope of identifying generic features, \eg by analysing additional light states not included in the standard model (SM). The prime example of this philosophy is the string theory \textit{Axiverse} \cite{Conlon:2006tq,Svrcek:2006yi,Arvanitaki:2009fg,Acharya:2010zx,Cicoli:2012sz}: In the F-theory/IIB orientifold corner of the landscape the Kaluza-Klein (KK) reduction of the Ramond-Ramond (RR) four-form $C_{(4)}$ on four-cycles leads to scalars which, up to non-perturbative corrections, remain massless due to a shift symmetry inherited from the parent higher form field.
Reducing the same $C_{(4)}$ on three-cycles leads to a massless 4D vector, that is, a $U(1)$ gauge boson. This is the string theory \textit{Photoverse} \cite{Arvanitaki:2009hb,Camara:2011jg,Coudarchet:2025dfd} and its SUSY mirror image, the \textit{Photinoverse} \cite{Arvanitaki:2009hb,photino}.

While there are numerous studies investigating the physics of the axiverse, \cf \cite{Halverson:2019cmy,Demirtas:2021gsq,Gendler:2023kjt,Gendler:2024adn,Yin:2025amn,Cheng:2025ggf,Fallon:2025lvn,Leedom:2025mlr,Reig:2025dqb,Jain:2025vfh,Nee:2026msa,VanderPloegFallon:2026ucb,Agarwal:2026mtm,Benabou:2026lcu} for recent efforts, only relatively little is known about the photoverse and its coupling to an observable sector.

Amongst all possible portals between the standard model (in this corner of the landscape often realised with open strings) and hidden RR-photons, kinetic mixing stands out: First, the corresponding operator is dimension four, and thus renormalizable. 
In particular, it can be generated at very high scales but remains unsuppressed at low energies. Second, in the context of supersymmetry it is well known that the gauge kinetic function is one-loop exact. Thus, if no kinetic mixing is induced at tree or one-loop level, there will be no contributions at all from the deep UV\footnote{Of course SUSY breaking can induce corrections at the SUSY-scale.}.

Most of what is known about open-closed $U(1)$ mixing comes from either dimensional reduction \cite{Jockers:2004yj,Grimm:2008dq,Kerstan:2011dy,Camara:2011jg} or rudimentary amplitude computations \cite{Anastasopoulos:2020xgu}\footnote{A third way in which kinetic mixing between open and closed $U(1)$s can be identified is via the Witten effect, as nicely explained in~\cite{Marchesano:2014bia}.}. 
Both approaches identify two mechanisms by which mixing can be induced: either by turning on a Wilson line or by separating a stack of branes\footnote{This is not surprising as T-duality maps Wilson lines to string position moduli and \textit{vice-versa}.}. Both of the above have some inconveniences. 

The Wilson line on the one hand requires rather special geometry: For example, open-closed mixing between the world-volume $U(1)$ of a D7 and the photoverse requires a divisor with what has been named a \textit{shared three-cycle} by the authors of \cite{photino}.
A three-cycle is shared if it is non-trivial in a divisor as well as in the embedding Calabi-Yau. 
Shared three-cycles were shown to exist \cite{photino} within the Calabi-Yaus (CYs) constructed by \cite{Batyrev:1993oya}. 
It is, as of yet, unclear how common their occurrence is for semi-realistic models in (say) the databases of Kreuzer and Skarke \cite{Kreuzer:2000xy}. 

Kinetic mixing depending on the separation of branes on the other hand is somewhat awkward: the mixing occurs when expanding Myers' action and splitting a brane stack by a small amount. However, the effect seemingly persists even in the case when there is just a single brane which is moved w.r.t. a fixed reference location, which was pointed out to be paradoxical \cite{Kerstan:2011dy}. 
Further, once the brane separations grow large, it is unclear how the obtained result should be interpreted.
While the authors of \cite{Camara:2011jg,Marchesano:2014bia} claim to have found an explicit expression for open-closed mixing also valid for just a single brane or for large brane separations, its evaluation is difficult in practice as it involves integrations over chains connecting various branes and O-planes.

This results in a somewhat unsatisfying state of affairs: On the one hand Wilson line mixing is easy to evaluate but requires special geometry, on the other hand mixing induced through separating stacks of branes might be more generic but is hard to evaluate.

The above-mentioned issues can, to some extent, be addressed by using worldsheet techniques. 
In particular, the difficulties of setups with spatially separated branes can be uniquely resolved, as (at least on toroidal backgrounds) the contributions due to long open strings circling the compact space multiple times can explicitly be resummed.
The computations presented here will focus on fractional D3 branes at orbifold singularities, as they offer a number of technical and conceptual advantages: First of all, such models are semi-realistic in the sense that they feature only $\mathcal N=1$ SUSY and chiral matter. Therefore this study clearly goes beyond what has been done in \cite{Anastasopoulos:2020xgu}, as the setups studied there were very (super)symmetric.
Second, and on the more technical side, such models only involve strings with NN or DD boundary conditions and no O-planes, rendering the computation relatively easy. 
Last but not least, a computation in the above-mentioned setting is the first step in studying the photo- and photinoverse in models where the SM is realized on D3s at a singularity (see \eg \cite{Aldazabal:2000sa,Berenstein:2001nk,Verlinde:2005jr}), whereas most earlier studies considered SM-like constructions originating from intersecting D6 or D7-branes.

The investigation of kinetic mixing using worldsheet techniques is by no means new. For example, open-open or closed-closed\footnote{In the present context the term closed-closed is a bit misleading: \cite{Goodsell:2011wn} considers the heterotic string. Thus, the gauge bosons are closed strings, but part of the NS sector, while the closed string $U(1)$s of this work are in the RR-sector.} 
mixing has been investigated in \cite{Bullimore:2010aj,Goodsell:2011wn} using the background field method. 
Open-open mixing has also been investigated by means of explicit amplitude computations \cite{Abel:2003ue,Abel:2008ai,Goodsell:2009xc}\footnote{See also \cite{Hebecker:2023qwl} for a computation involving open-open mixing in the presence of three-form flux using field theory methods.}. 
While the background field method is very elegant and effective for computing kinetic mixing, it is unsuited for the case of interest, as, (in)famously, quantizing the RNS string in RR-backgrounds is notoriously difficult (but see \eg \cite{Berenstein:1999jq,Berenstein:1999ip,Berkovits:1999im,Berkovits:2000fe,Linch:2008rw,Cho:2023mhw} for promising attempts).
This only leaves the direct computation of scattering amplitudes as a possible way forward, which is what will be done in the subsequent sections.

The rest of this article is organized as follows: Section \ref{sec:setup} lays out the necessary ingredients to perform the relevant open-closed amplitude, with particular focus on the geometric setup and the required vertex operators. 
In Section \ref{sec:amp} the amplitude computation is performed. While this is the main result of this work, the reader not interested in the technical details may skip this section. 
Section \ref{sec:eft} presents the relevant low energy EFT and performs two self-consistency checks on the result of Section \ref{sec:amp}. 
Section \ref{sec:pheno} comments on possible phenomenological consequences, with a particular focus on the photinoverse with the standard model realised on D3s at a singularity.
Last but not least, a conclusion is reached in Section \ref{sec:conclusion} and future directions are mentioned.
Conventions, additional technical details and useful identities are enumerated in the Appendices \ref{app:conv}, \ref{app:pco}, \ref{app:pi} \& \ref{app:id}.

\section{RR-Photons, the \texorpdfstring{$T^6/\mathbb Z_4$}{T6/Z4} Orbifold and More}\label{sec:setup}
\subsection{RR-Photons}
In the context of CY-orientifolds with O3/O7 planes (see \eg \cite{Blumenhagen:2006ci,Ibanez:2012zz} for reviews), RR-photons are obtained by KK-reducing $C_{(4)}$ on three-cycles. Following \cite{Grimm:2004uq} one typically introduces a symplectic basis of three-forms:
\be
\int_{CY}\alpha_\Sigma\wedge\beta^\Lambda=\delta_\Sigma^\Lambda\,,\qquad\int_{CY}\alpha_\Sigma\wedge\alpha_\Lambda=\int_{CY}\beta^\Sigma\wedge\beta^\Lambda=0\,,\quad\Sigma,\,\Lambda=0,1,\dots,h^{(2,1)}.
\ee
$F_{(5)}$ is then expanded as 
\be
F_{(5)}=\mathsf F_{(2)}^{\Sigma^\prime}\wedge\alpha_{\Sigma^\prime}+\mathsf G_{(2)\Lambda^\prime}\wedge\beta^{\Lambda^\prime},\quad\Sigma^\prime,\Lambda^\prime=1,\dots,h^{(2,1)}_+.\label{eq:KK_F5}
\ee
It should be noted that sums in \eqref{eq:KK_F5} only run over the orientifold-even three-forms. Also $\mathsf F_{(2)}$ and $\mathsf G_{(2)}$ are not independent, as $F_{(5)}$ is self-dual (\ie $F_{(5)}=*F_{(5)}$ in the conventions used here, see App. \ref{app:conv}). The gauge kinetic function can be computed from the CY-periods. Setting
\be
Z^\Lambda\equiv\int_{CY}\Omega\wedge\beta^\Lambda,\quad\mathcal F_{\Sigma}\equiv\int_{CY}\Omega\wedge\alpha_\Sigma,\quad\mathcal F_{\Lambda\Sigma}\equiv\frac{\partial \mathcal F_\Lambda}{\partial Z^\Sigma}
\ee
it is given by
\be
-2if_{\Sigma^\prime\Lambda^\prime}=\overline{\mathcal F}_{\Sigma^\prime\Lambda^\prime}
+2i\frac{\im (\mathcal F)_{\Sigma^\prime\Xi}Z^{\Xi}\im (\mathcal F)_{\Lambda^\prime\Pi}Z^{\Pi}}{Z^{\Xi}\im (\mathcal F)_{\Xi\Pi}Z^{\Pi}}.\label{eq:gauge_kin}
\ee
Starting from the above equation, it is possible to show that $f_{\Lambda^\prime\Sigma^\prime}$ depends holomorphically on complex structure moduli. In particular $f_{\Lambda^\prime\Sigma^\prime}$ does not depend on K\"ahler moduli $T^i$: Due to the combination of the shift symmetry of the axionic component and holomorphicity of the gauge kinetic function, $T^i$ would need to enter linearly with the correct coefficient. As this is not the case in the tree-level expression \eqref{eq:gauge_kin}, one does not expect $T^i$ to enter at one-loop\footnote{Of course the \textit{physical} gauge coupling may still depend on \eg $\vol$, through \eg Kaplunovsky-Louis corrections \cite{Dixon:1990pc,Kaplunovsky:1994fg}.}. Similarly this means that any open-closed kinetic mixing found should not depend on $T^i$ either, or only linearly with precisely the correct coefficient. 

While the symplectic basis is often used in the context of KK-reduction, for the subsequent amplitude computation it is actually easier to work in terms of complex $(2,1)$- and $(1,2)$-forms. Thus considering $\chi\in H_+^{(2,1)}(CY)$ and using the conventions of Appendix \ref{app:conv}, one finds $*_6\chi=i\chi$. Similarly $*_6\ol\chi=-i\ol \chi$ holds for $\ol\chi\in H^{(1,2)}_+(CY)$. Demanding that $F_{(5)}$ is self-dual and real, the following ansatz is natural:
\be
F_{(5)}=\mathsf F_{(2)}\wedge\chi+c*_4\mathsf F_{(2)}\wedge\chi+\mathsf F_{(2)}\wedge\ol\chi+c^**_4\mathsf F_{(2)}\wedge\ol\chi,
\ee
where $c\in \mathbb C$ is to be determined. The reality of $F_{(5)}$ is guaranteed by the form of the ansatz. Imposing $F_{(5)}=*F_{(5)}$ fixes $c=i$:
\be
F_{(5)}=\big(\mathsf F_{(2)}+i*_4\mathsf F_{(2)}\big)\wedge \chi+\big(\mathsf F_{(2)}-i*_4\mathsf F_{(2)}\big)\wedge\ol \chi\label{eq:F5_chi}.
\ee
The quantities in parentheses are 4D imaginary anti-self-dual and self-dual respectively. In terms of the 4D Lorentz group $SO(3,1)\cong SU(2)\times SU(2)$ this corresponds to $(1,0)$ and $(0,1)$ representations.

\subsection{The \texorpdfstring{$T^6/\mathbb Z_4$}{T6/Z4} Orbifold and its Spectrum}\label{sub_sec:T6Z4}
\begin{figure}[t]
    \centering
    \includegraphics[width=0.85\linewidth]{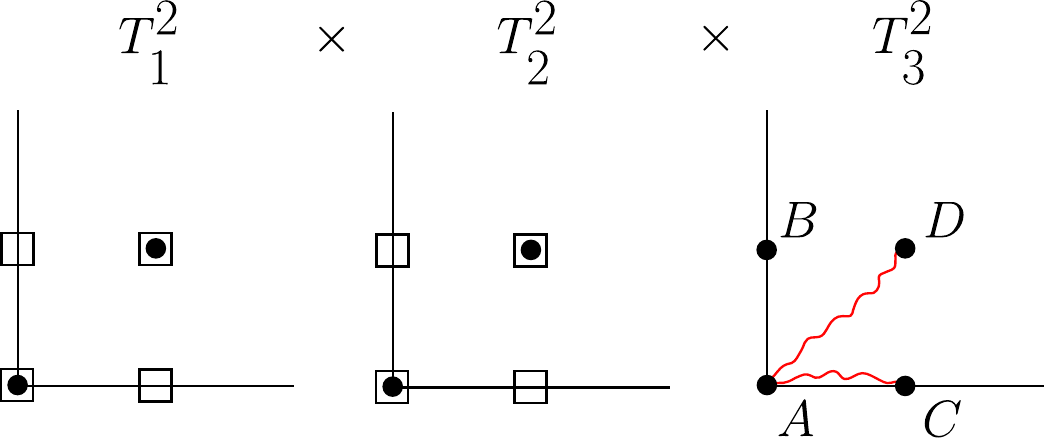}
    \caption{Depiction of the $\tz$ orbifold, or to be more precise, its covering $T^6$. The full dots $\bullet$ denote fixed points under the $\theta=(1,1,-2)/4$ twist, the boxes $\square$ highlight fixed points of the $\mathcal N=2$ sector, that is, fixed points under $\theta=(1/2,1/2,-1)$. The model under consideration places fractional D3 branes at the points $A,\,B,\,C$ \& $D$ which are at the origin of the first two $T^2$s and spread out in the third torus. The computation in Section \ref{sec:amp} involves strings stretching between $AC$ \& $AD$.}
    \label{fig:tori_z4}
\end{figure}

For RR-photons to be present in an orbifold, $h^{(2,1)}>0$ is a necessary condition. Anticipating the CFT computation, it is advantageous to consider an orbifold which factorises nicely into three orthogonal subtori of a $T^6=T^2_1\times T^2_2\times T^2_3$:
\be
z^i\sim e^{2\pi i\theta_i}z^i,\quad \theta\equiv(\theta_1,\theta_2,\theta_3),\quad \theta_1+\theta_2+\theta_3=0.\label{eq:twist}
\ee
By consulting \eg \cite{Lust:2005dy,Lust:2006zh,Lust:2006zg,Reffert:2006du} and references therein, and restricting to $\mathbb Z_N$ orbifolds one is naturally led to $T^6/\mathbb Z_4$ with
\be
\theta=(1,1,-2)/4.
\ee
It has $h^{(1,1)}=5$ and $h^{(2,1)}=1$; the corresponding $\chi\in H^{(2,1)}(T^6/\mathbb Z_{4})$ is simply
\be
\chi=dz^1\wedge dz^2\wedge d\ol z^{\ol 3}.\label{eq:chi}
\ee
This orbifold has $2\cdot2\cdot4=16$ fixed points and $4\cdot 4=16$ fixed lines. Their configurations are shown in Figure \ref{fig:tori_z4}.
On top of the untwisted two-, three- and four-cycles, $T^6/\mathbb Z_4$ has also singular contributions to (co)homology: $h^{(1,1)}_{tw}=26$ and $h^{(2,1)}_{tw}=6$.
Thus the closed string sector has twisted modes and in particular twisted RR-photons originating from some of the fixed lines.
While definitely interesting, such twisted RR-photons are left for future work\footnote{Apart from the fact that the CFT computations with twisted states are a bit more involved (but see \cite{Conlon:2011jq} for tree-level computation with twisted states in a similar setting), it is not obvious whether the CFT computation is under control, as non-perturbative charged massless states emerge in the orbifold limit.}.

As a proxy for the SM, stacks of $n^I$ fractional D3s are positioned in the third two-torus at points 
\be
A=(0,0,0),\quad B=(0,0,i/2), \quad C=(0,0,1/2)\quad\&\quad D=(0,0,1/2+i/2),\label{eq:abcd}
\ee
as illustrated in Figure \ref{fig:tori_z4}.
At each orbifold singularity one has the choice to embed the twist \eqref{eq:twist} into $U(n_I),\,I=A,\dots,D$:
\be
\gamma_{\theta}^I=diag\big(\one_{n_0^I},i\one_{n_1^I},-\one_{n_2^I},-i\one_{n_3^I}\big),\quad \sum_in_i^I=n_I,
\ee
which acts on the Chan-Paton (CP) wave function $\lambda$ of a string with both ends on the $I$th stack as
\be
\lambda\rightarrow\gamma_\theta\lambda\gamma^\dagger_\theta.\label{eq:gauge_twist}
\ee
The massless open string spectrum is obtained by truncating the original 4D $\mathcal N=4$ SYM of $n_I$ coinciding D3s to states invariant under the combined action of \eqref{eq:twist} and \eqref{eq:gauge_twist} (\cf \cite{Aldazabal:2000sa}). String modes along the non-compact directions give rise to gauge bosons:
\begin{align}
    A^\mu:&\quad\lambda\psi_{-1/2}^\mu\ket 0_{NS},\\
    \tilde g:&\quad\lambda\ket{s_0,s_1,\pm,\pm,\pm}_R.
\end{align}
The above states remain unaffected by the spatial orbifold action (for the gauge boson this is obvious, for the gauginos this follows from having imposed $\theta_1+\theta_2+\theta_3=0$), and thus the only constraint is $\lambda=\gamma_\theta\lambda\gamma^\dagger_\theta$. This reduces the gauge group to
\be
U(n_I)\rightarrow\big[U(1)\big]^4\times SU(n_0^I)\times SU(n_1^I)\times SU(n_2^I)\times SU(n_3^I).
\ee
Similarly the open string excitations along the compact dimensions transform as
\begin{align}
\lambda \ol\Psi^{\ol\imath}_{-1/2}\ket 0_{\rm NS}&\rightarrow e^{-2\pi i\,\theta_i}\gamma_\theta\lambda\gamma_\theta^{-1} \ol\Psi^{\ol\imath}_{-1/2}\ket 0_{\rm NS}\\
\lambda \ket{\pm,\pm,+,-,-}_{\rm R}&\rightarrow e^{-2\pi i\,\theta_1}\gamma_\theta\lambda\gamma_\theta^{-1}\ket{\pm,\pm,+,-,-}_{\rm R}\\
\lambda \ket{\pm,\pm,-,+,-}_{\rm R}&\rightarrow e^{-2\pi i\,\theta_2}\gamma_\theta\lambda\gamma_\theta^{-1}\ket{\pm,\pm,-,+,-}_{\rm R}\\
\lambda \ket{\pm,\pm,-,-,+}_{\rm R}&\rightarrow e^{-2\pi i\,\theta_3}\gamma_\theta\lambda\gamma_\theta^{-1}\ket{\pm,\pm,-,-,+}_{\rm R}.\label{eq:thank_good}
\end{align}
In the above the notation $\Psi\equiv \sqrt{\tilde T_2/2U_2}(\psi^{2i}+U\psi^{2i+1})$ has been introduced; $\tilde T_2$ and $U_2$ are the imaginary parts of the K\"ahler and complex-structure moduli of the relevant two-torus (see App. \ref{app:complex_geo} for more details). Again truncating the spectrum to invariant states yields
\begin{align}
    \lambda^{1,2}=&\begin{pmatrix}0&0&0&\phi_{(n_0^I,\ol n_3^I)}\\ \phi_{(n_1^I,\ol n_0^I)}&0&0&0\\0&\phi_{(n_2^I,\ol n_1^I)}&0&0\\0&0&\phi_{(n_3^I,\ol n_2^I)}&0\end{pmatrix},\\
    \lambda^{3}=&\begin{pmatrix}0&0&\phi_{(n_0^I,\ol n_2^I)}&0\\ 0&0&0&\phi_{(n_1^I,\ol n_3^I)}\\\phi_{(n_2^I,\ol n_0^I)}&0&0&0\\0&\phi_{(n_3^I,\ol n_1^I)}&0&0\end{pmatrix}.
\end{align}
The choice of $n_i^I$ (or equivalently $\gamma_\theta^I$) is constrained by (twisted) tadpole cancellation. Following \eg \cite{Conlon:2009qa,Aldazabal:1998mr} the empty annulus amplitude for a stack of (fractional) D3s is given by:
\begin{align}
    \mathcal A_{33}^{\mathcal N=4}=&V_{4D}\tr[1]\cdot\tr[1]\int\frac{d t}{2t}\frac1{(4\pi^2\ap t)^2}\mathcal Z_{cl}\sum_\ab\eta_\ab\frac{\vartheta_\ab^4(0)}{\eta^{12}}\label{eq:A_N4},\\
     \mathcal A_{33}^{\mathcal N=2}=&V_{4D}\tr\big[\gamma_{\theta}\big]\cdot\tr\big[\gamma_{\theta}^\dagger\big]\int\frac{d t}{2t}\frac1{(4\pi^2\ap t)^2}\mathcal Z_{cl}\sum_\ab\eta_\ab(-1)^\alpha\frac{\big(\vartheta_\ab(0)\big)^2}{\eta^6}\nonumber\\&\times\prod_{i=1,2}\big(-2\sin \pi \theta_i\big)\frac{\vartheta_\ab(\theta_i)}{\vartheta_{1}(\theta_i)}\label{eq:A_N2},\\
    \mathcal A_{33}^{\mathcal N=1}=&V_{4D}\tr\big[\gamma_{\theta}\big]\cdot\tr\big[\gamma_{\theta}^\dagger\big]\int\frac{d t}{2t}\frac1{(4\pi^2\ap t)^2}\sum_\ab\eta_\ab\frac{\vartheta_\ab(0)}{\eta^3}\nonumber\\&\times\prod_{i=1,2,3}\big(-2\sin \pi \theta_i\big)\frac{\vartheta_\ab(\theta_i)}{\vartheta_{1}(\theta_i)}\label{eq:A_N1}.
\end{align}
In the above $\eta_\ab=(-1)^{\alpha+\beta+\alpha\beta}$, the argument of the $\vartheta$-functions is implicitly taken to be $\vartheta_\ab(0)=\vartheta_\ab(0,it/2)$ and $\mathcal Z_{cl}$ carries the `classical' contribution, \ie it weights the quantum part according to whether strings stretch from one D3 to another or wind around the torus:
\be
\mathcal Z_{cl}=\sum_{wind}\exp\bigg\{-\frac t{4\pi}\frac{L^2}\ap\bigg\}=\sum_{n,m\in\mathbb Z}\exp\bigg\{-\frac t{4\pi}\frac{\tilde T_2}{U_2}\big|(n+x)+ U(m+y)\big|^2\bigg\}.
\ee
$x,y=0,1/2$ encode the fact that a string may not end on the same brane that it starts on. As an example, the $AC$ string of Fig. \ref{fig:tori_z4} has $x=1/2$ and $y=0$. See Appendices \ref{app:conv} \& \ref{app:id} for more details and the conventions employed. 

It should be noted that the fully twisted amplitude \eqref{eq:A_N1} has no winding modes, while the partially twisted amplitude can just wind around (say) the third torus. Intuitively, the factor of $(-1)^\alpha$ in \eqref{eq:A_N2} arises from having rotated a fermionic mode by $360^\circ$ instead of $720^\circ$.  

The constraints on $n_i^I$ arise from investigating the UV $t\rightarrow0$ behaviour of the integrands \eqref{eq:A_N4},\eqref{eq:A_N2} \& \eqref{eq:A_N1}. In practice, this is done by performing a change of variable $\ell\equiv 1/t$ followed by extensive use of equations \eqref{eq:th_t_to_l_1}-\eqref{eq:eta_t_to_l} and \eqref{eq:poisson_master}. This yields
\begin{align}
    \mathcal A^{\mathcal N=4}_{33}\rightarrow&(1-1)\frac{4\pi^2V_{4D}}{\ap^2\tilde T_2^1\tilde T_2^2\tilde T_2^3}\tr[1]\cdot\tr[1]\int d\ell,\label{eq:A_l_N4}\\
    \mathcal A^{\mathcal N=2}_{33}\rightarrow&(1-1)\frac{V_{D4}}{8\pi^2\ap^2\tilde T_2^3}\tr[\gamma_{\theta}]\cdot\tr[\gamma_{\theta}^\dagger]\prod_{i=1,2}(-2\sin\pi\theta_i)\int d\ell,\label{eq:A_l_N2}\\
    \mathcal A^{\mathcal N=1}_{33}\rightarrow&(1-1)\frac{V_{D4}}{2(4\pi^2\ap)^2}\tr[\gamma_{\theta}]\cdot\tr[\gamma_{\theta}^\dagger]\prod_{i=1,2,3}(-2\sin\pi\theta_i)\int d\ell.\label{eq:A_l_N1}
\end{align}
Thus, requiring the fully twisted amplitude \eqref{eq:A_l_N1} to remain finite enforces $\tr\,\gamma_\theta=0$. This in turn implies $n^I_0=n_2^I$ and $n_1^I=n_3^I$. As the partially twisted and the untwisted amplitudes allow for strings extending away from a stack of branes, the full amplitude is the sum over all pairs of branes which can be connected by a stretched open string. In particular, in the $t\rightarrow0$ limit both amplitudes factorize out an overall CP trace:
\be
\bigg(\sum_I\tr\big(\gamma_\theta^I\big)\bigg)\cdot\bigg(\sum_I\tr\big((\gamma_\theta^I)^\dagger\big)\bigg).
\ee
Thus, the untwisted amplitude \eqref{eq:A_l_N4} can be made finite by adding an adequate number of anti-D3s somewhere away in the bulk. While this will induce the full breakdown of supersymmetry, one expects their effect on an amplitude computation to become small in the limit of large volume. As a matter of fact, it will turn out that the computation of Section \ref{sec:amp} is insensitive to such anti-D3s. The important point here is simply that the $\mathcal N=4$ tadpole \textit{can} be cancelled in principle (\cf \cite{Conlon:2010xb,Conlon:2010qy,Berg:2012aq}).

On the other hand, the computation of Section \ref{sec:amp} could be sensitive to the $\mathcal N=2$ tadpole. One way of cancelling it is by choosing \cite{Conlon:2009qa,Bullimore:2010aj}
\begin{align}
    n^A_i&=(N,M,N,M),&&n_i^B=(M,N,M,N),\nonumber\\
    n^C_i&=(K,J,K,J),&&n_i^D=(J,K,J,K).\label{eq:model_JC}
\end{align}
This is the setup which will be considered subsequently.

Two of the four $U(1)$s on each stack of fractional branes are in general anomalous and thus massive. The other two, however, may remain light. The details are surprisingly rich and interesting which, for $\tz$, have been studied in depth by \cite{Conlon:2009qa,Conlon:2009xf,Bullimore:2010aj}. Here their results will be reported.

Each stack comes with a generic `diagonal' $U(1)_{diag}^I$ (\cf \cite{Aldazabal:2000sa}):
\be
Q^I_{diag}=\mathcal N_I diag\bigg(\frac{\one_{n_0^I}}{n_0^I},\frac{\one_{n_1^I}}{n_1^I},\frac{\one_{n_0^I}}{n_0^I},\frac{\one_{n_1^I}}{n_1^I}\bigg).
\ee
Every stack also comes with an anomaly-free `twisted' $U(1)_{tw}^I$:
\be
Q_{tw}^I=\mathcal N^\prime_I diag\bigg(\frac{\one_{n_0^I}}{n_1^I},-\frac{\one_{n_1^I}}{n_0^I},\frac{\one_{n_0^I}}{n_1^I},-\frac{\one_{n_1^I}}{n_0^I}\bigg).
\ee
While $\tr\big[\gamma^I_\theta Q^I_{diag}]=0$ for all $\theta\in\mathbb Z_4$, this is not the case for $Q_{tw}^I$, as for $\theta=(1/2,1/2,-1)$, that is, the twisted sector, one finds
\be
\tr\big[\gamma_\theta^I Q_{tw}^I]=2\mathcal N_I^\prime\frac{(n_0^I)^2+(n_1^I)^2}{n_0^In_1^I}.
\ee
Thus, the twisted $U(1)$ can have couplings to twisted $B_{(2)}$ and $C_{(2)}$ modes, which are a potential source of mass via the St\"uckelberg mechanism. In the global setup of \eqref{eq:model_JC} the following orthogonal linear combinations remain massless \cite{Bullimore:2010aj}:
\begin{align}
    U(1)_X=&\frac1{\sqrt 2}\big(U(1)^A_{tw}-U(1)^B_{tw}\big),\label{eq:U1_X}\\
    U(1)_Y=&\frac1{\sqrt 2}\big(U(1)^C_{tw}-U(1)^D_{tw}\big),\label{eq:U1_Y}\\
    U(1)_Z=&{\mathcal N_Z}\Big(\alpha\big(U(1)_{tw}^A+U(1)_{tw}^B\big)-\beta\big(U(1)_{tw}^C+U(1)_{tw}^D\big)\Big).\label{eq:U1_Z}
\end{align}
In the above $\alpha=MN/(M^2+N^2)$, $\beta=KJ/(J^2+K^2)$, and $\mathcal N_Z$ is a normalization.
This concludes the summary of the geometry and the spectrum of $\tz$.

\subsection{A basic CFT-Toolkit}
The vertex operator (VO) in the canonical (-1) picture for an open string boson is given by
\be
\mathcal V_{(-1)}^{\phi^i}=\go e^{-\phi}\ol \Psi^{\ol \imath}e^{ik\cdot X}=\go e^{-\phi}e^{+i H_i}e^{ik\cdot X}\label{eq:VO_open_b},
\ee
the second equation giving the `bosonized' form, which will turn out to be more convenient. The SUSY partner state has the vertex operator
\be
\mathcal V_{(-1/2)}^{\psi^i}=\go e^{-\phi/2}S_Ae^{ik\cdot X}=\go e^{-\phi/2}e^{i s_i H_i}e^{ik\cdot X},\quad\psi\cong\ket{s_0,\dots,s_4}_{RR}.\label{eq:VO_open_f}
\ee
In the above $S_A$ is the spin field. $\phi^i$ \& $\psi^i$ can be regrouped into the following chiral super-field\footnote{The $\theta$ below is a superspace coordinate, not to be confused with the orbifold twist.}
\be
\Phi^i=\phi^i+\sqrt 2\,\theta\psi^i+F^{\phi^i}\theta^2.
\ee
The somewhat awkward choice $\ol \Psi\cong e^{+iH}$ is forced by the conventions chosen in App. \ref{app:conv}. 
The VOs for an open string vector multiplet 
\be
\mathcal W_{D3,\alpha}=\lambda_\alpha+\theta_\alpha D+\frac{i}2(\sigma^\mu\ol\sigma^\nu\theta)_\alpha F_{\mu\nu}+i\theta^2(\sigma^\mu\partial_\mu\ol\lambda)_\alpha
\ee
are identical to the expressions \eqref{eq:VO_open_b} \& \eqref{eq:VO_open_f}, the only difference is the index $i$ being along the non-compact directions. It is convenient to regroup $\mathbb R^{3,1}$ into two complex planes as well (\cf App. \ref{app:complex_geo}), allowing one to take advantage of the bosonized form. The VO for $F_{(5)}$ is given by
\be
\mathcal V_{(-1/2,-1/2)}^{RR}\sim\gs\sqrt \ap e^{-\phi/2-\tilde\phi/2}\tilde S_A(\ol w)\big(C_{10}\fslash{F}_{(5)}\big)^{AB}S_B(w)e^{ip\cdot X}.\label{eq:F5_VO}
\ee
In the above and throughout this article, a `$\sim$' on top of a field is used to denote its anti-holomorphic counterpart. In particular, $\tilde H^i(\ol z)$ is the boson corresponding to $\tilde \psi(\ol z)$ (not to be confused with complex conjugation which will be denoted with a bar rather than a tilde). The reader should note that in \eqref{eq:F5_VO} combinatorial factors have been dropped. Plugging \eqref{eq:F5_chi} and \eqref{eq:chi} into \eqref{eq:F5_VO}, one finds
\begin{align}
    \frac{\mathcal V_{(-1/2,-1/2)}^{RR}}{\gs\sqrt\ap}\sim&\mathsf F_{\mu\nu}(\varepsilon \sigma^{\mu\nu})^{\alpha\beta}\begin{pmatrix}e^{-i\tilde H^0/2}e^{-i\tilde H^1/2}&e^{i\tilde H^0/2}e^{i\tilde H^1/2}\end{pmatrix}_\alpha
    \begin{pmatrix}e^{-i H^0/2}e^{-i H^1/2}\\e^{i H^0/2}e^{i H^1/2}\end{pmatrix}_\beta\nonumber\\
    &\times e^{-i\tilde H^2/2}e^{-i\tilde H^3/2}e^{+i\tilde H^4/2}\label{eq:RR_VO_p}\\
    &\times e^{-i H^2/2}e^{-i H^3/2}e^{+i H^4/2}\nonumber\\
    +&\mathsf F_{\mu\nu}(\varepsilon \ol\sigma^{\mu\nu})_{\dot\alpha\dot\beta}\begin{pmatrix}e^{-i\tilde H^0/2}e^{+i\tilde H^1/2}&e^{+i\tilde H^0/2}e^{-i\tilde H^1/2}\end{pmatrix}^{\dot\alpha}
    \begin{pmatrix}e^{-i H^0/2}e^{+i H^1/2}\\e^{+i H^0/2}e^{-i H^1/2}\end{pmatrix}^{\dot\beta}\nonumber\\
    &\times e^{+i\tilde H^2/2}e^{+i\tilde H^3/2}e^{-i\tilde H^4/2}\label{eq:RR_VO_m}\\
    &\times e^{+i H^2/2}e^{+i H^3/2}e^{-i H^4/2}.\nonumber
\end{align}
The contributions in $*_4\mathsf F$ have been eliminated by use of \eqref{eq:gamma5tostar}. Again combinatorial factors and factors from gamma matrices have been suppressed. 

It will be convenient to describe the fermionic and superconformal ghost part of VOs in terms of their \emph H-momentum and $\phi$-charges, \ie the coefficients in front of $i H^i$ and $\phi$ respectively. As an example, the (-1) VO located at $z_1$ corresponding to $\phi^1$ is written as
\be
\begin{matrix}\phi^1(z_1):&0&0;&++&0&0;&--\end{matrix}.\label{eq:pm_notation}
\ee
The first two entries correspond to the \emph H-momentum along the $x^0x^1$- and $x^2x^3$-planes, the next three are along $T^2_1\times T^2_2\times T^2_3$, the last entry is the superconformal ghost charge, $+=1/2$, $++=1$ and so on.

Computations on the annulus require the superconformal ghost charge to sum up to zero. This requires picture changing and can be done using the prescription of Friedan, Martinec and Shenker~\cite{Friedan:1985ge}\footnote{There is a subtlety here. The full picture changing operator includes further terms: 
$$
PCO(u)=e^\phi T_F+c\partial \xi-\big(\partial\eta e^{2\phi}b+\partial(\eta e^{2\phi}b)\big)/4.
$$
The additional contributions can be relevant, see \eg \cite{Sen:2014pia}. However, they will be ignored in the following, as is often the practice in more `phenomenological' studies, \cf \cite{Abel:2004ue,Conlon:2010xb,Conlon:2010qy}.}:
\be
\vol_{(q+1)}=\lim_{u\rightarrow z}e^{\phi(u)} T_F(u)\vol_{(q)}(z),\quad T_F=i(2/\ap)^{1/2}\big(\overline \Psi^{\ol \imath}\partial Z_{\ol \imath}+\Psi^i\partial\ol Z_i\big)\label{eq:PCO}
\ee
and keeping nonsingular terms (some care is required, as poles and regular terms can compensate each other). In the notation of \eqref{eq:pm_notation}, a particular component of the picture-changing operator (PCO), \ie one of the summands in \eqref{eq:PCO}, is of the form
\be
PCO(u):0\cdots0\,\,\pm\pm\,\,0\cdots;++.
\ee

The prescription is straightforward to evaluate using the following OPEs:
\begin{align}
     e^{iaH(z)}e^{ibH(0)}&\sim z^{ab}e^{i(a+b)H(0)}\label{eq:H_OPE},\\
    e^{a\phi(z)}e^{b\phi(0)}&\sim z^{-ab}e^{(a+b)\phi(0)},\label{eq:phi_OPE}\\
    \partial Z^i(z)e^{ik\cdot X}(0)&\sim-\frac{i\ap}{2z}k^ie^{i k\cdot X},\label{eq:Z_OPE}\\
    \partial \ol Z^{\ol \imath}(z)e^{ik\cdot X}(0)&\sim-\frac{i\ap}{2z}\ol k^{\ol \imath}e^{i k\cdot X}.\label{eq:Zb_OPE}
\end{align}
In \eqref{eq:Z_OPE} \& \eqref{eq:Zb_OPE} the momenta $k^i$ \& $\ol k^{\ol \imath}$ have been complexified, in full analogy to the worldsheet fields. 
\begin{figure}[t]
    \centering
    \includegraphics[width=0.6\linewidth]{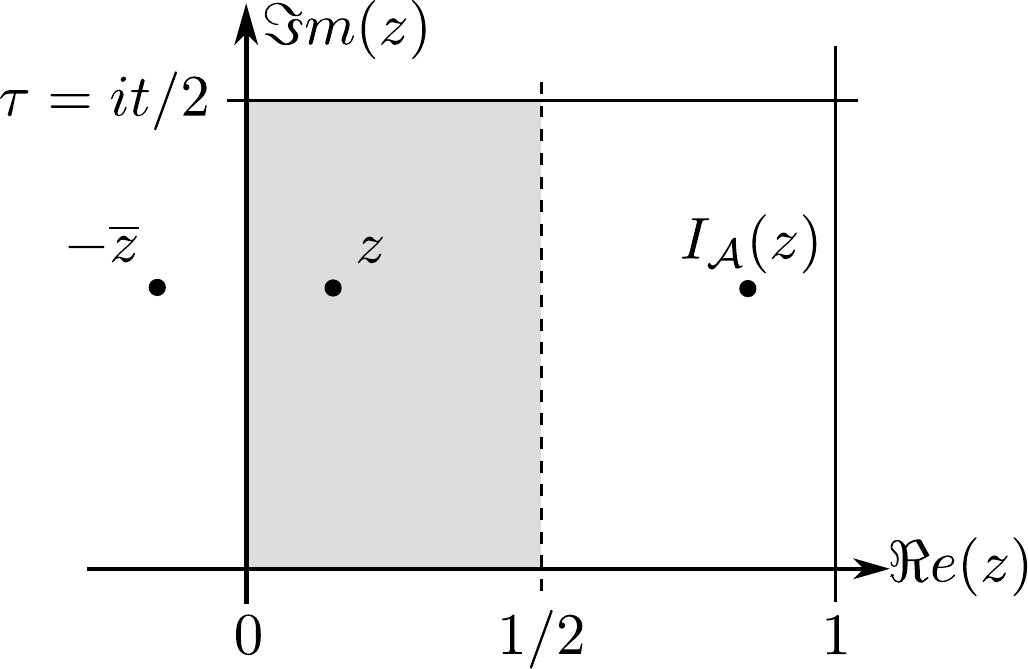}
    \caption{Depiction of the worldsheet coordinates used. The boxed region shows the covering torus $[0,1]\times[0,\tau]$, the grey region corresponds to the annulus obtained by modding out the torus by $z\sim I_{\mathcal A}(z)$. Its boundaries are located at $\re(z)=0$ (solid arrow) and $\re(z)=1/2$ (dashed line). }
    \label{fig:ws_a_tori}
\end{figure}

The computation presented in Sec. \ref{sec:amp} only involves the annulus topology. Points on the annulus can be parametrized by a complex number $z$ taking values as follows:
\be
0\leq\re (z)\leq \frac12,\quad 0\leq\im(z)\leq\frac{t}2=\im (\tau)=\tau_2.
\ee
The two boundaries correspond to $\re(z)=0$ and $\re(z)=1/2$ respectively. The annulus can be obtained from the torus by identifying 
\be
z\sim I_{\mathcal A}(z)=1-\ol z\sim-\ol z.
\ee
This is illustrated in Fig. \ref{fig:ws_a_tori}. Correlators on the annulus can be obtained by appropriate use of image insertions/doubling trick from the torus correlation functions, see \eg \cite{Garousi:1996ad,Hashimoto:1996bf} (\cf also Appendices of \cite{Abel:2003ue,Berg:2005ja}). As the computation of Section \ref{sec:amp} will only involve NN and DD strings without O-planes, and as phases will not be kept track of, the image prescription boils down to replacing \cite{Conlon:2010qy}
\be
\tilde H^i(\ol z)\rightarrow H^i\big(-\ol z\big)
\ee
and symmetrising the $Z$-correlators according to DD or NN boundary conditions. The relevant \emph H- and $\phi$-correlators on the torus have been computed by Sen and Atick~\cite{Atick:1986ns,Atick:1986rs}. Subsequently the correlators will be required in the presence of a twist $\theta$, which is implicitly given in \cite{Atick:1987gy} and explicitly for open strings in \cite{Abel:2004ue} (see also \eg \cite{Conlon:2010xb,Conlon:2010qy} for useful summaries):
\begin{align}
\vev{\textstyle\prod_ie^{iq_iH(z_i)}}_\ab=&c_\ab\Big(\prod_{i<j}\big({\vartheta_1(z_{ij})}\big)^{q_iq_j}\Big)\vartheta_\ab\big(\textstyle\sum_iq_iz_i+\theta\big)\label{eq:corr_H},\\
\vev{\textstyle\prod_ie^{q_i\phi(z_i)}}_\ab=&c_\ab\Big(\prod_{i<j}\big({\vartheta_1(z_{ij})}\big)^{-q_iq_j}\Big)\vartheta_\ab^{-1}\big(\textstyle\sum_iq_iz_i\big)\label{eq:corr_phi}.
\end{align}
The coefficients $c_\ab$ need to be determined on a case-to-case basis by factorizing onto the partition function and monodromy considerations. Throughout this paper the following nomenclature for theta functions will be used interchangeably: $\vartheta_1=\vartheta_{(11)},\,\vartheta_2=\vartheta_{(10)},\,\vartheta_3=\vartheta_{(00)}$ and $\vartheta_4=\vartheta_{(01)}$, see also App. \ref{app:theta}. The $Z$ correlator on the torus is given by
\be
\vev{Z(z)\ol Z(0)}_{\mathcal T}=-\frac\ap2\log\bigg|\frac{\vartheta_{1}(z)}{\vartheta^\prime_1(0)}\bigg|^2+\ap\pi\frac{\im^2(z)}{\tau_2}.
\ee
As an example $\vev{Z(z_1)\ol Z(z_2)}_{\mathcal A}^{DD}$, that is the correlator on the annulus along an untwisted DD-direction, is given by
\be
\vev{Z(z_1)\ol Z(z_2)}_{\mathcal A}^{DD}=\vev{Z\big(z_1\big)\ol Z\big(z_2\big)}_{\mathcal T}-\vev{Z\big(z_1\big)\ol Z\big(I_{\mathcal A}(z_2)\big)}_{\mathcal T}.
\ee
All required CFT tools have now been assembled; thus, there is no reason to delay the main attraction any further.

\section{Open-Closed Kinetic Mixing}\label{sec:amp}
This Section provides evidence (by direct computation) that the low-energy SUGRA EFT includes operators like
\be
\int d^2\theta\,\varepsilon(U,S)\tr(\Phi^1\Phi^2\Phi^3)\mathcal W^\alpha_{Y}\mathcal W_\alpha^{RR},\label{eq:candidate}
\ee 
and in particular an expression for $\varepsilon(U,S)$ in the small $\ap$-regime will be derived. For concreteness, the $\Phi^{1,2,3}$ fields are chosen to be the $(n_0^A,\ol n_3^A)$, $(n_3^A,\ol n_2^A)$ and $(n_2^A,\ol n_0^A)$ bi-fundamentals located at point $A$ of Fig. \ref{fig:tori_z4}, and $\mathcal W_Y^\alpha$ corresponds to the $U(1)_Y$ defined in \eqref{eq:U1_Y} distributed over the singularities $C$ \& $D$. As $h^{(2,1)}=1$ for $\tz$, there is no choice w.r.t. the involved RR-photon. 

There are two reasons why the operator \eqref{eq:candidate} is interesting to look for. 
The first is that operators of identical structure but with only open string states have been found in \cite{Berg:2012aq}. 
Thus, there is no deep structural (say group-theoretic) reason why operators like \eqref{eq:candidate} are forbidden in string theory. The second reason is more phenomenological in nature, as in models with right-handed neutrinos \eqref{eq:candidate} can allow for decays of a photinoverse photino $\lambda_X$ or the bino $\tilde B$ to a left-handed neutrino $\nu$ plus a visible or a hidden photon respectively.

For ease of reading, the computation is broken up into three parts. 
First, the worldsheet loop-integrand is determined in Subsection \ref{sub_sec:corr}. Then, in Subsection \ref{sub_sec:pinch}, the regions of punctured worldsheet moduli space relevant to \eqref{eq:candidate} are identified. This also requires a discussion on the UV and IR behaviour of the amplitude. Armed with this knowledge, the integral is performed in Subsection \ref{sub_sec:res}.

\begin{figure}[t]
    \centering
    \includegraphics[width=0.9\linewidth]{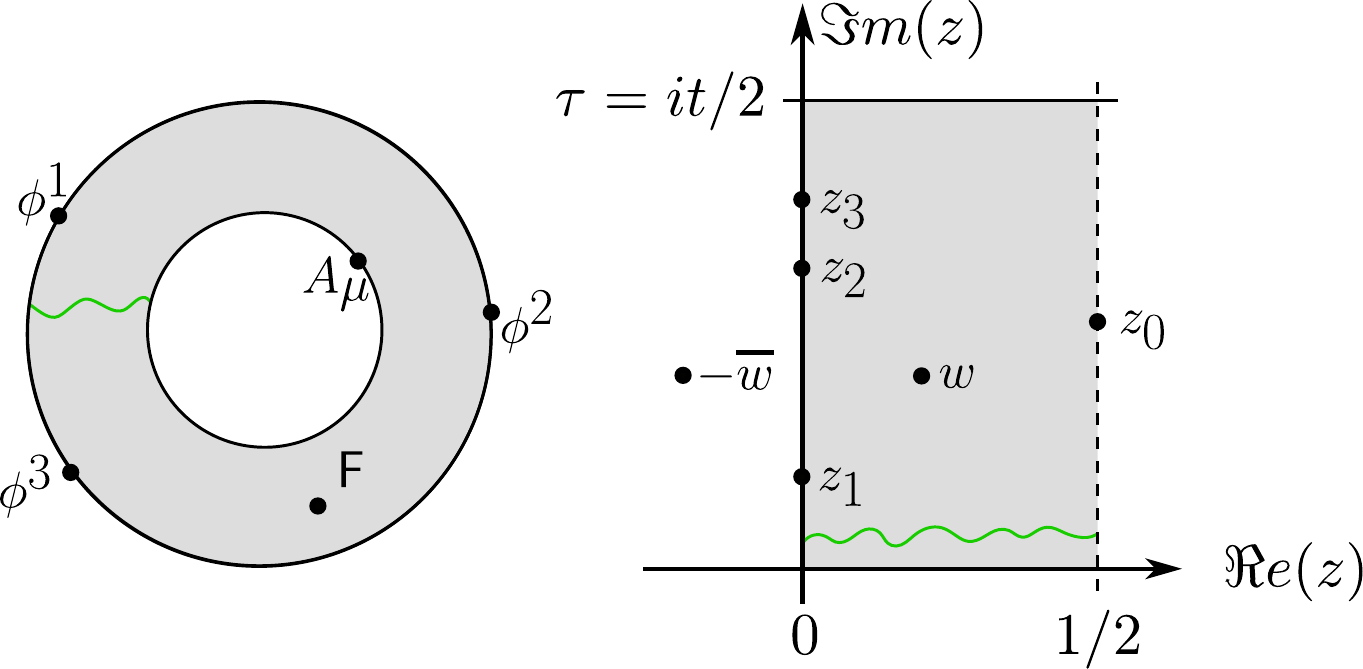}
    \caption{\textit{Left:} Cartoon of the string diagram investigated. The green line illustrates the presence of a branch cut in some of the worldsheet fields in twisted sectors. \textit{Right:} The same diagram, but now in the complex plane, as employed for the actual computation.}
    \label{fig:annulus}
\end{figure}
\subsection{The CFT Correlator}\label{sub_sec:corr}
As mentioned above, the amplitude involves $\phi^{1,2,3}$ located at point $A$, the only bulk RR-photon and a brane photon located at $C$ and $D$. As the $\tz$ orbifold is free of O-planes, only orientable surfaces contribute. 
As the scalars are sequestered from the open string $U(1)$ state, the only contributing diagram is the non-planar annulus, as depicted in Fig. \ref{fig:annulus}.
This eliminates the possibility of interference between different diagrams.
Hence, the overall phase will not be kept track of.
\subsubsection{\emph H-Momenta and PCOs}\label{sub_sec:H-mom}
In the notation introduced in \eqref{eq:pm_notation} and prior to picture changing, a possible \emph H-momentum assignment is
\be
\begin{matrix}
    \mathsf F_{w}(w_1):&+&+;&-&-&+;&-\\
    \mathsf F_{\ol w}(w_2):&+&+;&-&-&+;&-\\
    A_\mu(z_0):&0&--;&0&0&0;&--\\
    \phi^1(z_1):&0&0;&++&0&0;&--\\
    \phi^2(z_2):&0&0;&0&++&0;&--\\
    \phi^3(z_3):&0&0;&0&0&++;&--
\end{matrix}\label{eq:H_mom_p}
\ee
for the `positive-chirality' part \eqref{eq:RR_VO_p} and 
\be
\begin{matrix}
    \mathsf F_{w}(w_1):&-&+;&+&+&-;&-\\
    \mathsf F_{\ol w}(w_2):&-&+;&+&+&-;&-\\
    A_\mu(z_0):&0&--;&0&0&0;&--\\
    \phi^1(z_1):&0&0;&++&0&0;&--\\
    \phi^2(z_2):&0&0;&0&++&0;&--\\
    \phi^3(z_3):&0&0;&0&0&++;&--
\end{matrix}\label{eq:H_mom_m}
\ee
for the `negative-chirality' part \eqref{eq:RR_VO_m}. $\mathsf F_w$ and $\mathsf F_{\ol w}$ correspond to the left- and right-moving parts of the RR-photon VO. For determining the CFT correlator, it is useful to treat them as independent. However, at the end of this Subsection $w_1=w$ and $w_2=-\ol w$ will be reinstated.

The assignment \eqref{eq:H_mom_p} (and similarly the assignment \eqref{eq:H_mom_m}) is only one out of 16 possible for a general choice of photon polarizations. 
However, not unlike \eg \cite{Atick:1986rs,Haertl:2009yf}, it will be sufficient to work with the assignments given above, as the remaining contributions can be reconstructed from Lorentz invariance.

By adding up the charges in the last column of \eqref{eq:H_mom_p} and \eqref{eq:H_mom_m}, one finds that the total superconformal ghost charge is -5. 
Thus, one requires five picture changes. For \eqref{eq:H_mom_p} it is convenient to picture-change the VOs representing $\mathsf F_w,\,\mathsf F_{\ol w},\,A_\mu,\,\phi^1$ and $\phi^2$. 

The prescription of \eqref{eq:PCO} consists of a sum of ten terms. In principle all of them need to be considered, but as a result of \emph H-momentum conservation only a few of these summands contribute.

By inspection of the second to-last column of \eqref{eq:H_mom_p}, one immediately sees that the amplitude is only non-zero when two of the PCOs are `along $T^2_3$': out of all individual summands from including five PCOs into the correlator, only summands where at least two of them contain $e^\phi\partial \ol Z_{ 3}\Psi^3$ can be non-zero. 
If these two $e^\phi\partial \ol Z_{ 3}\Psi^3$ originate from PCOs having been moved on top of any of the chosen open string states, that is, $\phi^1,\,\phi^2$ or $A_\mu$, the limit of \eqref{eq:PCO} `pulls down' momentum along the third two-torus, \cf \eqref{eq:Zb_OPE}. 
However, this momentum is required to be zero, due to the DD boundary conditions of these states (or more generally, as only the Kaluza-Klein zero-modes are of interest). 
Therefore, the two factors of $e^\phi\partial \ol Z_{ 3}\Psi^3$ must belong to PCOs applied to $\mathsf F_{w}$ or $\mathsf F_{\ol w}$, reducing the total number of summands to be considered.

Thanks to the picture changes applied to $\mathsf F_{w}$ or $\mathsf F_{\ol w}$, \emph H-momenta along $T^2_{1,2,3}$ are now conserved. 
For this to remain the case after picture changing $\phi^1,\, \phi^2$ or $A_\mu$, the PCOs need to `pair-up'. 
For example, if a summand contains the term where $e^\phi\partial Z_{\ol1}\ol \Psi^{\ol1}$ has been moved onto $\phi^1$, this needs to be accompanied by $e^\phi\partial\ol Z_{1} \Psi^{1}$ having been moved either onto $\phi^2$ or $A_\mu$. But again, this will always pull down at least one internal momentum, making the corresponding contribution zero.
Therefore, the picture changes of $\phi^1,\,\phi^2$ and $A_\mu$ are unavoidably along the $x^0x^1$- or $x^2x^3$-planes.

One of the possible \emph H-momentum assignments after picture changing \eqref{eq:H_mom_p} is
\be
\begin{matrix}\mathsf F_w(w_1):&+&+;&-&-&-;&+\\
\mathsf F_{\ol w}(w_2):&+&+;&-&-&-;&+\\
A_\mu(z_0):&--&--;&0&0&0;&0\\
\phi^1(z_1):&++&0;&++&0&0;&0\\
\phi^2(z_2):&--&0;&0&++&0;&0\\
\phi^3(z_3):&0&0;&0&0&++;&--\end{matrix}\label{eq:pco_a1_main}
\ee
which will be the only one discussed in the main text. For all the remaining possibilities, the reader is referred to Appendix \ref{app:pco_pos}. However, on a technical level, the computations are identical.

Picture changing $\mathsf F_{w,\ol w}$ in \eqref{eq:H_mom_p} along $T^2_3$ pulls down a factor of ${\partial \ol Z\ol\partial \ol Z}$. 
As internal momenta are zero, this is already the full $X^{8,9}$ correlator. 
Its quantum contribution vanishes, as both $Z$'s are `barred' (as opposed to $\vev{\partial Z\partial \ol Z}$). 
Thus, the amplitude can only be non-zero if $\vev{\partial \ol Z\ol\partial \ol Z}$ has a classical contribution.
This is the case here: the scalars and the open string $U(1)$ are sequestered from each other and thus the strings involved stretch between the points $A$ and $C$ or $D$ (\cf Fig. \ref{fig:tori_z4}). 
As there are no classical solutions of the string \textit{e.o.m.} with monodromies appropriate w.r.t. $\theta=(1,1,-2)/4$, $\mathcal N=1$ sectors do not contribute towards \eqref{eq:candidate}; non-zero contributions can only come from $\mathcal N=2$ and $\mathcal N=4$ sectors.
However, it is well known that gauge kinetic functions do not get loop contributions from $\mathcal N=4$ sectors, which can easily be checked explicitly; see App. \ref{app:noN4}. 
Thus, only the $\mathcal N=2$ sector will be relevant.

Repeating a similar argument for the \emph H-momenta of \eqref{eq:H_mom_m}, one concludes that classical contributions along $T^2_1$ and $T^2_2$ are required. Thus, in the case of \eqref{eq:H_mom_m} only the $\mathcal N=4$ sector can contribute. But due to the $\mathcal N=4$ SUSY these contributions vanish as well, as can be checked explicitly; see App. \ref{app:noN4}. Hence, only \eqref{eq:H_mom_p} needs to be considered.

Using \eqref{eq:corr_H} and \eqref{eq:corr_phi}, the fermionic correlator belonging to \eqref{eq:pco_a1_main} is easily found to be
\begin{align}
\mathcal A\propto &\frac{\vartheta_1(w_{12})\vartheta_1(z_{02})}{\vartheta_1(w_1-z_0)\vartheta_1(w_2-z_0)\vartheta_1(w_1-z_2)\vartheta_1(w_2-z_2)\vartheta_1(z_{01})\vartheta_1(z_{12})}\nonumber\\
&\times\sum_\ab c_\ab\vartheta_\ab\big(\textstyle{\frac{w_1}2+\frac{w_2}2}-z_0+z_1-z_2\big)\vartheta_\ab\big(\textstyle{\frac{w_1}2+\frac{w_2}2}-z_0\big)\label{eq:spin_corr_no_sum}\\
&\phantom{\times\sum_\ab}\times\vartheta_\ab\big(\textstyle{-\frac{w_1}2-\frac{w_2}2}+z_1+\theta_1\big)\vartheta_\ab\big(\textstyle{-\frac{w_1}2-\frac{w_2}2}+z_2+\theta_2\big)\nonumber.
\end{align}
In the above, the common notation $z_{ij}\equiv z_i-z_j$ has been introduced. By noting that $\theta_3=-1$ and using \eqref{eq:th_1_shft}, one sees that the $H^5$ and $\phi$ correlators cancel each other (the occurring signs are absorbed into $c_\ab$).

As mentioned above, there is an internal classical contribution:
\be
\mathcal A\propto\vev{\partial \ol Z^{\ol 3}(w_1)\ol \partial \ol Z^{\ol 3}(w_2)}_{cl}.\label{eq:class}
\ee
When evaluating this contribution further down, it is in principle necessary to include `image-branes' in order to account for the orbifold twist. This is optional in this particular case, as $Z^3\overset{\theta}{\rightarrow}-Z^3$, a sign that cancels itself in \eqref{eq:class}.

A classical solution corresponding to strings stretching from $A$ to $C$ or $D$ is
\be
Z^3(z,\ol z)=\sqrt{\frac{\ap\tilde T_2}{2U_2}}\big((n+x)+ U(m+y)\big)(z+\ol z),\label{eq:sol_class}
\ee
where $n,m$ are integers corresponding to winding solutions and $x=1/2,\,y=0$ for $C$ and $x=1/2,\,y=1/2$ for $D$. $\vev{\partial \ol Z^{\ol 3}\ol\partial \ol Z^{\ol 3}}_{cl}$ is then found by evaluating (say) $\partial \ol Z^{\ol 3}\ol\partial \ol Z^{\ol 3}$ given \eqref{eq:sol_class}, weighting the result by its action $e^{-S_{cl}}$
\be
S_{cl}=\frac t{4\pi}\frac{\tilde T_2}{U_2}\big|(n+x)+U(m+y)\big|^2\label{eq:S_cl}
\ee
and summing over all windings (see App. \ref{app:id} for more details).

Along the non-compact directions, picture changing \eqref{eq:H_mom_p} to \eqref{eq:pco_a1_main} does not give rise to factors of $\partial Z/\partial X$. Thus the $X$-correlator is simply the Koba-Nilsen factor:
\begin{align}
\Pi_X=&\vev{e^{ip\cdot X}e^{ik_0\cdot X}e^{ik_1\cdot X}e^{ik_2\cdot X}e^{ik_3\cdot X}}\nonumber\\
=&\prod_{i,a}\Bigg|\frac{\vartheta_1(w_a-z_{i})}{\vartheta_1^\prime(0)}\exp\bigg[-\pi\frac {\im^2(w_a-z_{i})}{\tau_2}\bigg]\Bigg|^{\ap k_i\cdot p}\nonumber\\
&\times\prod_{i<j}\Bigg|\frac{\vartheta_1(z_{ij})}{\vartheta_1^\prime(0)}\exp\bigg[-\pi\frac {\im^2(z_{ij})}{\tau_2}\bigg]\Bigg|^{2\ap k_i\cdot k_j}\label{eq:koba_nilsen}
\end{align}
Finally, the amplitude is also dressed by a kinematic and a CP factor
\begin{align}
\mathcal A\propto &\tr\big[\gamma_\theta^A\lambda^1\lambda^2\lambda^3\big]\cdot\tr\big[(\gamma_{\theta}^{C,D})^\dagger Q^{C,D}_{tw}\big]\cdot\Big\{\big(\mathsf F_{\mu\nu}(\varepsilon \sigma^{\mu\nu})^{+,+}\big)(\ol k_0)_{ 0}\ol \xi_1(k_1)_{\ol0}(\ol k_2)_0\Big\}\nonumber\\
\propto&\tr\big[\gamma_\theta^A\lambda^1\lambda^2\lambda^3\big]\cdot\tr\big[(\gamma_{\theta}^{C,D})^\dagger Q^{C,D}_{tw}\big]\cdot
\Big\{\big(\zeta_{\ol 1}\ol \xi_1\big)\big(p_{\ol 0}(\ol k_0)_0\big)-\big(\zeta_{\ol 0}(\ol k_0)_0\big)\big(p_{\ol 1}\ol \xi_1\big)\Big\}
\big((k_1)_{\ol0}(\ol k_2)_0\big)\label{eq:kin_factor}
\end{align}
The CP factor written above is the one corresponding to $\im (z_1)\leq \im(z_2)\leq \im(z_3)$, as depicted in Fig. \ref{fig:annulus}. According to the prescription by Douglas and Moore \cite{Douglas:1996sw}, it will need to be adapted when summing over all cyclic orderings of $z_1$, $z_2$ and $z_3$. 

The amplitude also comes with a factor of
\be
\go\bigg[2\go\ap\Big({\frac{2}{\ap}}\Big)^{1/2}\bigg]^3\gs \frac2\ap \frac1{2^2}\sqrt\ap=2^{7/2}g_s^{3}\ap\label{eq:gs_&_2}
\ee
from the prefactors and the picture changing.

\subsubsection{Factorization, Monodromies and Spin-Sums}\label{sub_sec:spin_sum}
The CFT-correlator having been evaluated in the previous section, the next goal is to fix the coefficients $c_\ab$ in \eqref{eq:spin_corr_no_sum} and subsequently perform the spin sum. This can be done by employing the strategy of \cite{Atick:1986rs}:
\begin{enumerate}
    \item Using the OPEs \eqref{eq:H_OPE}, the $H/\phi$-correlator of \eqref{eq:H_mom_p} is factorized onto the empty partition function \eqref{eq:A_N2}. This is done by moving all VOs to one point.
    \item The overall scale and some of the phases of the constants $c_\ab$ in \eqref{eq:spin_corr_no_sum} are fixed by comparing the result from 1. to \eqref{eq:A_N2}.
    \item The remaining phases of $c_\ab$ are fixed by moving VOs around the annulus and requiring that the full amplitude has the correct monodromy w.r.t. the $\theta$ branch cut.
\end{enumerate}
Moving all VOs to one point can be achieved by taking the limit
\be
w_1\rightarrow w_2\rightarrow z_0\rightarrow z_1\rightarrow z_2\rightarrow z_3 \label{eq:limes}
\ee
from left to right, \ie first moving $w_1\rightarrow w_2$, then $w_2\rightarrow z_0$, \textit{etc}. Using \eqref{eq:H_OPE}, one finds the following for $H_{1,2}$:
\begin{align}
 \vev{e^{iH_1(w_1)/2}e^{iH_1(w_2)/2}e^{-iH_1(z_0)}e^{-iH_1(z_1)}e^{iH_1(z_2)}}_\ab&=w_{12}^{1/4}(w_2-z_0)^{-1}z_{12}^{-1} \vev 1_\ab\\
 \vev{e^{iH_2(w_1)/2}e^{iH_2(w_2)/2}e^{-iH_2(z_0)}}_\ab&=w_{12}^{1/4}(w_2-z_0)^{-1} \vev 1_\ab
\end{align}
The corresponding expressions for $H_{3,4}$ are found by replacing $(w_2-z_0)^{-1}$ with $z_{01}^{-1}$ and $z_{12}^{-1}$ respectively. As the reader may easily convince themselves by comparing \eqref{eq:H_OPE} to \eqref{eq:phi_OPE}, the $H_5$ and $\phi$ OPEs cancel each other out. Collecting all terms from all five complex planes (plus the ghosts) yields
\be
\sim \frac{w_{12}}{(w_2-z_0)^2z_{01}z_{12}^2}\vev1_\ab,\label{eq:lim_1}
\ee
which is to be compared with the result of taking the limit \eqref{eq:limes} of \eqref{eq:spin_corr_no_sum}:
\be
\sim\frac 1{\big[\vartheta_1^\prime(0)\big]^4}\frac{w_{12}}{(w_2-z_0)^2z_{01}z_{12}^2}c_\ab\big(\vartheta_\ab(0)\big)^2\vartheta_\ab(\theta_1)\vartheta_\ab(\theta_2).\label{eq:lim_2}
\ee
The empty $\mathcal N=2$ annulus was given in \eqref{eq:A_N2}, but is repeated here for convenience:
\begin{multline}
\vev 1\sim\frac1{(4\pi^2\ap t)^2\eta^6}\frac{4\sin \pi \theta_1\,\sin \pi \theta_2}{\vartheta_1(\theta_1)\vartheta_1(\theta_2)}\\\times\Big\{\big(\vartheta_3(0)\big)^2\vartheta_3(\theta_1)\vartheta_3(\theta_2)-\big(\vartheta_4(0)\big)^2\vartheta_4(\theta_1)\vartheta_4(\theta_2)+\big(\vartheta_2(0)\big)^2\vartheta_2(\theta_1)\vartheta_2(\theta_2)\Big\}\label{eq:A_N2_full}.
\end{multline}
The annulus measure, the classical part and the CP-factor have been dropped. By comparing \eqref{eq:lim_1}, \eqref{eq:lim_2} and \eqref{eq:A_N2_full}, one immediately finds 
\begin{align}
    c_3=&c_{(00)}=\frac{\big(\vartheta_1^\prime(0)\big)^4}{(4\pi^2\ap t)^2\eta^6}\frac{4\sin \pi \theta_1\,\sin \pi \theta_2}{\vartheta_1(\theta_1)\vartheta_1(\theta_2)}\\
    c_3=&c_2=-c_4=\pm c_1\label{eq:c234}
\end{align}
where the vacuum contributions due to $X$-fields have been included into $c_\ab$.

The left-moving part of $\mathsf F_w$ is insensitive to the $\mathcal N=2$ twist when moving around the annulus once, \ie $w_1\rightarrow w_1+\tau$ (\cf eq. \eqref{eq:thank_good}). Requiring this allows one to fix the sign of $c_1=c_{(11)}$. Using \eqref{eq:th_tau_shft}, one finds that the spin-structure-independent part picks up the following `phase':
\begin{equation}
w_1\rightarrow w_1+\tau:(-1)\exp(i\pi \tau)\exp\big[2\pi i(w_1+w_2-z_0-z_1)\big].\label{eq:sh_sid}
\end{equation}
Similarly for the spin-structure-dependent part, and now with the help of \eqref{eq:th_htau_shft}, one finds 
\be
w_1\rightarrow w_1+\tau:\big(\exp(-i\pi/4)\big)^4\exp\big[-2\pi(w_1+w_2-z_0-z_2)\big]\underbrace{\exp\big(i\pi(\theta_1+\theta_2)\big)}_{=-1}.\label{eq:sh_sd}
\ee
On top of the above prefactor, the shift $w_1\rightarrow w_1+\tau$ exchanges $\vartheta_{(11)}=\vartheta_1\leftrightarrow\vartheta_{(01)}=\vartheta_4$ and $\vartheta_{(10)}=\vartheta_2\leftrightarrow\vartheta_{(00)}=\vartheta_3$ in the spin-structure-dependent part (\cf \eqref{eq:th_htau_shft}). The two factors \eqref{eq:sh_sid} and \eqref{eq:sh_sd} cancel precisely. Thus, \eqref{eq:spin_corr_no_sum} is periodic only if $c_1=c_4$. As a nice sanity check, periodicity also requires $c_2=c_3$, which is indeed the case in \eqref{eq:c234}. 

In order to perform the spin sum, one would wish to apply \eqref{eq:spin_sum}. However, this requires 
\be
-c_3=c_1=c_2=c_4.
\ee
One way to rectify the sign of $c_2$ is to add $1$ to one of the $\vartheta_\ab$ terms of \eqref{eq:spin_corr_no_sum}:
\be
\vartheta_\ab\big(\textstyle{\frac{w_1}2+\frac{w_2}2}-z_0\big)\rightarrow\vartheta_\ab\big(\textstyle{\frac{w_1}2+\frac{w_2}2}-z_0+1\big).
\ee
By consulting \eqref{eq:th_1_shft}, this flips the sign of $c_1$ and $c_2$. Correcting the newly introduced minus of $c_1$ is then achieved by introducing an overall minus to one of the arguments of $\vartheta_\ab$ in \eqref{eq:spin_corr_no_sum} ($\vartheta_1$ is odd while $\vartheta_{2,3,4}$ are all even as seen by inspecting \eqref{eq:theta1} to \eqref{eq:theta4}):
\be
\vartheta_\ab\big(\textstyle{\frac{w_1}2+\frac{w_2}2}-z_0+z_1-z_2\big)\rightarrow \vartheta_\ab\big(\textstyle{-\frac{w_1}2-\frac{w_2}2}+z_0-z_1+z_2\big).
\ee
These manipulations yield
\begin{align}
    &\sum_{\ab}\eta_\ab\vartheta_\ab\big(\textstyle{-\frac{w_1}2-\frac{w_2}2}+z_0-z_1+z_2\big)\vartheta_\ab\big(\textstyle{\frac{w_1}2+\frac{w_2}2}-z_0+1\big)\nonumber\\
    &\phantom{\sum}\times\vartheta_\ab\big(\textstyle{-\frac{w_1}2-\frac{w_2}2}+z_1+\theta_1\big)\vartheta_\ab\big(\textstyle{-\frac{w_1}2-\frac{w_2}2}+z_2+\theta_2\big)\\   =&-2\vartheta_1\big(z_{10}+\textstyle{\frac{\theta_1}2+\frac{\theta_2}2+\frac12}\big)\vartheta_1\big(z_0+z_2-w_1-w_2+\textstyle{\frac{\theta_1}2+\frac{\theta_2}2-\frac12}\big)\nonumber\\
   &\phantom{-2}\times\vartheta_1\big(z_{21}\textstyle{-\frac{\theta_1}2+\frac{\theta_2}2+\frac12}\big)\vartheta_1\big(\textstyle{\frac{\theta_1}2-\frac{\theta_2}2+\frac12}\big),\label{eq:sum_done}
\end{align}
where, finally, \eqref{eq:spin_sum} could be applied. So far, the computation would have been identical for some of the $\mathcal N=2$ sectors of (say) the $T^6/\mathbb Z_6^\prime$ orbifold. If one takes advantage of performing the computation in a $\tz$ background, \ie of the fact that $\theta=(1/2,1/2,-1)$ \eqref{eq:sum_done} simplifies further to
\be
+2\vartheta_2(0)\vartheta_2(z_{21})\vartheta_1(z_{01})\vartheta_1({z_0+z_2-w_1-w_2}).
\ee
The $\tz$ background also simplifies the normalization factor of the amplitude:
\be
\frac{4\sin \pi \theta_1\,\sin \pi \theta_2}{\eta^6\vartheta_1(\theta_1)\vartheta_1(\theta_2)}=\frac{16\pi^2}{\big(\vartheta_1^\prime(0)\vartheta_2(0)\big)^2}.
\ee
Now one can assemble the full result of this subsection:
\begin{align}
    \mathcal A=&\int\frac{dt}{2t}d^2w\,dz_0dz_1dz_2dz_3\frac{32\pi^2}{(4\pi^2\ap t)^2}\frac{\big(\vartheta_1^\prime(0)\big)^2}{\vartheta_2(0)}\vev{\partial \ol Z^{\ol 3}(w)\ol\partial \ol Z^{\ol 3}(-\ol w)}_{cl}\nonumber\\
    &\phantom\int\times\frac{\vartheta_2(z_{12})}{\vartheta_1(z_{12})}\frac{\vartheta_1(w+\ol w)\vartheta_1(w-\ol w-z_0-z_2)\vartheta_1(z_{02})}{|\vartheta_1(w-z_0)|^2|\vartheta_1(w-z_2)|^2}\big((k_1)_{\ol0}(\ol k_2)_0\big)\Pi_X.\label{eq:amp_corr_fnl}
\end{align}
In the above $w_1=w$ and $w_2=-\ol w$ have been reinstated. The CP-trace and some of the kinetic prefactors have been suppressed, however, it will turn out to be convenient to have left $(k_1)_{\ol0}(\ol k_2)_0$ explicit.  

It is possible to further simplify \eqref{eq:amp_corr_fnl} by fixing $z_0=1/2$ using the CKV of the annulus: 
\begin{align}
    \mathcal A=&-\int\frac{dt}{4}d^2w\,dz_1dz_2dz_3\frac{32\pi^2}{(4\pi^2\ap t)^2}\vev{\partial \ol Z^{\ol 3}(w)\ol\partial \ol Z^{\ol 3}(-\ol w)}_{cl}\big((k_1)_{\ol0}(\ol k_2)_0\big)\nonumber\\
    &\phantom\int\times\frac{\vartheta_2(z_{12})}{\vartheta_2(0)}\frac{\vartheta_1^\prime(0)}{\vartheta_1(z_{12})}\frac{\vartheta_1^\prime(0)\vartheta_1(w+\ol w)\vartheta_2(w-\ol w-z_2)\vartheta_2(z_{2})}{|\vartheta_2(w)|^2|\vartheta_1(w-z_2)|^2}\Pi_X.\label{eq:amp_corr_fnl_s}
\end{align}
\subsection{The Boundaries of Punctured Moduli Space}\label{sub_sec:pinch}
Given \eqref{eq:amp_corr_fnl_s}, the next task is easily stated: perform the integrals over $t,\,w$ and $z_i$. In practice, however, this is not quite straightforward. 
Two observations facilitate the following steps significantly. First, for the purpose of phenomenology one is really only interested in the limit of small $\ap$. 
Second, and more importantly, the coupling \eqref{eq:candidate} is second order in derivatives, while \eqref{eq:amp_corr_fnl} is (of course including the full kinematic factor of \eqref{eq:kin_factor}) symbolically $D^4$. Thus, contributions of \eqref{eq:amp_corr_fnl} towards \eqref{eq:candidate} can only come from the boundary of the punctured moduli space over which one is required to integrate.

This is of course a well-known phenomenon. As an example, \cite{Antoniadis:2002cs} investigates the masses of $U(1)$s in the context of type I strings. The correlators investigated by these authors are schematically $D^2$ instead of $D^0$. The mass terms come from the $t\rightarrow0$ region of (punctured) moduli space. 

After having fixed $z_0$, the integral in \eqref{eq:amp_corr_fnl_s} is real six-dimensional\footnote{In practice five-dimensional: $z_3$ only enters $\Pi_X$ and thus is not expected to contribute to the result at leading order in $\ap$.}. 
Thus, it is in principle required to investigate all codimension one to six boundaries. In practice though, only those of codimension one and two will be done explicitly and an argument will be given why the lower-dimensional boundaries are not relevant\footnote{This may very well be an oversimplification. It would therefore be interesting to repeat the following computations by more systematic methods, as developed in \eg \cite{Broedel:2014vla,Mafra:2019ddf}. }.

As $\vartheta$-functions have no poles, the only origin of divergences in the low momentum \& leading $\ap$ regime can come from the denominators of \eqref{eq:amp_corr_fnl_s} or the long strip/thin tube limit: $z_{12}\rightarrow0$, $t\rightarrow0$, $t\rightarrow\infty$, $w\rightarrow1/2$ or $w\rightarrow z_2$. On their own, the first three are of real codimension five, while the latter two are of codimension four.

\subsubsection{The \texorpdfstring{$t\rightarrow\infty,0$}{t->0,inf} Boundary}\label{sub_sec:t_boundary}

From Fig. \ref{fig:tori_z4} or equation \eqref{eq:S_cl} it is immediately clear that $S_{cl}\neq0$, as the strings involved always stretch over a non-zero distance. Thus, the classical contributions have the potential to regulate both the IR $t\rightarrow\infty$ and UV $t\rightarrow0$ limits. 

In order to be explicit about the large or small $t$ behaviour, it is helpful to redefine the VO coordinates as follows:
\be
z_i=i\tau_2\nu_i,\quad w=x+i\tau_2\omega,\quad x\in[0,1/2]\,\,\&\,\,\nu_i,\omega\in[0,1].
\ee
The change of variables results in
\begin{align}
    \mathcal A=&-\int\frac{dt}{4}\bigg(\frac t2\bigg)^4dx\,d\omega\,d\nu_1d\nu_2d\nu_3\frac{32\pi^2}{(4\pi^2\ap t)^2}\vev{\partial \ol Z^{\ol 3}\ol\partial \ol Z^{\ol 3}}_{cl}\big((k_1)_{\ol1}(\ol k_2)_1\big)\Pi_X\nonumber\\
    &\phantom\int\times\frac{\vartheta_2(i\tau_2\nu_{12})}{\vartheta_2(0)}\frac{\vartheta_1^\prime(0)}{\vartheta_1(i\tau_2\nu_{12})}\frac{\vartheta_1^\prime(0)\vartheta_1(2x)\vartheta_2\big(i\tau_2(2\omega-\nu_2)\big)\vartheta_2(i\tau_2\nu_{2})}{|\vartheta_2(x+i\tau_2\omega)|^2\big|\vartheta_1\big(x+i\tau_2(\omega-\nu_2)\big)\big|^2}\label{eq:amp_lim}.
\end{align}

\noindent\underline{\textit{$t\rightarrow\infty$:}}

In this limit, and for generic locations of VOs, $q=\exp(-\pi t/2)$ becomes small, and $\vartheta_1$ and $\vartheta_2$ can be expanded according to \eqref{eq:theta1} and \eqref{eq:theta2}. The arrangement of $\vartheta$-functions in \eqref{eq:amp_lim} makes apparent that the universal factor of $2q^{1/4}$ cancels, leaving only an overall factor of $-\pi^2$. This yields
\begin{align}
    \mathcal A=&\pi^2\int\frac{dt}{4}\bigg(\frac t2\bigg)^4dx\,d\omega\,d\nu_1d\nu_2d\nu_3\frac{32\pi^2}{(4\pi^2\ap t)^2}\vev{\partial \ol Z^{\ol 3}\ol\partial \ol Z^{\ol 3}}_{cl}\big((k_1)_{\ol0}(\ol k_2)_0\big)\Pi_X\nonumber\\
    &\phantom\int\times\frac{\cos(i\pi\tau_2\nu_{12})\sin(2\pi x)\cos\big(i\pi\tau_2(2\omega-\nu_2)\big)\cos(i\pi\tau_2\nu_2)+\mathcal O(q^2)}{\sin(i\pi\tau_2\nu_{12})|\cos(\pi x+i\pi\tau_2\omega)|^2\big|\sin\big(\pi x+i\pi\tau_2(\omega-\nu_2)\big)\big|^2+\mathcal O(q^2)}.\label{eq:turncate_t_inf}
\end{align}
In the limit of large imaginary argument, the absolute values of sine and cosine grow exponentially:
\be
|\cos(x+iy)|\rightarrow\frac {e^{|y|}}2,\quad |\sin(x+iy)|\rightarrow\frac {e^{|y|}}2.
\ee
Hence
\begin{multline}
    \bigg|\frac{\cos(i\pi\tau_2\nu_{12})\sin(2\pi x)\cos\big(i\pi\tau_2(2\omega-\nu_2)\big)\cos(i\pi\tau_2\nu_2)+\mathcal O(q^2)}{\sin(i\pi\tau_2\nu_{12})|\cos(\pi x+i\pi\tau_2\omega)|^2\big|\sin\big(\pi x+i\pi\tau_2(\omega-\nu_2)\big)\big|^2+\mathcal O(q^2)}\bigg|\rightarrow\\
    \rightarrow 4\sin(2\pi x)\frac{e^{\pi\tau_2|\nu_{12}|}e^{\pi\tau_2|2\omega-\nu_2|}e^{\pi\tau_2|\nu_2|}}{e^{\pi\tau_2|\nu_{12}|}e^{2\pi\tau_2|\omega|}e^{2\pi\tau_2|\omega-\nu_2|}}\leq 4\sin(2\pi x).\label{eq:t_inf_conv}
\end{multline}
In the last step the triangle inequality was used\footnote{The attentive reader might protest here: it is not obvious that the implicit truncation in \eqref{eq:turncate_t_inf} to the first term in the sum of \eqref{eq:theta1} and \eqref{eq:theta2} is actually consistent. However, two tricks save the day. First one can shift the domains of $w,\nu_i\in[0,\tau_2]$ to $[-\tau_2/2,\tau_2/2]$, as the amplitude is (quasi) periodic. It is then easy to check that, except for $\vartheta_2(i\tau_2(2\omega-\nu_2))$, the second term is at most as big as the leading-order one. By replacing $|2\omega-\nu|\leftrightarrow3|2\omega-\nu|-2$ in \eqref{eq:t_inf_conv} one can subsequently check that the next higher order term is unproblematic as well, while the third-order term is always subdominant.}. 
Thus, for generic $x,\,\omega$ and $\nu_i$, \eqref{eq:amp_lim} approaches zero quickly due to $e^{-S_{cl}}$ damping the overall $t^2$; no contribution to \eqref{eq:candidate} can occur.

\noindent\underline{\textit{$t\rightarrow0$:}}

This limit is more subtle, as the classical contributions seemingly diverge. Explicitly $\vev{\partial \ol Z^{\ol 3}\ol\partial \ol Z^{\ol 3}}_{cl}$ is given by
\be
\ap\frac{\tilde T_2}{2U_2}\sum_{n,m}\big((n+x)+\ol U(m+y)\big)^2\exp\bigg[-\frac t{4\pi}\frac{\tilde T_2}{U_2}\big|(n+x)+U(m+y)\big|^2\bigg].\label{eq:Z_class}
\ee
The non-exponential part can be rewritten as follows:
\begin{multline}
    \big((n+x)+\ol U(m+y)\big)^2=\\=\underbrace{\big|(n+x)+\ol U(m+y)\big|^2}_{=(A)}-2iU_2\underbrace{\big((n+x)+\ol U(m+y)\big)(m+y)}_{=(B)}.
\end{multline}
Using \eqref{eq:poisson_master} and realizing that
\begin{align}
    \sum(A)\exp\{\dots\}=&-\frac{1}{\pi}\partial_{t^\prime}\Big(\sum\exp\{\dots\}\Big)\label{eq:classA},\\
    -2iU_2\sum(B)\exp\{\dots\}=&\frac{2iU_2}{\pi t^\prime}\partial_U\Big(\sum\exp\{\dots\}\Big).\label{eq:classB}
\end{align}
it is straightforward to perform Poisson resummation on \eqref{eq:Z_class}.
Equations \eqref{eq:classA} and \eqref{eq:classB} should be understood as written in terms of $t^\prime=t\tilde T_2/(4\pi^2U_2)$, in particular implying that $\partial_U$ in \eqref{eq:classB} only acts on the $U$ in the absolute value. See App. \ref{app:poisson_apli} for details. Taking the respective derivatives and collecting all the terms one arrives at:
\begin{align}
    \vev{\partial \ol Z^{\ol 3}\ol\partial \ol Z^{\ol 3}}_{cl}=&\ap\frac{\tilde T_2}{2U_2}\frac{1}{ U_2^3t^{\prime3}}
\sum_{l,k}e^{-2\pi ixk}e^{-2\pi iyl}\exp\bigg\{-\frac\pi{U_2^2t^\prime}\big|l +kU\big|^2\bigg\}\nonumber\\
&
\phantom{\ap\frac{\tilde T_2}{2U_2}\frac{1}{ U_2^3t^{\prime3}}}\times\Big(2(l+\ol Uk)(l+k U_1)-\big|l+U k\big|^2\Big).  \label{eq:ZZ_poisson}
\end{align}
When adding \eqref{eq:classA} and \eqref{eq:classB}, the potentially dangerous $\ell=k=0$ term cancels, even without invoking tadpole cancellation. 

Using \eqref{eq:th_t_to_l_1} and \eqref{eq:th_t_to_l_2}, one easily finds 
\begin{align}
    \mathcal A=&\int\frac{dt}{4}\bigg(\frac t2\bigg)^2dx\,d\omega\,d\nu_1d\nu_2d\nu_3\frac{32\pi^2}{(4\pi^2\ap t)^2}\vev{\partial \ol Z^{\ol 3}\ol\partial \ol Z^{\ol 3}}_{cl}\big((k_1)_{\ol0}(\ol k_2)_0\big)\Pi_X\nonumber\\
    &\phantom\int\times\frac{\exp\big(\pi\tau_2(2\omega-\nu_2)^2\big)\exp(\pi\tau_2\nu_2^2)}{\exp(2\pi\tau_2\omega^2)\exp\big(2\pi\tau_2(\nu_2-\omega)^2\big)}
    \frac{\big(\vartheta_1^\prime(0)\big)^2\vartheta_1\big(2i\textstyle{\frac{x}{\tau_2}}\big)}{\vartheta_1(\nu_{12})\big|\vartheta_1\big(i\textstyle{\frac{x}{\tau_2}}-\omega+\nu_2\big)\big|^2}\nonumber\\
    &\phantom\int\times\frac{\vartheta_4(\nu_{12})\vartheta_4(2\omega-\nu_2)\vartheta_{4}(\nu_2)}{\vartheta_4(0)\big|\vartheta_4(i\textstyle{\frac{x}{\tau_2}}-\omega)\big|^2}.
    \label{eq:t_inf_lim}
\end{align}
In the $\tau_2\rightarrow 0$ limit, the exponentials in the second line all go to one. By consulting \eqref{eq:theta4} and taking advantage of $|x|\leq1/2$ \& $q\rightarrow0$ the fraction in the last line is well approximated by $\sim1$. Last but not least
\begin{equation}
    \frac{\big(\vartheta_1^\prime(0)\big)^2\vartheta_1\big(2i\textstyle{\frac{x}{\tau_2}}\big)}{\vartheta_1(\nu_{12})\big|\vartheta_1\big(i\textstyle{\frac{x}{\tau_2}}-\omega+\nu_2\big)\big|^2}
    \rightarrow\pi^2\frac{i\cos^2(0)\sinh\big(\textstyle{2\pi\frac{x}{\tau_2}}\big)}{\sin(\pi\nu_{12})\big|\sin\big(i\pi\textstyle{\frac x{\tau_2}}-\pi\omega+\pi\nu_2\big)\big|^2}
    \rightarrow\frac{i\pi^2}{\sin(\pi\nu_{12})}.
\end{equation}
It is again straightforward to check that higher-order terms in the expansion \eqref{eq:theta1} are subdominant. Similar to the $t\rightarrow \infty$ limit, the classical part tames the rest of the amplitude, making it approach zero quickly for generic VO positions.

\subsubsection{\texorpdfstring{$z_{12}$}{z12}-Collision}\label{sub_sec:z12_collision}

Looking at equation \eqref{eq:amp_corr_fnl_s}, there is an obvious $z^{-1}_{12}$ pole, as in particular $\vartheta_2(z_{12})\rightarrow \vartheta_2(0)\neq 0$ for fixed $t$. However, for kinematics with $k_1\cdot k_2>0$, this is not an issue as the Koba-Nilsen factor $\Pi_X$ can regulate the logarithmic divergence. Combining \eqref{eq:koba_nilsen} and \eqref{eq:amp_corr_fnl_s}, one finds
\be
\frac{\vartheta_1^\prime(0)}{\vartheta_1(z_{12})}\Pi_X\sim\bigg(\frac{\vartheta_1(z_{12})}{\vartheta_1^\prime(0)}\bigg)^{-1+2\ap k_1\cdot k_2}\sim z_{12}^{-1+2\ap k_1\cdot k_2}.
\ee
As is nicely explained \textit{e.g.} in the Appendix of \cite{Zimmerman:2026jsj}, the integration of $z_{12}$ yields
\be
\int_{-L}^0 dz_{12}\,|z_{12}|^{-1+2\ap k_1\cdot k_2}g(z_{12})=i\frac{g(0)}{2\ap k_1\cdot k_2}+\mathcal O (\ap^0)\label{eq:pinch}
\ee
which is finite but has a potential pole when $k_1\cdot k_2\rightarrow0$. Luckily, \eqref{eq:amp_corr_fnl_s} has a compensating factor $(k_1)_{\ol0}(\ol k_2)_0$. This reduces the number of derivatives by two, and thus a contribution to \eqref{eq:candidate} appears.

Of course, this is well-known: \cite{Conlon:2010xb,Conlon:2010qy} use this extensively to perform amplitude computations similar to the one presented here; \cite{Berg:2016wux} noted that these pinches are sometimes essential to cancel propagating tachyons. This is also of great importance when investigating field theory limits of string amplitudes as in \eg \cite{Berg:2016fui,Berg:2026ufz}. While this trick often requires Minahaning, \ie deformation to non-physical (light-like) kinematics, this is not necessary here.

\begin{figure}[t]
    \centering
    \includegraphics[width=0.6\linewidth]{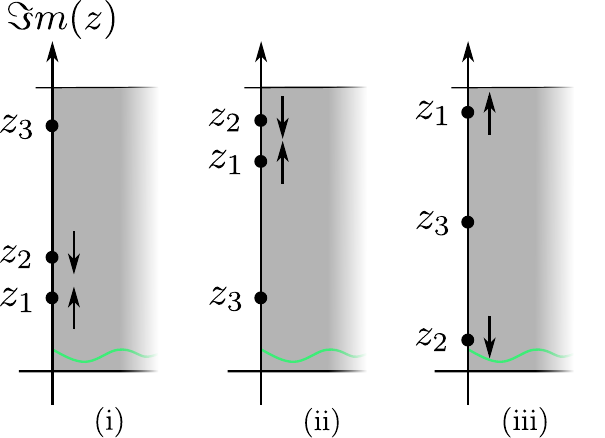}
    \caption{Cartoon of the three orderings of $\phi^{1,2,3}$ for which the CP-trace is non-zero. The arrows indicate the $z_{12}\rightarrow 0$ limit. Note that while for (i) and (ii) this collision can occur anywhere between zero and $\tau$, in (iii) $z_1$ needs to approach $\tau$ and $z_2\rightarrow0$.}
    \label{fig:ordering}
\end{figure}

There is, however, one added complexity. Following the prescription of Douglas and Moore \cite{Douglas:1996sw}, the full amplitude involves summing over all three cyclic orderings of $\phi^{1,2,3}$, while `keeping the branch cut fixed'; see Fig. \ref{fig:ordering}.
While for the orderings (i) and (ii) of Fig. \ref{fig:ordering} \eqref{eq:pinch} is essentially correct, this is not the case for (iii): (i) \& (ii) are codimension-one singularities, but (iii) is codimension-two in disguise and is finite even without help from $\Pi_X$. Intuitively, this is because in cases (i) and (ii) the VO collision is free to move along the boundary of the annulus, while it is `fixed' for (iii).

\subsubsection{\texorpdfstring{$w\rightarrow z_2$}{w->z2} \texorpdfstring{\&}{and} \texorpdfstring{$w\rightarrow 0$}{w->1/2} Boundaries}\label{sub_sec:w_pinch}

When moving $w$ to $z_2$ or $z_0=1/2$, the absolute values in the denominator of \eqref{eq:amp_corr_fnl_s} go to zero, and hence something interesting can happen. The relevant part of the amplitude is
\be
\frac{\vartheta_1(w+\ol w)}{|\vartheta_1(w-z_2)|^2}\quad\text{and}\quad\frac{\vartheta_1(w+\ol w)}{|\vartheta_2(w)|^2}.
\ee
Only the $w\rightarrow z_2$ case will be discussed, as $w\rightarrow1/2$ is essentially identical. As $w$ approaches $z_2$, it needs to approach the boundary of the annulus. As a consequence, $w+\ol w\rightarrow0$ and one has 
\be
\frac{\vartheta_1(w+\ol w)}{|\vartheta_1(w-z_2)|^2}\sim\frac{2\re(w-z_2)}{|w-z_2|^2}.\label{eq:w_pinch}
\ee
Writing $w-z_2=r e^{i\alpha}$, one can perform the local integration:
\be
\int d^2w\frac{\vartheta_1(w+\ol w)}{|\vartheta_1(w-z_2)|^2}
\sim2\int_0^\epsilon r\cdot dr\int_{-\pi/2}^{\pi/2} d\alpha\frac{2 \,r\cos\alpha}{r^2}=8\epsilon,
\ee
which is finite. Thus, these apparent singularities are unproblematic and cannot give contributions to \eqref{eq:candidate}. A similar argument was also presented in \cite{Conlon:2010qy}. There, however, the numerator contains a twist, \ie $\vartheta_1(w+\ol w+\theta)$. Thus, in their case the contribution is divergent and needs to be regulated, similarly to the $z_{12}\rightarrow0$ case.

\subsubsection{Comments on Higher Codimension Boundaries}

In principle, it is now possible to combine the various singularities of Subsections \ref{sub_sec:t_boundary}, \ref{sub_sec:z12_collision} and \ref{sub_sec:w_pinch} corresponding to increasingly higher codimension moduli space boundaries.

However, one does not expect new contributions to \eqref{eq:candidate} to emerge. 
Typically new kinetic structures arise when multiple divergences are combined. The analysis above shows that there is only one limit where a divergence occurs (namely $z_{12}\rightarrow0$).
Nevertheless, the order in which the various limits are taken (or equivalently from which direction one approaches the boundary of moduli space) could potentially give different low-energy interpretations, but will not be more singular than $(k_1\cdot k_2)^{-1}$. 

This is in contrast to the situations considered in \eg \cite{Ochirov:2013xba,Berg:2026ufz} investigating the field-theory limits of certain string amplitudes. 
The string integrands considered in these studies involve two or more singularities which need to be regulated by some finite choice of kinematics. 
In their context two subtleties emerge. 
First, a given string diagram decomposes itself into multiple Feynman diagrams (as described very nicely in \cite{Tourkine:2013rda}). In worldsheet language, this corresponds to the order in which the VOs are moved on top of each other. 
This, in turn, affects how the relevant momenta are bundled within $\Pi_X$ when resolving the divergences, subsequently reproducing the appropriate propagators. 
The second complication arises from potential higher-order contact terms, which manifest themselves by singularities disappearing in the field theory limit\footnote{In the notation of \cite{Berg:2026ufz}, this is the fact that $f^{(1)}(z;\tau)\overset{\rm f.t.}{\rightarrow}2\pi i\big(\nu-\sgn(\nu)/2\big)+\dots$, making the original pole in $z$ disappear.}.

From the discussion of the Appendix of \cite{Conlon:2009qa} or also Subsection \ref{sub_sec:T6Z4} the non-appearance of a pole when moving $w\rightarrow z_2$ is maybe not so surprising: As it involves moving a closed string VO to the boundary the appearance of a pole often corresponds to a closed string being emitted from the D-brane into the bulk. 
Such a string would be in the twisted sector, as \eqref{eq:amp_corr_fnl_s} is a $\mathcal N=2$ integrand. Obvious candidates include the blow-up K\"ahler moduli and twisted $B_{(2)}/C_{(2)}$ modes. 
It has been argued in \cite{Conlon:2009qa} that the latter does not couple to the $U(1)$ considered here. 
Taking advantage of \cite{Conlon:2011jq}, one can convince oneself that the disk amplitude scattering the blow-up moduli with $\phi^{1,2,3}$ is always zero. 
There are no complex structure blow-up moduli at the points $A$ to $D$, as explained in \cite{Lust:2005dy,Lust:2006zh,Lust:2006zg,Reffert:2006du}.

The situation here is also different to the one considered in \cite{Antoniadis:2002cs}. 
Unlike the amplitudes considered by Antoniadis, Kiritsis and Rizos, the amplitude considered here always involves strings of non-zero length, and divergences appearing in the UV- and IR-limits are regulated by the $\exp(-S_{cl})$ factor. 

While definitely appealing (in particular in anticipation of a few very interesting coincidences to be encountered in Sec. \ref{sub_sec:res}), the above argument is by no means a proof. It is therefore instructive to study a few examples in order to check that the above intuition is correct. 

\noindent\underline{\textit{$\{w\rightarrow z_2\}\cap\{z_{12}\rightarrow0\}$:}}

This is closely related to some of the interesting limits considered by \cite{Ochirov:2013xba,Berg:2026ufz}. Following these references and the tropical parametrization employed there, the following two limits can be considered:
\begin{align}
|z_{12}|\ll |w-z_2|:&&(w-z_2)=&e^{i\phi_1}e^{-\ell_1},&&z_{12}=-i(w-z_2)e^{-i\phi_1}e^{-\ell_2}=-ie^{-(\ell_1+\ell_2)}\label{eq:trop_1},\\
|w-z_2|\ll|z_{12}|:&& z_{12}=&-ie^{-\ell_1},&&(w-z_2)=+iz_{12}e^{i\phi_1}e^{-\ell_2}=e^{i\phi_1}e^{-(\ell_1+\ell_2)}.\label{eq:trop_2}
\end{align}
Depending on the parametrization/limit taken, the $z_{12}$ term becomes
\be
z_{12}^{-1+s_{12}}\rightarrow
\sim e^{+\ell_1+\ell_2}e^{-s_{12}(\ell_1+\ell_2)}
\quad\text{or}\quad
\sim e^{\ell_1}e^{-s_{12}\ell_1},\label{eq:z12_lim}
\ee
where $s_{12}=2\ap k_1\cdot k_2$. Equation \eqref{eq:w_pinch} becomes
\be
\frac{\vartheta_1(w+\ol w)}{|\vartheta_1(w-z_2)|^2}\rightarrow\sim 
\frac{2\cos \phi_1 \,e^{-\ell_1}}{e^{-2\ell_1}}
\quad\text{or}\quad
\sim \frac{2\cos \phi_2 \,e^{-(\ell_1+\ell_2)}}{e^{-2(\ell_1+\ell_2)}},\label{eq:w_lim}
\ee
while the integration measure becomes
\be
d^2w\,dz_{12}\rightarrow d\ell_1d\ell_2d\phi_1 e^{-3\ell_1}e^{-\ell_2}\quad\text{or}\quad d\ell_1d\ell_2d\phi_1 e^{-3\ell_1}e^{-2\ell_2}.\label{eq:dwdz_lim}
\ee
Combining equations \eqref{eq:z12_lim}, \eqref{eq:w_lim} and \eqref{eq:dwdz_lim} yields
\be
\int dz_{12}\, d^2w\,\mathcal I\sim\int d\phi_1d\ell_1d\ell_2\,\cos\phi_1\,e^{-\ell_1(1+s_{12})}e^{-s_{12}\ell_2}\sim\frac1{s_{12}(1+s_{12})}\label{eq:res_1}
\ee
in the $|z_{12}|\ll |w-z_2|$ limit and 
\be
\int dz_{12}\, d^2w\,\mathcal I\sim\int d\ell_1d\ell_2d\phi_2\,\cos\phi_2\,e^{-\ell_1(1+s_{12})}e^{-\ell_2}\sim \frac1{1+s_{12}}\label{eq:res_2}
\ee
for the $|w-z_2|\ll|z_{12}|$ case. This is precisely what was expected: equations \eqref{eq:res_1} \& \eqref{eq:res_2} have not given rise to a new type of pole. 
The order of the limits has had an effect, though: in equation \eqref{eq:res_2} $s_{12}^{-1}$ has disappeared, which can be understood from the fact that the tropical parametrization \eqref{eq:trop_1} prevents $z_{12}$ from causing a divergence.
Also, moving the lower integration-boundary of $\ell_1$ or $\ell_2$ closer to infinity for \eqref{eq:res_1} or \eqref{eq:res_2} respectively makes both contributions arbitrarily small.

\noindent\underline{\textit{$\{w\rightarrow z_2\}\cap\{t\rightarrow0\}$:}}

This is one of the boundaries of moduli space where one could be afraid that, on the basis of \cite{Antoniadis:2002cs}, a new pole appears. 
However, this is not the case as one can quickly infer from adapting \eqref{eq:t_inf_lim}. By noting that, in the $t\rightarrow\infty$ limit $\vartheta_1^\prime(0)/\vartheta_1(\nu_{12})$ stays finite for generic $\nu_{12}$, the relevant part is
\be
\frac{\vartheta_1^\prime(0)\vartheta_1\big(2i\textstyle{\frac{x}{\tau_2}}\big)}{\big|\vartheta_1\big(i\textstyle{\frac{x}{\tau_2}}-\omega+\nu_2\big)\big|^2}
\sim\frac{\tau_2\sin2i\pi \hat x}{\big|\sin(i\pi\hat x+\pi\nu_2-\pi\omega )\big|^2},\quad\hat x\equiv\frac x{\tau_2}.
\ee
The factor of $\tau_2$ comes from the integration measure.
What happens when the limit $t\rightarrow0$ is performed first is essentially already clear from Subsection \ref{sub_sec:t_boundary}. 
If the limits are taken the other way around, the local integration can still be done as in Subsection \ref{sub_sec:w_pinch}; everything is well behaved and finite.
Finally, taking $t\rightarrow 0$ makes the result vanish due to the exponential suppression (on top of the additional overall factor of $\tau_2$) of the classical contribution.

\subsection{Integration and Result}\label{sub_sec:res}

The conclusion from Section \ref{sub_sec:pinch} is that at leading order in $\ap$, the contributions to \eqref{eq:candidate} all come from the $z_{12}=0$ part of moduli space, and in particular from the orderings (i) and (ii) of Fig. \ref{fig:ordering}. Therefore, the next step is to perform the integration of \eqref{eq:amp_corr_fnl_s} in this particular limit. Thus
\begin{align}
 \mathcal A\sim&\tr(\gamma_{\theta^2}\lambda^1\lambda^2\lambda^3)\int_0^{\tau_2}dz_3\int^{z_3}_0d z_2\int_0^{z_2}dz_1 \int d^2w\,\mathcal I(z_{1,2,3},w)\nonumber\\
    &+\tr(\gamma_{\theta^2}\lambda^3\lambda^1\lambda^2)\int_0^{\tau_2}dz_2\int^{z_2}_0d z_1\int_0^{z_1}dz_3 \int d^2w\,\mathcal I(z_{1,2,3},w)\\
    =&\tr(\gamma_{\theta^2}\lambda^1\lambda^2\lambda^3)\Bigg[\int_0^{\tau_2}dz_3\int^{z_3}_0d z_2\int_{-z_2}^{0}dz_{12} \int d^2w\,\mathcal I(z_{12},z_2,z_3,w)\nonumber\\
    &\phantom{+\tr(\gamma_{\theta^2}\lambda^1\lambda^2\lambda^3)}+\int_0^{\tau_2}dz_2\int^{0}_{-z_2}d z_{12}\int_0^{z_{12}+z_2}dz_3 \int d^2w\,\mathcal I(z_{12},z_2,z_3,w)\Bigg],
\end{align}
where $\gamma_{\theta^2}\lambda^3=\lambda^3\gamma_{\theta^2}$ has been used, and $\mathcal I$ is given by
\begin{align}
\mathcal I=&-\frac{8\pi^2}{(4\pi^2\ap t)^2}\vev{\partial \ol Z^{\ol 3}(w)\ol\partial \ol Z^{\ol 3}(-\ol w)}_{cl}\frac{\vartheta_2(z_{12})}{\vartheta_2(0)}\frac{\vartheta_1^\prime(0)}{\vartheta_1(z_{12})}\Pi_X\nonumber\\
    &\phantom\int\times\frac{\vartheta_1^\prime(0)\vartheta_1(w+\ol w)\vartheta_2(w-\ol w-z_2)\vartheta_2(z_{2})}{|\vartheta_2(w)|^2|\vartheta_1(w-z_2)|^2}.
\end{align}
The $z_{12}$ integral can then immediately be performed using \eqref{eq:pinch}:
\begin{align}
 \mathcal A\sim&i\frac{\tr(\gamma_{\theta^2}\lambda^1\lambda^2\lambda^3)}{2\ap k_1\cdot k_2}\Bigg[\int_0^{\tau_2}dz_3\int^{z_3}_0d z_2 \int d^2w\,\tilde{\mathcal  I}(z_2,z_3,w)\nonumber\\
    &\phantom{+\tr(\gamma_{\theta^2}\lambda^1\lambda^2\lambda^3)}+\int_0^{\tau_2}dz_2\int_0^{z_2}dz_3 \int d^2w\,\tilde{\mathcal  I}(z_2,z_3,w)\Bigg]+\dots,
\end{align}
where the dots denote terms of higher order in $\ap$ and $\tilde{\mathcal I}$ is given by
\begin{equation}
\tilde{\mathcal I}=-\frac{8\pi^2\vev{\partial \ol Z^{\ol 3}\ol\partial \ol Z^{\ol 3}}_{cl}}{(4\pi^2\ap t)^2}
\frac{\vartheta_1^\prime(0)\vartheta_1(w+\ol w)\vartheta_2(w-\ol w-z_2)\vartheta_2(z_{2})}{|\vartheta_2(w)|^2|\vartheta_1(w-z_2)|^2}\Pi_X|_{z_1=z_2}.
\end{equation}
Keeping only leading-order terms in $\ap$, one can drop $\Pi_X$, which also makes $z_3$ fall out of the integral completely. As argued in more detail in App. \ref{app:pi}, the integral over $w$ seems to be miraculously independent of $\tau$ and $z_2$:
\begin{equation}
    \int d^2w\frac{\vartheta_1^\prime(0)\vartheta_1(w+\ol w)\vartheta_2(w-\ol w-z_2)\vartheta_2(z_{2})}{|\vartheta_2(w)|^2|\vartheta_1(w-z_2)|^2}=2\pi.
\end{equation}
The remaining integrations over $z_2$ and $z_3$ yield a factor of $t/2$ each, resulting in
\be
\mathcal A=-i\frac{\tr(\gamma_{\theta^2}\lambda^1\lambda^2\lambda^3)}{8\pi \ap^2}\frac{(k_1)_{\ol1}(\ol k_2)_1}{\ap k_1\cdot k_2}\int dt\vev{\partial \ol Z^{\ol 3}\ol\partial \ol Z^{\ol 3}}_{cl}.
\ee
It is straightforward to check that the other possibilities for picture changing of App. \ref{app:pco_pos} complete $(k_1)_{\ol0}(\ol k_2)_0$ to $k_1\cdot k_2$, cancelling the potential pole in the denominator. Written out, the remaining integral reads
\be
\frac\ap2\sum_{n,m}\int_0^\infty dt\frac{\tilde T_2}{U_2}\big((n+x)+\ol U(m+y)\big)^2\exp\bigg[-\frac t{4\pi}\frac{\tilde T_2}{U_2}\big|(n+x)+U(m+y)\big|^2\bigg].
\ee
In anticipation of Poisson resummation, it is convenient to introduce $t^\prime=t\tilde T_2/(4\pi^2U_2)$ as in Subsection \ref{sub_sec:t_boundary}:
 \be
2\ap\pi^2\sum_{n,m}\int_0^\infty dt^\prime\big((n+x)+\ol U(m+y)\big)^2\exp\Big[-\pi t^\prime\big|(n+x)+U(m+y)\big|^2\Big].\label{eq:int_class}
\ee
As a consequence of this relabelling, the size $\tilde T_2$ of the third two-torus has completely dropped out of the amplitude. On the one hand this was expected: If the amplitude considered here indeed gives rise to a term like \eqref{eq:candidate}, $\varepsilon$ is not allowed to depend on K\"ahler moduli $T^i$ due to the perturbatively exact shift symmetry of its axionic part. On the other hand, this is very surprising, as all intermediate steps of this Section needed to conspire to arrive at this result. In particular, it indicates that even if Subsection \ref{sub_sec:pinch} has overlooked contributions, the contributions found here seem self-consistent. 

It should be mentioned that such phenomena are not unheard of. For example, \cite{Bullimore:2010aj} observed this same coincidence when computing kinetic mixing between different open string $U(1)$s.

\begin{figure}[t]
    \centering
    \includegraphics[width=0.9\linewidth]{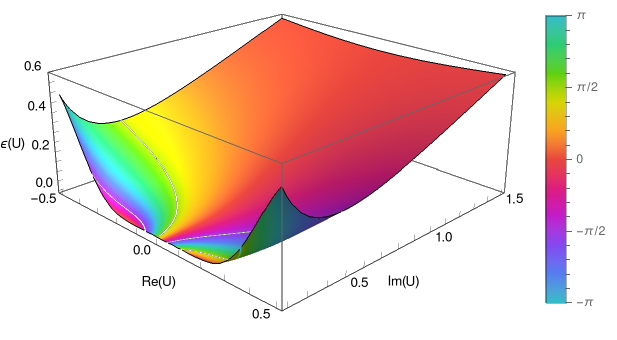}
    \caption{Plot of $\hat \varepsilon (U)$ as defined by \eqref{eq:eps_def}. $U$ takes values in $[-0.5,0.5]\times i[0.2,1.5]$, the absolute value is shown along the $z$-axis, while the colour encodes the phase. For simplicity $\tr[\gamma_{\theta}^IQ_{tw}^I]$ have been set to one.}
    \label{fig:eps}
\end{figure}

The evaluation of \eqref{eq:int_class} is, of course, straightforward. For efficient numerical evaluation, it is useful to split the integral over $t^\prime$ into two using an artificial cut-off $1/\Lambda^2$:
\be
\int_0^\infty dt^\prime\, \dots=\int_0^{1/\Lambda^2}dt^\prime \dots+\int_{1/\Lambda^2}^\infty dt^\prime\dots=\int_{\Lambda^2}^\infty \frac{d\ell^\prime}{\ell^{\prime2}}\dots+\int_{1/\Lambda^2}^\infty  dt^\prime\dots\,,
\ee
where the second equality anticipates the Poisson resummation of \eqref{eq:ZZ_poisson}. This leads to
\begin{align}
   \frac1{2\pi\ap}\int dt\vev{\partial \ol Z^{\ol 3}\ol\partial \ol Z^{\ol 3}}_{cl}=&\sum_{m,n}\frac{\big((n+x)+\ol U(m+y)\big)^2}{\big|(n+x)+U(m+y)\big|^2}\exp\Big[\frac{-\pi }{\Lambda^2}\big|(n+x)+U(m+y)\big|^2\Big]\nonumber\\
   &+\frac 1{U_2}\sum_{(k,l)\neq(0,0)}e^{-2\pi ixk}e^{-2\pi iyl}
   \bigg(2\frac{(l+\ol Uk)(l+k U_1)}{\big|l+U k\big|^2}-1\bigg)\nonumber\\
   &\phantom+\times\bigg(\Lambda^2+\frac{U_2^2}{\pi\big|l +kU\big|^2}\bigg)\exp\bigg[-\frac{\pi\Lambda^2}{U_2^2}\big|l +kU\big|^2\bigg].
\end{align}
The full amplitude involves contributions from the $C$ and $D$ singularities. Thus, it is convenient to define
\be
\hat\varepsilon(U)\equiv\frac1{8\pi\ap}\int dt\Big[\tr[\gamma_{\theta^2}^CQ_{tw}^C]\vev{\partial \ol Z^{\ol 3}\ol\partial \ol Z^{\ol 3}}_{cl}^C-\tr[\gamma_{\theta^2}^DQ_{tw}^D]\vev{\partial \ol Z^{\ol 3}\ol\partial \ol Z^{\ol 3}}_{cl}^D\Big].\label{eq:eps_def}
\ee
A plot of $\hat\varepsilon(U)$ is shown in Fig. \ref{fig:eps}. From the Figure it is clear that its values can span a wide range depending on $U$:
\be
0\lesssim |\hat\varepsilon(U)|\lesssim 0.6\,.
\ee
Reintroducing the dropped factors of \eqref{eq:kin_factor} and \eqref{eq:gs_&_2}:
\be
\mathcal A=c\,{2^{7/2}}\frac{g_s^3}\ap\tr\big[\gamma_\theta^A\lambda^1\lambda^2\lambda^3\big]\hat\varepsilon(U)\big((p\cdot k_0)(\zeta\cdot\xi)-(p\cdot\xi )(k_0\cdot\zeta)\big)+\dots,\label{eq:final}
\ee
where $c$ is a number associated with canonical normalization of the involved fields, to be discussed in the next section. Also, the kinematic factor \eqref{eq:kin_factor} has been completed to form the only possible singlet. 

\section{The SUGRA EFT and two Consistency Checks}\label{sec:eft}

The computation of Sec. \ref{sec:amp} is somewhat delicate, and so is the process of translating amplitudes into EFT-operators; it would be reassuring if \eqref{eq:candidate} and \eqref{eq:final} pass a few consistency checks. In this Section two such checks will be presented. The first check involves searching for a further interaction whose presence is expected from supersymmetry. The second check tests whether the volume scaling expected from the low-energy SUGRA EFT is reproduced by the amplitude computation. 

\subsection{A SUSY Sanity Check}\label{sub_sec:pauli}

If \eqref{eq:candidate} is indeed the correct superspace operator to reproduce the result of the previous section, further terms are expected. Performing the rigid superspace $\int d^2\theta$ integration, one finds
\be
\int d^2\theta\,\varepsilon(U,S)\tr(\Phi^1\Phi^2\Phi^3)\mathcal W^\alpha_{Y}\mathcal W_\alpha^{RR}\sim\tr(\phi^1\phi^2\psi^3)\sigma^{\mu\nu}\lambda_{D3}\mathsf F_{\mu\nu}+\dots\,.\label{eq:pauli}
\ee
Hence, the annulus amplitude involving $\phi^1$, $\phi^2$, $\psi^3$, $\lambda_{D3}$ and $\mathsf F^{RR}_{\mu\nu}$ is expected to yield an integrand identical to \eqref{eq:amp_corr_fnl_s}. This is indeed the case.

A corresponding $H$-momentum assignment is 
\be
\begin{matrix}
\mathsf F_w(w_1):&+&+;&-&-&+;&-\\
\mathsf F_{\ol w}(w_2):&+&+;&-&-&+;&-\\
\lambda_{D3}(z_0):&-&-;&+&+&+;&-\\
\phi^1(z_1):&0&0;&++&0&0;&--\\
\phi^2(z_2):&0&0;&0&++&0;&--\\
\psi^3(z_3):&-&-;&-&-&+;&-\end{matrix}
\ee
Counting charges, one sees that only four PCOs are necessary. A convenient choice is to apply them to $\mathsf F_{w,\ol w},\phi^{1,2}$. By similar arguments to those in Subsection \ref{sub_sec:H-mom}, the PCOs on the RR-photon need to be applied to the last two-torus, while the scalar ones need to occur along the non-compact four dimensions. Thus
\be
\begin{matrix}\mathsf F_w(w_1)&+&+;&-&-&-;&+\\
\mathsf F_{\ol w}(w_2)&+&+;&-&-&-;&+\\
\lambda_{D3}(z_0)&-&-;&+&+&+;&-\\
\phi^1(z_1)&++&0;&++&0&0;&0\\
\phi^2(z_2)&--&0;&0&++&0;&0\\
\psi^3(z_3)&-&-;&-&-&+;&-\end{matrix}\label{eq:h-mom-pauli-pco}
\ee
which again brings down the classical factor $\vev{\partial \ol Z^{\ol 3}\ol\partial \ol Z^{\ol 3}}_{cl}$ and a factor $(k_1)_{\ol0}(\ol k_2)_0$. Prior to the spin-sum, \eqref{eq:h-mom-pauli-pco} yields
\be
\frac{\vartheta_1(w_{12})\vartheta_1(z_{02})}{\vartheta_1(w_1-z_0)\vartheta_1(w_2-z_0)\vartheta_1(w_1-z_2)\vartheta_1(w_2-z_2)\vartheta_1(z_{12})\vartheta_1(z_{13})}
\ee
and
\begin{multline*}
\vartheta_\ab\big(\textstyle{\frac{w_1}{2}}+\textstyle{\frac{w_2}{2}}-\textstyle{\frac{z_0}{2}}+z_1-z_2-\textstyle{\frac{z_3}{2}}\big)\vartheta_\ab\big(\textstyle{\frac{w_1}{2}}+\textstyle{\frac{w_2}{2}}-\textstyle{\frac{z_0}{2}}-\textstyle{\frac{z_3}{2}}\big)\\\vartheta_\ab(-\textstyle{\frac{w_1}{2}}-\textstyle{\frac{w_2}{2}}+\textstyle{\frac{z_0}{2}}+z_1-\textstyle{\frac{z_3}{2}}+\theta_1)\vartheta_\ab(-\textstyle{\frac{w_1}{2}}-\textstyle{\frac{w_2}{2}}+\textstyle{\frac{z_0}{2}}+z_2-\textstyle{\frac{z_3}{2}}+\theta_2)
\end{multline*}
for the spin-structure-independent and -dependent parts respectively. The ghost and $T^2_3$ correlators have cancelled; $\theta_3=-1$ was used. Applying the usual OPEs in the limit $w_1\rightarrow w_2\rightarrow \dots\rightarrow z_3$, one finds
\be
\mathcal A\sim \frac{w_{12}}{(w_2-z_0)^2z_{12}^2z_{23}}\vev 1_\ab
\ee
and 
\be
\mathcal A\sim\big[\vartheta_1^\prime(0)\big]^{-4} \frac{w_{12}}{(w_2-z_0)^2z_{12}^2z_{23}}\vartheta_\ab^2(0)\vartheta_\ab(\theta_1)\vartheta_\ab(\theta_2).
\ee
The relative signs can now be fixed by comparison with \eqref{eq:A_N2_full} and requiring periodicity when moving \eg $\psi^3(z_3)$ once around the annulus. The spin sum can be evaluated with the same tricks as in Subsection \ref{sub_sec:spin_sum} and yields 
\be
\sim 2\vartheta_1(z_{13})\vartheta_1(w-\ol w-z_0-z_2)\vartheta_2(z_{12})\vartheta_2(0).
\ee
Assembling the full fermionic correlator gives
\begin{multline}
\frac{\vartheta_1(w+\ol w)\vartheta_1(z_{02})\vartheta_{1}(w-\ol w-z_0-z_2)\vartheta_1(z_{13})\vartheta_2(z_{12})}{|\vartheta_1(w-z_0)|^2|\vartheta_1(w-z_2)|^2\vartheta_1(z_{12})\vartheta_{1}(z_{13})}\\
=\frac{\vartheta_1(w+\ol w)\vartheta_1(z_{02})\vartheta_{1}(w-\ol w-z_0-z_2)\vartheta_2(z_{12})}{|\vartheta_1(w-z_0)|^2|\vartheta_1(w-z_2)|^2\vartheta_1(z_{12})},\label{eq:amp_pauli}
\end{multline}
which agrees with \eqref{eq:amp_corr_fnl_s}.

\subsection{Volume Dependence}

The low-energy SUGRA for matter originating from D3s at singularities is, of course, well-known. It has, for example, been derived in \cite{Lust:2004cx} from disk amplitudes or in \cite{Ibanez:1998rf} by duality with the type I superstring. The K\"ahler potential for the untwisted moduli is given by 
\be
K=-\log\big(S+\ol S\big)-\sum_{i=1}^3\log\big(T^i+\ol T^{\ol\imath}\big)-\log\big(U+\ol U\big).
\ee
The matter part is given by
\be
K_{matter}=\sum_{i=1,2}\frac{|\Phi^i|^2}{T^i+\ol T^{\ol \imath}}+\frac{|\Phi^3|^2}{\big(T^3+\ol T^{\ol 3}\big)\big(U+\ol U\big)}.
\ee
If the amplitude of Sec. \ref{sec:amp} is (partially) described by the following term in the low-energy EFT 
\be
\int d^2\theta\,\varepsilon(U,S)\tr(\Phi^1\Phi^2\Phi^3)\mathcal W^\alpha_{Y}\mathcal W_\alpha^{RR}=\varepsilon\tr\big(\phi^1\phi^2\phi^3\big)\mathsf F^{\mu\nu}F^{D3}_{\mu\nu}+\dots\,,
\ee
the resulting contact interaction scales with the compactification volume once all involved fields have been properly normalised. Defining 
\be
2\varphi^{1,2}\sqrt{\re (T^{1,2})}=\phi^{1,2},\quad 2\varphi^3\sqrt{\re(T^3)\re(U)}=\phi^3,
\ee
in order to normalise kinetic terms, and making factors of $\Mp$ explicit, one finds
\begin{align}
    \varepsilon\tr\big(\phi^1\phi^2\phi^3\big)\mathsf F^{\mu\nu}F^{D3}_{\mu\nu}
    =&8\frac{\sqrt{\re(T^1)\re(T^2)\re(T^3)\re(U)}}{M_P^3}\varepsilon\tr\big(\varphi^1\varphi^2\varphi^3\big)\mathsf F^{\mu\nu}F^{D3}_{\mu\nu}\nonumber\\
    \sim&\frac\vol{M^3_P}\varepsilon\tr\big(\varphi^1\varphi^2\varphi^3\big)\mathsf F^{\mu\nu}F^{D3}_{\mu\nu}\nonumber\\
    \sim&\frac{\ap^{3/2}}{\sqrt\vol}\varepsilon\tr\big(\varphi^1\varphi^2\varphi^3\big)\mathsf F^{\mu\nu}F^{D3}_{\mu\nu}.\label{eq:field}
\end{align}
The gauge kinetic function of $\mathsf F_{\mu\nu}$ is given in \eqref{eq:gauge_kin}; that of $F^{D3}_{\mu\nu}$ is simply $S$, \ie they both do not scale with the volume. 

Thus, when properly normalizing the vertex operators of the involved states, the amplitude should come with an overall factor of $\vol^{-1/2}$. Luckily, these normalizations have been computed in \cite{Anastasopoulos:2020xgu} by working out various disk and sphere amplitudes involving world-volume scalars \& gauge bosons, gravitons and RR-photons. Up to factors of two and $\pi$, they read
\be 
c_{\phi^i}\sim 1,\quad c_{A_\mu}\sim1,\quad c_{RR}\sim\vol^{-1/2}\quad\&\quad c_{\mathcal A}\sim1.
\ee
With these coefficients, \eqref{eq:final} precisely reproduces what \eqref{eq:field} suggests.

\section{Comments on Phenomenology}\label{sec:pheno}

While it is not guaranteed that a term like \eqref{eq:candidate} is always present, nor that it is the strongest source of kinetic mixing, it is nevertheless interesting to investigate whether the term found in Sec. \ref{sec:amp} can leave experimental traces in principle. 

A semi-realistic setup where \eqref{eq:candidate} could be relevant is the following: The SM is realized at a point-like singularity. In the toy model this would correspond to matter located at point $C$ in Figure \ref{fig:tori_z4}. Part of the hypercharge $U(1)_Y$ is the `twisted' $U(1)_{tw}$ shared between singularities $C$ and $D$. The singularity $A$ is imagined to be somewhere else in the compactification, but connected to $C,\,D$ by a singular two-cycle\footnote{Whether this is generic or not is not clear. This will be commented on in the conclusion.}. By virtue of the computations of Sec. \ref{sec:amp} and \ref{sec:eft} the SM-$U(1)_Y$ will mix with RR-photons if
\be
\re\big(\varepsilon\tr[\phi^1\phi^2\phi^3]\big)\neq0.\label{eq:mix_cond}
\ee
This is only possible when SUSY is broken: In the setup considered the superpotential reads
\be
W=\Phi^1\Phi^2\Phi^3.
\ee
Thus $\ol F^{\phi^3}\sim\phi^1\phi^2$ which is non-zero when \eqref{eq:mix_cond} holds true. Therefore the size of the kinetic mixing is inherently tied to the SUSY breaking scale, and a natural assumption is that the non-zero VEVs for $\phi^{1,2,3}$ are induced by wrong signed SUSY breaking soft masses. In order for electromagnetism to remain unbroken, the MSSM squarks and sleptons should have positive soft masses, while at least one Higgs needs to remain essentially massless.

Within the LARGE volume scenario \cite{Balasubramanian:2005zx} soft terms for sequestered scenarios have been studied extensively, \cf \cite{Conlon:2005ki,Conlon:2006wz,Blumenhagen:2009gk,Aparicio:2014wxa,Cicoli:2023gbd}. In the following the results of \cite{Blumenhagen:2009gk,Aparicio:2014wxa,Coudarchet:2025dfd,photino} will be used. These studies concluded that parametrically
\be
m_{\tau_b}^2,\,m_\phi^2\sim\frac{M_P^2}{\vol^3},\quad M_{\tilde G}\sim\frac{\Mp}{\vol^2},\label{eq:sof_masses}
\ee
suggesting $\vev{\varphi}\sim m_{\phi}\sim \Mp/\vol^{3/2}$. The expression for $M_{\tilde G}$ holds for any gaugino: a gluino $\tilde g$, a wino $\tilde W$, a bino $\tilde B$ or an RR-photino $\lambda_X$. On the basis of \eqref{eq:sof_masses} one expects kinetic mixing of the size 
\be
\sim\frac12 \frac{\tilde \varepsilon}{\vol^{7/2}}\mathsf F^{\mu\nu}F^{D3}_{\mu\nu}, \quad\tilde\varepsilon= c 2^{9/2}g_s^{3}\hat\varepsilon(U)\sim0.1,\label{eq:mixing}
\ee
where in the last step $\go$ was assumed to have SM-like values, \ie $\gs^{1/2}\sim0.45$, and $\hat\varepsilon(U)\sim0.6$.

The charged states of RR-photons are D3 branes wrapped on three cycles, sometimes referred to as `baryons' for their r\^ole in the context of the AdS/CFT correspondence \cite{Witten:1998xy,Berenstein:2002ke}. For generic points in moduli space these three-cycles have non-zero volumes and the baryons are heavy. Of course, the orbifold point at which the computation of Section \ref{sec:amp} is performed, is anything but generic. In particular, for $\tz$ $h^{(2,1)}_{tw}=6$ and there is the prospect of having massless baryons. However, in the limit of large volume, even a small deviation from the orbifold limit will lead to very large masses. It is therefore reasonable to assume that there are no baryons accessible to a low-energy experimentalist. 

This poses a complication, as typically kinetic mixing is constrained by the non-observation of milli-charged particles (see \eg \cite{Fabbrichesi:2020wbt} for a review). One way of getting around this issue is via dimension-six dipole-like operators \cite{Dobrescu:2004wz,Coudarchet:2025dfd}. Another possibility, only relying on renormalizable couplings is \textit{via} the photinoverse \cite{Ibarra:2008kn,Arvanitaki:2009hb,photino}, which inherits the mixing of \eqref{eq:mixing}. In the following, only the latter possibility will be explored. While Subsection \ref{sub_sec:photino} explores the natural extension of \cite{photino} to sequestered models on the basis of \eqref{eq:candidate}, Subsection \ref{sub_sec:neutrino} explores the presence of the Pauli-like terms suggested by \eqref{eq:candidate} and \eqref{eq:pauli}. 

As will become apparent below, a lot of the moving parts invoked explicitly or implicitly (\eg the values of the SUSY breaking soft terms) are hard to compute for realistic models. Therefore the analysis will keep track of parametric dependences only and all results need to be taken with a grain of salt.

\subsection{Photinoverse Constraints}\label{sub_sec:photino}
Once SUSY is broken, \eqref{eq:candidate} not only induces kinetic mixing between the SM and a RR-photon, but also mass mixing between the MSSM bino $\tilde B$ and a RR-photino $\lambda_X$. The leading contribution to the `off-diagonal' term comes from $F^\phi\neq0$. Using $\Mp\phi^i\sim\sqrt{\re(T^i)}\varphi^i$ one finds $\phi^i\sim\vol^{-7/6}$. The SUGRA \emph F-term is then
\be
F^\phi\sim \underbrace{e^{K/2}}_{\vol^{-1}}\underbrace{K^{\phi\ol\phi}}_{\vol^{2/3}}(\underbrace{K_\phi}_{\vol^{-2/3-7/6}} \underbrace{W}_1+\underbrace{\partial_\phi W}_{\vol^{-7/3}})\sim \vol^{-13/6}.
\ee
The resulting off diagonal photino mass is therefore
\be
M_\varepsilon=\frac14F^I\partial_I\big(\varepsilon\tr[\phi^1\phi^2\phi^3]\big)=c_\varepsilon\frac{\Mp}{\vol^{4.5}},
\ee
where $c_\varepsilon\sim0.1$ refers to the fact that $\tilde\varepsilon$ can be small. The corresponding effective Lagrangian is
\begin{align}
\mathcal L\sim&\frac i2
\begin{pmatrix} \overline{\tilde B} &\ol\lambda_X\end{pmatrix}
\begin{pmatrix}1& \vol^{-3.5}\\\vol^{-3.5}&1\end{pmatrix}
\begin{pmatrix}\ol\sigma^\mu\partial_\mu\tilde B\\\ol\sigma^\mu\partial_\mu\lambda_X\end{pmatrix}+\tilde f^\dagger (\tilde B \,f)\nonumber\\
&+\frac{\Mp}{\vol^2}
\begin{pmatrix} {\tilde B} &\lambda_X\end{pmatrix}
\begin{pmatrix}1&  \vol^{-2.5}\\ \vol^{-2.5}&1\end{pmatrix}
\begin{pmatrix}\tilde B\\\lambda_X\end{pmatrix}
+c.c.\,.\label{eq:photino_lag}
\end{align}
Thus, there are two photino states, one of which behaves like a bino, and a second one which is mostly inert. Abusing notation somewhat, they will still be referred to as $\tilde B$ and $\lambda_X$. Nevertheless, bringing \eqref{eq:photino_lag} into canonical form introduces a small mixing between the original purely open or closed strings states, with mixing angle
\be
\Theta\approx\frac{c_\varepsilon}{\vol^{2.5}},
\ee
which introduces a coupling of the form 
\be
\mathcal L=g_Y\Theta\tilde f^\dagger (\lambda_X f).\label{eq:lambda_ff}
\ee
between an MSSM fermion $f$, its superpartner $\tilde f$ and the RR-photino.

One can imagine the following cosmology: After inflation there is a prolonged phase of moduli domination. Being the lightest modulus, $\tau_b$ is expected to oscillate the longest. However, at some point it will decay. Assuming $m_\phi>m_{\tau_b}$ for simplicity, $\tau_b$ is allowed to decay to the light SM-degrees of freedom, to MSSM gauginos and to RR-photinos. Following \cite{Cicoli:2012aq} one can assume that reheating is mainly driven by a Giudice-Masiero induced decay into two Higgses:
\be
\Gamma_{\tau_b\rightarrow H_uH_b}=\frac{2 Z^2}{48\pi}\frac{m_{\tau_b}^3}{M_P^2}\approx\frac{2 Z^2}{48\pi}\frac{M_P}{\vol^{4.5}}\approx Z^2\,\vol^{-4.5\,}(2\times 10^{-41}\cdot{\rm s})^{-1}.\label{eq:tau_HH}
\ee
For volumes smaller than $\vol\lesssim 1.2\times 10^9$ the reheat temperature is $T_{rh}\gtrsim1,{\rm MeV}$ in the instantaneous decay approximation, and therefore BBN can proceed normally. The production of MSSM gauginos and RR-photini through $\tau_b$ decay has been estimated in \cite{photino} and reads
\be
\Gamma_{\tilde G}\sim\frac1{32\pi}\frac{\Mp}{\vol^{5.5}}\approx\vol^{-5.5}(2.8\times10^{-41}\cdot s)^{-1}.\label{eq:Gamma_G}
\ee
Assuming that they are heavier than the bino (which is typically the case for CMSSM boundary conditions, see \eg \cite{Martin:1997ns}), the gluinos and winos are short lived, and can efficiently decay to binos: 
\be
\Gamma_{\tilde g,\tilde W\rightarrow \tilde B}\approx\frac{g_Y^2}{192\pi^3}\frac{M_{\tilde G}^5}{m_\phi^4}\approx g_Y^2\vol^{-4}(1.6\times10^{-39}\cdot {\rm s})^{-1}.
\ee
In particular for volumes smaller than $\vol\lesssim 1.2\times 10^9$, in order for the reheat temperature to be bigger than one MeV, the gluino and wino lifetimes are shorter than $\tau_{\tilde g,\tilde W}\lesssim 17$ ms, posing no risk w.r.t. late-time energy injection. On the other hand, either $\tilde B$ or one of the many $\lambda_X$ is the LSP. Thus, they are long lived\footnote{Assuming \emph R-parity to avoid quick nucleon decay, they would be required to decay into each-other. As will be demonstrated shortly these transitions are slow, rendering both `long-lived'.} and could be a part of dark matter (DM). In \cite{photino}, their relic density from $\tau_b$ decays has been derived to be 
\be
\rho^{today}\sim6 \tilde n\bigg(\frac{\pi^2}{90}\bigg)^{3/4}\frac{g_{*S}(T)}{(g^{rh}_{*S})^{1/4}}\frac{M_{\tilde G}}{m_{\tau_b}}\frac{\Gamma_{\tilde G}}{\sqrt{\Gamma_{\tau_b\rightarrow H_uH_b}}}\sqrt\Mp T_{today}^3\,,\label{eq:rho}
\ee
where $\tilde n=8+3+1+h^{(2,1)}+\dots$ is the total number of gauginos including RR-photinos. Plugging equations \eqref{eq:sof_masses}, \eqref{eq:tau_HH} and \eqref{eq:Gamma_G} into \eqref{eq:rho} one finds that
\be
\frac{\rho}{\rho_{c,0}}\approx10^{26}\,\frac{\tilde n}{Z} \,\vol^{-3.75}.
\ee
Unless the volume exceeds {$\vol\gtrsim(\tilde n/Z)^{4/15} 1.2\times10^7$} the universe is overclosed. 
\begin{figure}[t]
    \centering
    \includegraphics[width=0.5\linewidth]{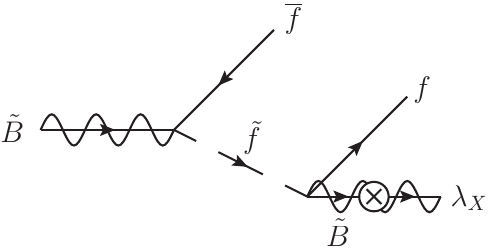}
    \caption{Example diagram of a bino $\tilde B$ decaying to a RR-photino $\lambda_X$ and a fermion/anti-fermion $f/\ol f$ pair.}
    \label{fig:tree}
\end{figure}
\begin{figure}[t]
    \centering
    \includegraphics[width=0.5\linewidth]{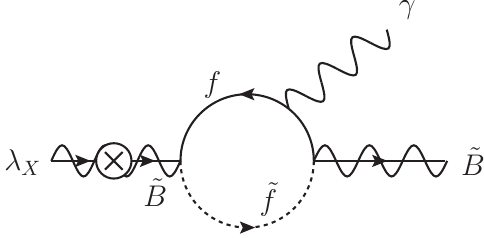}
    \caption{Example loop diagram of a RR-photino $\lambda_X$ decaying to a bino $\tilde B$ and a $\gamma$-ray.}
    \label{fig:loop}
\end{figure}

While potentially $\tilde n\sim\mathcal O(100)$, only one of these particles is the LSP. All other particles are unstable, and will eventually decay to the LSP by means of \eqref{eq:lambda_ff}. In general one expects that of the potentially many RR-photinos a few are heavier than the bino, while the others are lighter. Thus there is a decay cascade of the schematic form
\be
\lambda_X\rightarrow\tilde B\rightarrow \lambda_X^\prime\,\big(\rightarrow{\rm LSP}\big),
\ee
the first two of which will be visible\footnote{If $\lambda_X^\prime$ is not the LSP but another somewhat heavier RR-photino, it is expected to decay, \eg through two mixing insertions or through one of the dimension six SUGRA four-fermion contact terms. Both are slower than \eqref{eq:loop_decay}; the latter is also invisible.}, either in the form of a fermion anti-fermion pair or a $\gamma$-ray, see Figures \ref{fig:tree} and \ref{fig:loop}. 
The corresponding decay widths are given by \cite{Ibarra:2008kn,Haber:1988px,Bartl:1986hp}
\begin{align}
\Gamma_{1\rightarrow 2}^{tree}=&4.48\times 10^{-3}g^{\prime4}\Theta^2 M_{\tilde G}\bigg(\frac{M_{\tilde G}}{m_\phi}\bigg)^4\Delta^5\sim\vol^{-9}\label{eq:tree}\\
\Gamma_{1\rightarrow 2}^{\ell oop}=&\frac1{4}\bigg(\frac{15}{32\pi^2}\bigg)^2\alpha_{\rm em}\, g^{\prime4}\Theta^2 M_{\tilde G}\bigg(\frac{M_{\tilde G}}{m_\phi}\bigg)^4\big(1-\sqrt{1-2\Delta}\big)^2\Delta^3\sim\vol^{-9}.
\label{eq:loop_decay}
\end{align}
In the above $\Delta$ captures the mass difference between the initial and the final state:
\be
\Delta\equiv\frac12\bigg(1-\frac{M_{\tilde G,2}^2}{M_{\tilde G,1}^2}\bigg)\leq \frac12\,.
\ee
The emitted $\gamma$-ray carries energy $E_{em}=\Delta M_{\tilde G}$. While the emission of a $\gamma$-ray is suppressed w.r.t. the fermion-antifermion pair, its simple kinematics and straightforward experimental signature make it easy to deal with. Therefore, the tree level process is left for future studies. 

The energy flux due to \eqref{eq:loop_decay} measured on Earth is given by (\cf \cite{Masso:1999wj})
\be
\frac{d^2F_\gamma}{dE\,d\Omega}(E)=\frac1{4\pi}\frac{\Gamma_{1\rightarrow2}^{\ell oop}}{H(z)}\frac{\rho(z)}{M_{\tilde G}(1+z)^3}\exp\big(-\tau_\gamma(E,z)\big),\quad z+1=\frac {m_X\,\Delta }E,\label{eq:spectrum}
\ee
where $\tau_\gamma(E,z)$ is the optical depth of the universe for a photon \textit{measured today} with energy $E$ but \textit{emitted at redshift} $z$. It incorporates the diminishing of $\gamma$-ray flux due to collisions with CMB or extragalactic background light (EBL) photons. The CMB contribution can easily be computed numerically from Planck's law by following \eg \cite{Nikishov:1962rmq,DeAngelis:2013jna}. The EBL contribution on the other hand needs to be reconstructed from observational data. For the plot below the values tabulated in \cite{Franceschini:2017iwq} have been used.
\begin{figure}[t]
    \centering
    \includegraphics[width=\linewidth]{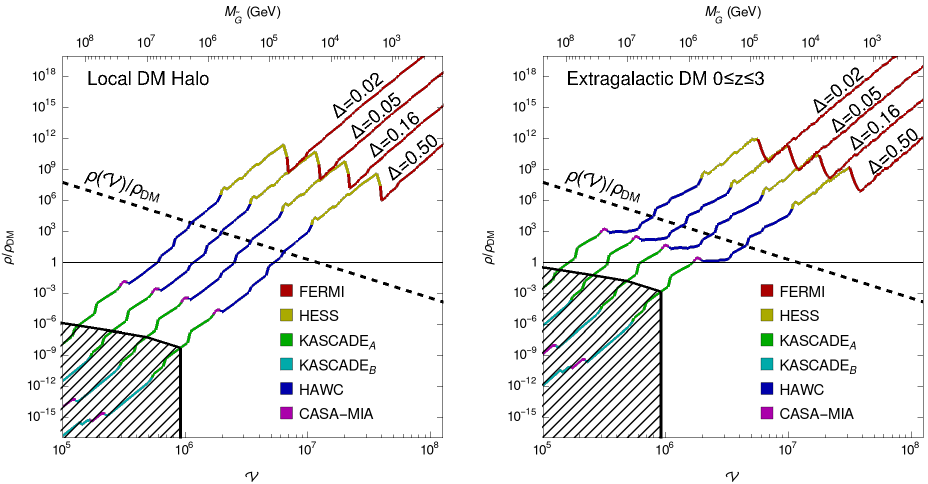}
    \caption{Limits on $\tilde G$ densities due to the bounds/observations of \cite{CASA-MIA:1997tns,Fermi-LAT:2014ryh,HESS:2016pst,KASCADEGrande:2017vwf,HAWC:2022uka} as a function of volume and for multiple values of $\Delta$. When multiple experiments are sensitive, the one with the strongest bound is shown. In the hatched area the transition times due to \eqref{eq:tree} are shorter than the lifetime of the universe, and hence there is no transition to be observed. As a reference the relic abundance as predicted by \eqref{eq:rho} is shown in black. The left panel shows bounds from decays in the local DM halo, while the right panel shows extragalactic decays happening at redshift $0\leq z\leq 3$.}
    \label{fig:money}
\end{figure}

Fixing the compactification volume $\vol$ and the mass splitting between an RR-photino and a bino (in other words, fixing $\Delta$) determines $\Gamma^{\ell oop}_{1\rightarrow 2}$ through \eqref{eq:loop_decay}. Thus, for given values of $(\vol,\Delta)$ one can determine $\rho$ such that the spectrum of \eqref{eq:spectrum} either lies below the observed $\gamma$-ray flux or saturates the experimental upper bound. This is shown in Fig. \ref{fig:money}. This also allows for easy comparison with \eqref{eq:rho}. 

\subsection{Decays to Neutrinos}\label{sub_sec:neutrino}

The Pauli-like terms discussed in Sec. \ref{sec:eft} suggest yet another way to probe the photo- or photinoverse.
An example where this can be of relevance is the type I seesaw normally used to explain the small but non-vanishing neutrino masses. In this scenario the SM is extended by a heavy Majorana fermion $N$:
\be
\mathcal L_N=\frac i2\ol N\ol\sigma^\mu \partial_\mu N+Y_\nu (NL)H_u+\frac 12 m_N NN+c.c.\label{eq:see_saw}
\ee
In the above $L$ is the lepton doublet. While $N$ needs to be neutral w.r.t. the SM gauge group, it can be charged at higher energies, for example when the SM emerges as the low-energy limit of the Pati-Salam model \cite{Pati:1974yy}. Therefore, $N$ could be realised as an open string. In contrast to other MSSM particles (except the sneutrino $\tilde \nu$), there is no problem in giving the superpartner of $N$, $\tilde N$, a VEV, as it is neutral.

This opens up the following interesting possibility: instead of using the brane at point $C$ of Fig. \ref{fig:tori_z4} as a \textit{pseudo}-SM, one could choose the stack at point $A$ as a proxy for the SM. The Yukawa coupling in \eqref{eq:see_saw} is expected to originate from a superpotential $W=N LH_u$. The computation of Sec. \ref{sec:amp} \& \ref{sec:eft} then suggests the following term in the low energy EFT:
\be
\int d^2\theta\,\varepsilon(U,S)NLH_u\mathcal W^\alpha_{D3}\mathcal W_\alpha^{RR}\sim\varepsilon \tilde N H_u\,\nu\sigma^{\mu\nu}\lambda_{D3}\mathsf F_{\mu\nu}+\varepsilon \tilde N H_u\,\nu\sigma^{\mu\nu}\lambda_{X}F^{D3}_{\mu\nu}+\dots\label{eq:neutrino_SUGRA}.
\ee 
Again normalizing the relevant kinetic terms, writing $\vev{H_u}=v$ and assuming that $\vev{\tilde N}\sim m_\phi$ one finds
\be
\sim\frac{\tilde \varepsilon}{\sqrt\vol}\frac v{M_P^2}\bigg(\nu\sigma^{\mu\nu}\lambda_{D3}\mathsf F_{\mu\nu}+\nu\sigma^{\mu\nu}\lambda_{X}F^{D3}_{\mu\nu}\bigg).
\ee
$\vev{\tilde N}\neq0$ is R-parity breaking. On the one hand, this means that one needs to be careful to ensure long enough nucleon lifetimes. On the other hand this makes the LSP unstable, and thus the gauginos produced by \eqref{eq:Gamma_G} can decay to a $U(1)$ gauge boson and an (essentially) massless neutrino $\nu$. Whether the gauge boson is visible depends on the full gauge kinetic function, including all possible open-open, open-closed and closed-closed mixings. In any case, photinos decay to a high-energy neutrino, which could potentially be detected by (say) IceCube. The corresponding decay rate is given by
\be
\Gamma_\nu=\frac{\tilde\varepsilon^2}{8\pi\vol}\frac{v^2}{M_P^2}\frac{M_{\tilde G}^3}{M_P^2}\approx{ \vol^{-7}}\,(6.6\times 10^{-8}\cdot{\rm s})^{-1}\label{eq:nu_decay}
\ee
which, by adapting \eqref{eq:spectrum}, results in the following neutrino flux:
\be
E\frac{d^2\Phi_\nu}{dE\,d\Omega}(E)=\frac1{4\pi}\frac{\Gamma_\nu}{H(z)}\frac{n_X(z)}{(1+z)^3},\quad z+1=\frac {M_{\tilde G}}{2E}.\label{eq:nu_spectrum}
\ee
The reader should note that, in contrast to $F_\gamma$, $\Phi_\nu$ does not suffer from the suppression in the high energy regime. Also, $F_\gamma$ is relatively narrow: before recombination and photon decoupling (around redshift $z\sim1100-1400$) the universe is essentially opaque. Thus, even ignoring the finite optical depth the $\gamma$-ray spectrum has at most a width of three orders of magnitude. Neutrino decoupling happens much earlier (around a redshift of $z\sim 6\times 10^9$) and thus the neutrino spectrum can be significantly broader. For small compactification volumes this can give the neutrino-signal a significant edge over the $\gamma$-ray decays.

\begin{figure}[t]
    \centering
    \includegraphics[width=0.7\linewidth]{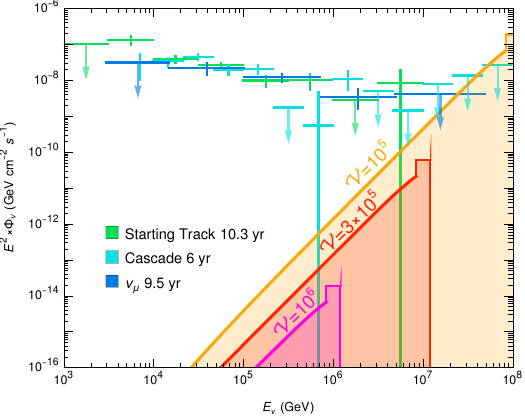}
    \caption{Plot of the neutrino flux as predicted by \eqref{eq:nu_spectrum} for various values of $\vol$ compared to $\nu$-flux per flavour as reported by \cite{IceCube:2020acn,Abbasi:2021qfz,IceCube:2024fxo}. The spectra assume that the full DM-density is made up of RR-photini. The peak contribution due to the higher DM density within the Milky Way has been smeared out over $30\%$ of the peak energy, corresponding roughly to the energy resolution reported in \cite{IceCube:2024fxo}. Data points with arrows correspond to upper limits, those without are measurements.}
    \label{fig:money_nu}
\end{figure}

Under the assumption that the full dark matter density is in the form of photini, the spectrum is uniquely fixed by the compactification volume and can be compared with data from (say) IceCube \cite{IceCube:2020acn,Abbasi:2021qfz,IceCube:2024fxo}. This is shown for multiple values of $\vol$ in Figure \ref{fig:money_nu}.

For small enough volumes such decays could indeed be visible. Unfortunately, for the naturally expected value of $\vol\sim 10^7$ suggested by \eqref{eq:rho} the signal is significantly too weak.

Before closing this section, it is interesting to note that the scenario just described above, \ie the combination of \eqref{eq:candidate} with a non-zero $\vev{\tilde N}$, promotes the RR-photini involved to right-handed neutrinos themselves, provided the \emph D-term of $\mathcal W_{D3}^\alpha$ is non-vanishing. Indeed, a further term obtained by performing the $\int d^2\theta$ integral is 
\be
\int d^2\theta\,\varepsilon(U,S)\tr(\Phi^1\Phi^2\Phi^3)\mathcal W^\alpha_{Y}\mathcal W_\alpha^{RR}\sim H_u\tilde N L\lambda_X D_{D3}+\dots\,.\label{eq:lambda_nu}
\ee
However, as in the absence of FI-terms the \emph D-terms are essentially bilinears in scalar fields, the contributions of \eqref{eq:lambda_nu} to the neutrino masses are expected to be negligible.
\section{Conclusion and Outlook}\label{sec:conclusion}

The goal of this article was to investigate whether kinetic mixing between an open string $U(1)$ and a closed string Ramond-Ramond $U(1)$ can occur in sequestered semi-realistic string models. This has been achieved using worldsheet techniques.

All computations were performed on the $\tz$ orbifold with stacks of fractional D3-branes. This setup has the advantage of reduced ($\mathcal N=1$) supersymmetry, non-anomalous open string $U(1)$s and bi-fundamental chiral matter, while still being simple enough to allow for explicit computation. Crucially, this setup has $h^{(2,1)}=1$, and therefore has one closed string Ramond-Ramond $U(1)$.

The main result of this paper is the leading contribution in $\ap$ to the scattering amplitude involving three open string scalars at one singularity, an open string $U(1)$ shared between two different singularities/brane-stacks and the one closed string $U(1)$ living in the bulk. As the different open strings involved live on different singularities, the leading worldsheet topology is the non-planar annulus. At leading order in $\ap$, the amplitude was determined to be 
\be
\mathcal A\sim{2^{7/2}}\frac{g_s^3}\ap
\hat\varepsilon(U)\big((p\cdot k_0)(\zeta\cdot\xi)-(p\cdot\xi )(k_0\cdot\zeta)\big)+\mathcal O(\ap^0).\label{eq:final_conclusion}
\ee
In the above equation, $p$ and $\zeta$ ($k_0$ and $\xi$) are the momentum and polarization of the closed (open) string $U(1)$ gauge boson. $\hat\varepsilon(U)$ is a function of the complex modulus $U$ of $\tz$ for which an analytic expression was obtained. The amplitude does not depend on K\"ahler moduli. The SUSY Lagrangian 
\be
\int d^2\theta\,\varepsilon(U,S)\tr(\Phi^1\Phi^2\Phi^3)\mathcal W^\alpha_{Y}\mathcal W_\alpha^{RR}\label{eq:candidate_conclusion}
\ee 
has the correct structure to reproduce \eqref{eq:final_conclusion}: In the above, $\mathcal W_\alpha^{RR}$ is the chiral field strength of the bulk RR-photon, $\mathcal W^\alpha_{Y}$ is the chiral field strength of the open string $U(1)$ shared by D3-branes located at two singularities and the chiral superfields $\Phi^i$ represent open string scalars from the different (sequestered) stack of fractional D3s. $\varepsilon(U,S)$ encodes the dependence on $U$ and $\gs$.

The hypothesis that \eqref{eq:final_conclusion} can be captured by \eqref{eq:candidate_conclusion} in the low energy EFT is supported by the following facts. 
Apart from the purely bosonic term, \eqref{eq:candidate_conclusion} also gives rise to terms involving the open string photino and any of the fermionic partners of the bi-fundamental scalars. 
One of the corresponding worldsheet amplitudes was computed and a worldsheet integrand matching the one leading to \eqref{eq:final_conclusion} was found.

The second fact is related to normalisation.
The K\"ahler potential for the matter fields depends on K\"ahler moduli. 
Going to canonically normalised kinetic terms introduces a K\"ahler moduli dependence into the kinetic mixing term of \eqref{eq:candidate_conclusion}. 
The same dependence should also be manifest from the worldsheet when normalising the vertex operators appropriately. 
The required vertex operator normalisations have been worked out in \cite{Anastasopoulos:2020xgu} by computing various disk and sphere amplitudes. 
Both the amplitude and the SUGRA computation agree on the K\"ahler moduli dependence.

While the \textit{canonically normalized} amplitude scales with the size of $\tz$, \eqref{eq:final_conclusion} and \eqref{eq:candidate_conclusion} do not, as the volume dependence magically drops out.
This is not unexpected. The axionic shift-symmetry of K\"ahler-variables, combined with the holomorphicity of the gauge kinetic function forbids such a dependence, giving further support to the result found here.

This non-suppression can be understood from field theory as well. The amplitude \eqref{eq:final_conclusion} gets all its contributions from a $\mathcal N=2$ sector, \ie from the exchange of twisted closed string modes moving along an effectively two-dimensional torus. 
The Green's function falls off logarithmically in two dimensions, so large separations do not lead to power-law suppressions.
While the presence of an $\mathcal N=2$ sector, or in geometric terms the presence of singular divisors, could be considered to be non-generic, it is intriguing that all six-dimensional abelian orbifolds preserving at least $\mathcal N=1$ SUSY with $h^{(2,1)}\neq0$ are guaranteed to have at least one such sector\footnote{This is easy to see: for the elements of $H^{(2,1)}(T^6)$ to survive orbifolding a $\mathcal N=2$ sector is a necessary condition, while the contributions to $h^{(2,1)}$ from resolving singularities all come from resolving fixed tori, see \cite{Lust:2005dy,Lust:2006zh,Lust:2006zg,Reffert:2006du}.}.

As no K\"ahler moduli enter \eqref{eq:candidate_conclusion}, the physics causing the open-closed mixing, \ie the VEVs of the scalar components of $\Phi^i$, and the singularities where the open string $U(1)$ lives can be separated at no cost.
This suggests that it is sometimes necessary to know the full compactification in order to determine the size or the presence of open-closed mixing. 
This also fits with the results of \cite{Camara:2011jg,Marchesano:2014bia}. There an analytic expression for open-closed mixing was obtained. Evaluating it requires performing integrals over chains which can potentially stretch across the full compactification.

This work has also investigated the phenomenology of \eqref{eq:candidate_conclusion}, making first steps towards extending the work done in \cite{Coudarchet:2025dfd,photino} to sequestered models. 
This was done in the context of the LARGE volume scenario, as the performed analysis relies on the knowledge of soft SUSY breaking terms. 
Based on the findings \cite{Ibarra:2008kn,Arvanitaki:2009hb,photino}, open string scalars and the volume modulus have masses $\Mp/\vol^{3/2}$, while both open and closed string gauginos are lighter with masses of order $M_P/\vol^2$. 
If one assumes that reheating is driven by volume modulus decay, this implies a relic abundance of RR-photini and open string gauginos. 
It was found that for too small compactification volumes, $\vol\lesssim 10^7$ to be precise, this relic density overcloses the universe.
For large volumes, the relic density today is smaller and a fraction of dark matter can be in the form of RR-photini.

In realistic compactifications the number of RR-photini is large, with \textit{a priori} different masses. 
Thus one expects decay-cascades where heavier photini decay into lighter ones. 
If one takes $\mathcal W^\alpha_Y$ of \eqref{eq:candidate_conclusion} to be the MSSM hypercharge field-strength and gives VEVs to the scalar components of $\Phi^i$, \eg through wrong-signed soft masses, transitions from RR-photini to the bino and transitions from the bino to RR-photini become visible, either through the emission of a $\gamma$-ray or a fermion-antifermion pair. 
If the relic density of RR-photini is fixed to match the observed dark matter energy density today, the $\gamma$-ray signal induced by \eqref{eq:candidate_conclusion} is visible for volumes as big as (roughly) $\vol\lesssim 5\times 10^6$. 
Unfortunately this number lies below $10^7$, thus the natural expectation is that photino production from volume modulus decays is too efficient for volumes accessible to current-day experiments. 

If instead, one assumes that the singularity hosting the $\Phi^i$ fields also hosts the standard model, while $\mathcal W_Y^\alpha$ is part of some hidden sector, one can imagine a scenario where RR-photini can decay to neutrinos. Here again, the decays are observable in principle, but the expected relic abundances are too large in the region of current-day experimental sensitivity. 

In any case, all obtained sensitivities and the overproduction bound should be taken with a grain of salt as numerous order-one factors appearing in the computations are unknown.

There is a plethora of possible future directions. The most obvious extension is to consider orientifolds with fully cancelled tadpoles. Using worldsheet/orbifold terminology, in this work only the $\mathcal N=1$ and $\mathcal N=2$ tadpoles were cancelled explicitly.

Next, the computation presented here extracted the bare minimum of information from the worldsheet integrand. Performing the integrations in full generality, perhaps employing the more systematic methods of \cite{Broedel:2014vla,Mafra:2019ddf} would definitely be insightful.

While the result obtained here seems robust, at least in light of the above discussion, the computation only provides partial physical intuition. The computation performed here was open string one-loop. Whether the open-closed mixing of \eqref{eq:candidate_conclusion} is a genuine one-loop effect, \ie whether or how it can be understood in terms of states charged under the closed string $U(1)$ and open string $U(1)$ running in a loop, remains unclear, at least to the author. Generally, one-loop open string amplitudes can also be understood as a tree-level exchange of closed strings. Hence, it would be insightful to investigate and compare both perspectives in detail.

Further, translating amplitudes into Lagrangians is a very delicate endeavour. While not obviously the case here, amplitudes seemingly contributing to the gauge kinetic function can either turn out to be part of a field redefinition, as in \cite{Berg:2004ek,Corvilain:2016kwe} or be a Kaplunovsky/Louis type of effect \cite{Dixon:1990pc,Kaplunovsky:1994fg}. Thus, performing more checks can give more confidence in \eqref{eq:candidate_conclusion}. As a matter of fact, working out amplitudes involving RR-photini would be interesting in its own right.

Last but not least, while this study investigated the simplest photo- \& photinoverse phenomenology of sequestered models on the basis of \eqref{eq:candidate_conclusion}, a lot of possibilities remain to be explored. For example, the phenomenology investigated here required soft SUSY breaking terms as an input. Uplifting the AdS minima of the LARGE volume scenario to full dS is inevitable SUSY-breaking, and therefore has the potential to influence the phenomenology. 

In conclusion, this study makes a first step towards understanding the physics of the photo- and photinoverse in sequestered models. It also highlights the importance of global aspects of compactifications and the relevance of SUSY breaking in generating portals between the photo- \& photinoverse and the standard model.

\subsection*{Acknowledgements}
The author thanks the Rudolf Peierls Centre for Theoretical Physics in Oxford for hospitality, where early stages of this work were completed. In particular J. Conlon is thanked for supervision during this time and for encouraging the investigation of loop amplitudes. T. Coudarchet and M. Goodsell are thanked for conversations on their works concerning the worldsheet. M. Haack is thanked for advice concerning string-loop integrands. A. Braun, T. Coudarchet, A. Hebecker and J. Jaeckel are thanked for collaboration on related work. Additionally, J. Conlon, M. Haack, A. Hebecker and G. Sifo are thanked for comments on the draft. This work has been supported by the \textit{International Max Planck Research School for Precision Tests of Fundamental Symmetries}; the author's stay at Oxford was made possible by a heiDOCS Travel Grant.

\subsection*{AI Disclosure}
Mistral 4 Large, Mistral 5 Flash and Mistral 5 Nano have been used for assistance with proofreading.

\appendix
\makeatletter
\DeclareRobustCommand{\@seccntformat}[1]{%
  \def\temp@@a{#1}%
  \def\temp@@b{section}%
  \ifx\temp@@a\temp@@b
  \appendixname\ \thesection:\quad%
  \else
  \csname the#1\endcsname\quad%
  \fi
} 
\makeatother
\renewcommand{\theequation}{A.\arabic{equation}}
\section{Conventions}\label{app:conv}

\subsection{Complex Coordinates and Geometry of Tori}\label{app:complex_geo}
\begin{figure}[t]
    \centering
    \includegraphics[width=0.5\linewidth]{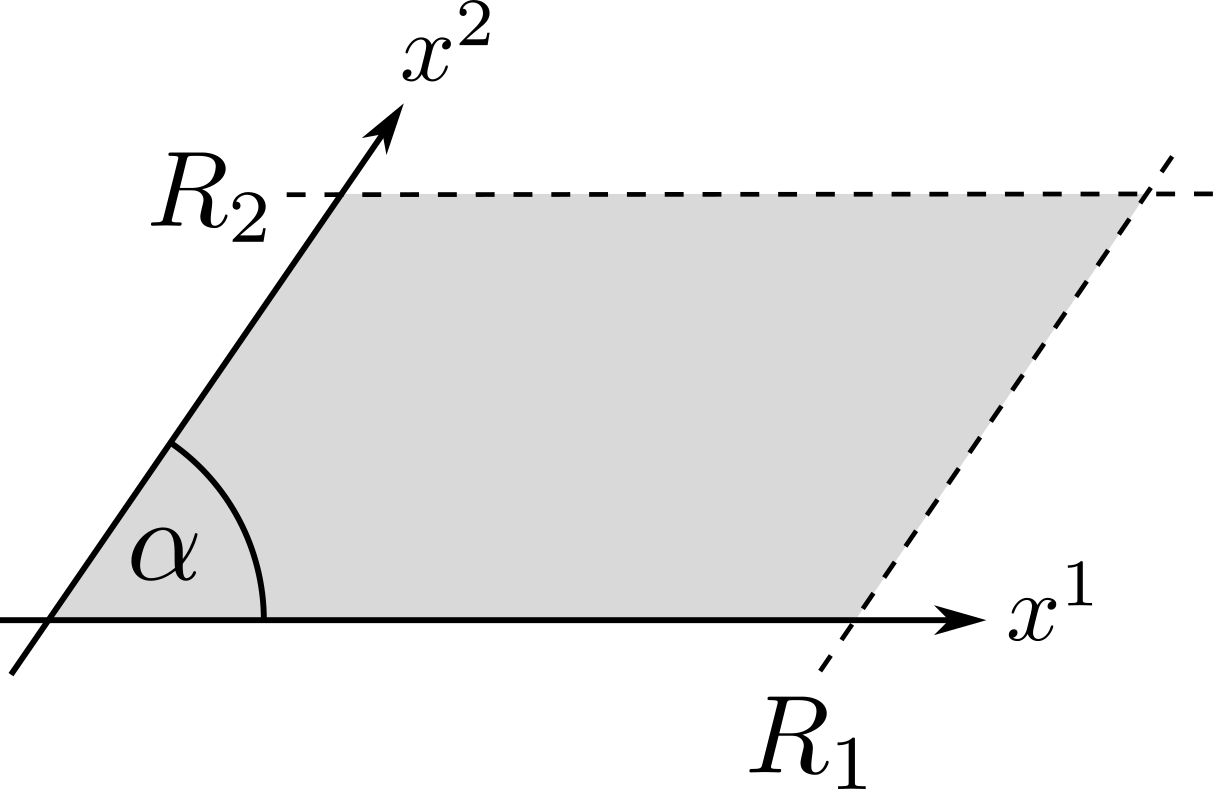}
    \caption{Cartoon of a two-torus.}
    \label{fig:torus_coor}
\end{figure}

On a given two-torus with circumferences $\sqrt{\ap}R_1$ and $\sqrt{\ap}R_2$ (\cf Fig. \ref{fig:torus_coor}) the coordinates are chosen such that
$$
x^1\sim x^1+1\quad\text{and}\quad x^2\sim x^2+1,
$$
which differs by a factor of $2\pi$ compared to \eg \cite{Polchinski:1998rq}. The corresponding metric is 
$$
G=\ap\begin{pmatrix}R_1^2&R_1R_2\cos\alpha\\R_1R_2\cos\alpha&R_2^2\end{pmatrix}
=\frac{\ap\tilde T_2}{U_2}\begin{pmatrix}1&U_1\\U_1&|U|^2\end{pmatrix},
$$
where 
$$
\tilde T_2=R_1R_2\sin\alpha,\quad U=\frac{R_2}{R_1}e^{i\alpha}, \quad U_1=\re (U),\quad U_2=\im(U).
$$
An appropriate choice of complex coordinates is given by 
$$
z=\sqrt{\frac{\ap\tilde T_2}{2U_2}}\big(x^1+Ux^2\big),
$$
which have the advantage that 
$$
G_{z\ol z}=G_{\ol z z}=1.\label{eq:Gzz}
$$
It is useful to introduce complex coordinates also for non-compact directions:
\be
 z^0=(-x^0+x^1)/\sqrt 2,\quad{\ol z}^{\ol 0}=(+x^0+x^1)/\sqrt 2\quad\&\quad  z^1=(x^2+ix^3)/\sqrt2.
\ee
Complex coordinates are labelled with indices $i=0,1\,\&\,\ol\imath=\ol0,\ol1$ or $i=1,2,3\,\&\,\ol\imath=\ol 1,\ol2,\ol3$ for non-compact and compact quantities respectively. 

The type IIB O3/O7 K\"ahler variables are $T^i,\,U,\,S$:
$$
T^i=e^{-\phi}R_1^jR_2^jR_1^kR_2^k-i\int_{T_2^j\times T^k_2}C_{(4)},\,j,k\neq i,\quad U=-i U^3,\quad S=e^{-\phi}+i C_{(0)}.
$$
The twists act on $z^i$ as follows: 
\be
z^i\rightarrow e^{2\pi i\theta_i}z^i\label{eq:rot}.
\ee
The symbol $\epsilon_{m_1\cdots m_n}=\epsilon^{m_1\cdots m_n}=0,\pm1$ is totally antisymmetric in its indices. In particular $\epsilon^{1\cdots n}=\epsilon_{1\cdots n}=1$. The corresponding tensor-density is denoted by $\varepsilon_{n_1\cdots n_d}=\pm1$ with $\varepsilon_{0\cdots (d-1)}=1$ (if the metric is not just $\eta$ then $\varepsilon_{0\cdots(d-1)}=\sqrt{-g}$ \textit{etc}). In particular, this means that in Lorentzian signature $\varepsilon^{0\cdots (d-1)}=-1$! 

The Hodge star is taken to be
$$
(*\alpha)_{n_1\cdots n_{d-p}}=\frac 1 {p!}\alpha^{m_1\cdots m_p}\varepsilon_{m_1\cdots m_pn_1\cdots n_{d-p}}
$$
which is the choice of BLT \cite{Blumenhagen:2013fgp} and differs from \eg Polchinski \cite{Polchinski:1998rr}. The above choice implies 
$$
*1=vol,\quad\alpha\wedge*\alpha=\frac1{p!}|\alpha|^2vol.
$$

\subsection{Gamma-Matrices}\label{app:gamma}
The conventions employed here mostly follow \cite{Polchinski:1998rq,Polchinski:1998rr}. In particular, the mostly plus signature is used: 
$$\eta=diag(-,+,\dots,+)\quad\text{and}\quad\{\Gamma^M,\Gamma^N\}=2\eta^{MN}.$$
Defining the Pauli-matrices as
$$
\sigma_1=\begin{pmatrix}0&1\\1&0\end{pmatrix},\qquad\sigma_2=\begin{pmatrix}0&-i\\i&0\end{pmatrix}\quad\text{and}\quad\sigma_3=\begin{pmatrix}1&0\\0&-1\end{pmatrix}.
$$
One can easily construct 4D gamma matrices $\gamma^\mu$:
\begin{align*}
\gamma^0=i \sigma_1\otimes\one&&\gamma^1=\sigma_2\otimes\one\\
\gamma^2=\sigma_3\otimes\sigma_1&&\gamma^3=\sigma_3\otimes\sigma_2.
\end{align*}
The 4D chirality matrix $\gamma_{(4)}$ is taken to be 
$$
\gamma_{(4)}=-i\gamma^0\gamma^1\gamma^2\gamma^3.
$$
Similarly one can construct the following 6D Euclidean gamma matrices $\tilde \gamma^i$:
\begin{align*}
\tilde\gamma^1= \sigma_1\otimes\one\otimes\one&&\tilde\gamma^2=\sigma_2\otimes\one\otimes\one\\
\tilde\gamma^3=\sigma_3\otimes\sigma_1\otimes\one&&\tilde\gamma^4=\sigma_3\otimes\sigma_2\otimes\one\\
\tilde\gamma^5=\sigma_3\otimes\sigma_3\otimes\sigma_1&&\tilde\gamma^6=\sigma_3\otimes\sigma_3\otimes\sigma_2
\end{align*}
and a corresponding chirality matrix $\tilde\gamma_{(6)}$
$$
\tilde\gamma_{(6)}=i\tilde\gamma^1\cdots\tilde\gamma^6.
$$
By appropriately tensoring $\gamma^\mu,\,\tilde\gamma^i,\gamma_{(4)}$ and $\tilde\gamma_{(6)}$ 10D gamma matrices $\Gamma^M$ can be constructed:
$$
\Gamma^0=\gamma^0\otimes\one,\,\dots,\,\Gamma^3=\gamma^3\otimes\one,\,\Gamma^4=\gamma_{(4)}\otimes\tilde\gamma^1,\dots,\,\Gamma^9=\gamma_{(4)}\otimes\tilde\gamma^6.
$$
10D chirality is given by
$$
\Gamma_{(10)}=\Gamma^0\cdots\Gamma^9=\gamma_{(4)}\otimes\tilde\gamma_{(6)}.
$$
For the above gamma-matrices, it is easy to check that 
$$
c_4=\sigma_2\otimes\sigma_1,\quad c_6=\sigma_2\otimes\sigma_1\otimes\sigma_2,\quad\text{and}\quad C_{10}=c_4\otimes c_6.
$$
are charge conjugation matrices, as they satisfy $C\Gamma C^{-1}=-\Gamma^T$. In anticipation of describing RR-states and bosonizing $\psi^M$ it is convenient to introduce `plane-wise' chiralities:
\begin{align*}
    s_0=+\frac12\Gamma^0\Gamma^1&&s_1=-\frac i2\Gamma^2\Gamma^3\\
    s_2=-\frac i2\Gamma^4\Gamma^5&&s_3=-\frac i2\Gamma^6\Gamma^7\\
    s_4=-\frac i2\Gamma^8\Gamma^9&&
\end{align*}
Conveniently (and with some abuse of notation) the 4D, 6D \& 10D chirality matrices can be written in terms of $s_0,\dots,s_4$:
$$
s_0s_1=2^{-2}\gamma_{(4)},\quad s_2s_3s_4=2^{-3}\tilde\gamma_{(6)}\quad\text{and}\quad s_0\cdots s_4=2^{-5}\Gamma_{(10)}.
$$
All states can now be represented by $\ket{s_0,s_1,s_2,s_3,s_4}$, with $\vec s$ taking values on the $\mathfrak{so}(10)$ lattice. The rotation of \eqref{eq:rot} acts on a spinor $\ket s$ as follows:
\be 
\ket {s_i}\rightarrow \exp(-i2\pi\,s\,\theta_i)\ket{s_i}.\label{eq:rot_spin}
\ee
In $d$ Lorentzian dimensions the following identity holds:
\begin{equation}
\Gamma^{M_1\cdots M_p}\Gamma_{(d)}=s\frac{(-1)^{\lfloor p/2\rfloor+1}}{\sqrt{-g}(d-p)!}\epsilon^{M_1\dots M_d}\Gamma_{M_{p+1}\cdots M_d}\,,\label{eq:gamma5tostar}
\end{equation}
where 
\begin{equation*}
\Gamma_{(d)}=s\Gamma^{\underline 0\cdots\underline{D-1}}\,,\quad s\in\{\pm 1,\pm i\}\quad\text{s.t.}\quad\Gamma_{(d)}^2=\one\,.
\end{equation*}

\section{Even more Amplitudes}\label{app:pco}
\renewcommand{\theequation}{B.\arabic{equation}}
\subsection{No \texorpdfstring{$\mathcal N=4$}{N=4} Contributions}\label{app:noN4}
In the following it is explicitly checked that amplitudes from $\mathcal N=4$ sectors vanish. This is not really surprising, but nice to see. 

One possibility to picture change \eqref{eq:H_mom_m} is the following:
\be
\begin{matrix}
    \mathsf F_{w}(w_1):&-&+;&-&+&-;&+\\
    \mathsf F_{\ol w}(w_2):&-&+;&+&-&-;&+\\
    A_\mu(z_0):&++&--;&0&0&0;&0\\
    \phi^1(z_1):&0&0;&0&0&0;&0\\
    \phi^2(z_2):&0&0;&0&0&0;&0\\
    \phi^3(z_3):&0&0;&0&0&++;&--
\end{matrix}
\ee
while a second one is obtained by exchanging $T^2_1\leftrightarrow T^2_2$. By recalling that internal momenta need to be zero and realising that \emph H-momentum conservation forces two PCOs to be along $T^2_1$ and $T^2_2$ each, it is easy to convince oneself that these are the only two possibilities. The spin-structure independent contribution is
$$
\big(\vartheta_1(w_1-z_0)\vartheta_1(w_2-z_0)\big)^{-1},
$$
while the spin-structure dependent part is given by
$$
\Big[\vartheta_\ab\big(\textstyle{\frac{w_1}2+\frac{w_2}2}-z_0\big)\vartheta_\ab\big(\textstyle{\frac{w_{12}}2}\big)\Big]^2.
$$
The respective monodromies for $w_1\rightarrow w_1+\tau$ are
\begin{align*}
    \text{Spin-str. dep.}:&\quad e^{-i\pi\tau}e^{-2\pi i(w_1-z_0)}\\
    \text{Spin-str. ind.}:&\quad (-1) e^{i\pi\tau}e^{2\pi i(w_1-z_0)}
\end{align*}
which, together with \eqref{eq:A_N4}, fixes
$$
c_3= - c_2=- c_4=c_1.
$$ 
Application of \eqref{eq:spin_sum} yields
$$
\sim 2\big(\vartheta_1(0)\big)^2\vartheta_1(w_1-z_0)\vartheta_1(w_2-z_0)=0,
$$
as claimed.

Adapting \eqref{eq:spin_corr_no_sum} and \eqref{eq:sh_sd} to the $\mathcal N=4$ case of \eqref{eq:H_mom_p} and again comparing to \eqref{eq:A_N4} requires
$$
c_3= - c_2=- c_4=c_1,
$$
in turn resulting in
$$
\sim 2\vartheta_1(0)\vartheta_1(z_{12})\vartheta_1(w_1+w_2-z_0-z_2)\vartheta_1(z_{10})=0,
$$
which is also zero.
\subsection{Even more Picture Changing}\label{app:pco_pos}
In this Appendix all fermionic correlators of the additional possibilities to picture change $\vol_{(-1)}^{\phi^1}(z_1)$ \& $\vol_{(-1)}^{\phi^2}(z_2)$ are given. 

%%%%%%%%%%%%%%%%%%%%%%%%%%%%%%%%%%%%%%%%%%%%%%%%%%%%%%%%%%%%%%%%
%%%%%%%%%%%%%%%%%%%%%%%%%%%%%%%%%%%%%%%%%%%%%%%%%%%%%%%%%%%%%%%%
%%%%%%%%%%%%%%%%%%%%%%%%%%%%%%%%%%%%%%%%%%%%%%%%%%%%%%%%%%%%%%%%

\subsubsection{PCO Sub-Case 1B}
H-Momentum Assignment:
$$
\begin{matrix}\mathsf F_w(w):&+&+;&-&-&-;&+\\
\mathsf F_{\ol w}(\ol w):&+&+;&-&-&-;&+\\
A_\mu(z_0):&--&--;&0&0&0;&0\\
\phi^1(z_1):&--&0;&++&0&0;&0\\
\phi^2(z_2):&++&0;&0&++&0;&0\\
\phi^3(z_3):&0&0;&0&0&++;&--\end{matrix}
$$
This assignment pulls down a factor of $(\ol k_0)_0(\ol k_1)_0(k_2)_{\ol 0}$. H \& Ghost amplitude:
\begin{align*}
\mathcal A_{\psi}=&\frac{\vartheta_1(w+\ol w)\vartheta_1(z_0-z_1)}{\vartheta_1(w-z_0)\vartheta_1(w-z_1)\vartheta_1(-\ol w-z_0)\vartheta_1(-\ol w-z_1)\vartheta_1(z_0-z_2)\vartheta_1(z_1-z_2)}
\\&\vartheta_1(z_1-z_2+\theta_1/2-\theta_2/2+1/2)\vartheta_1(\theta_1/2-\theta_2/2-1/2)\\&\vartheta_1(w-\ol w-z_0-z_1-\theta_1/2-\theta_2/2+1/2)\vartheta_1(-z_0+z_2+\theta_1/2+\theta_2/2+1/2)
\end{align*}
In the case of the $\mathbb Z_4$ orbifold some simplifications occur:
\begin{align*}
    &\frac{\vartheta_1(w+\ol w)\vartheta_1(z_0-z_1)}{\vartheta_1(w-z_0)\vartheta_1(w-z_1)\vartheta_1(-\ol w-z_0)\vartheta_1(-\ol w-z_1)\vartheta_1(z_0-z_2)\vartheta_1(z_1-z_2)}
    \\&\vartheta_1(z_1-z_2+1/2)\vartheta_1(-1/2)\vartheta_1(w-\ol w-z_0-z_1)\vartheta_1(-z_0+z_2+1)
\end{align*}

%%%%%%%%%%%%%%%%%%%%%%%%%%%%%%%%%%%%%%%%%%%%%%%%%%%%%%%%%%%%%%%%
%%%%%%%%%%%%%%%%%%%%%%%%%%%%%%%%%%%%%%%%%%%%%%%%%%%%%%%%%%%%%%%%
%%%%%%%%%%%%%%%%%%%%%%%%%%%%%%%%%%%%%%%%%%%%%%%%%%%%%%%%%%%%%%%%

\subsubsection{PCO Sub-Case 2A}
H-Momentum Assignment:
$$
\begin{matrix}\mathsf F_w(w):&+&+;&-&-&-;&+\\
\mathsf F_{\ol w}(\ol w):&+&+;&-&-&-;&+\\
A_\mu(z_0):&--&--;&0&0&0;&0\\
\phi^1(z_1):&0&++;&++&0&0;&0\\
\phi^2(z_2):&0&--;&0&++&0;&0\\
\phi^3(z_3):&0&0;&0&0&++;&--\end{matrix}
$$
This assignment pulls down a factor of $(\ol k_0)_0( k_1)_{\ol 1}(\ol k_2)_{ 1}$. H \& Ghost amplitude:
\begin{align*}
\mathcal A_{\psi}=&\frac{\vartheta_1(w+\ol w)\vartheta_1(z_0-z_2)}{\vartheta_1(w-z_0)\vartheta_1(w-z_2)\vartheta_1(-\ol w-z_0)\vartheta_1(-\ol w-z_2)\vartheta_1(z_0-z_1)\vartheta_1(z_1-z_2)}
\\&\vartheta_1(z_1-z_2+\theta_1/2-\theta_2/2+1/2)\vartheta_1(\theta_1/2-\theta_2/2-1/2)\\&\vartheta_1(w-\ol w-z_0-z_2-\theta_1/2-\theta_2/2+1/2)\vartheta_1(-z_0+z_1+\theta_1/2+\theta_2/2+1/2)
\end{align*}
In the case of the $\mathbb Z_4$ orbifold some simplifications occur:
\begin{align*}
    &\frac{\vartheta_1(w+\ol w)\vartheta_1(z_0-z_2)}{\vartheta_1(w-z_0)\vartheta_1(w-z_2)\vartheta_1(-\ol w-z_0)\vartheta_1(-\ol w-z_2)\vartheta_1(z_0-z_1)\vartheta_1(z_1-z_2)}
    \\&\vartheta_1(z_1-z_2+1/2)\vartheta_1(-1/2)\vartheta_1(w-\ol w-z_0-z_2)\vartheta_1(-z_0+z_1+1)
\end{align*}

%%%%%%%%%%%%%%%%%%%%%%%%%%%%%%%%%%%%%%%%%%%%%%%%%%%%%%%%%%%%%%%%
%%%%%%%%%%%%%%%%%%%%%%%%%%%%%%%%%%%%%%%%%%%%%%%%%%%%%%%%%%%%%%%%
%%%%%%%%%%%%%%%%%%%%%%%%%%%%%%%%%%%%%%%%%%%%%%%%%%%%%%%%%%%%%%%%

\subsubsection{PCO Sub-Case 2B}
H-Momentum Assignment:
$$
\begin{matrix}\mathsf F_w(w):&+&+;&-&-&-;&+\\
\mathsf F_{\ol w}(\ol w):&+&+;&-&-&-;&+\\
A_\mu(z_0):&--&--;&0&0&0;&0\\
\phi^1(z_1):&0&--;&++&0&0;&0\\
\phi^2(z_2):&0&++;&0&++&0;&0\\
\phi^3(z_3):&0&0;&0&0&++;&--\end{matrix}
$$
This assignment pulls down a factor of $(\ol k_0)_0(\ol k_1)_{1}( k_2)_{\ol 1}$. H \& Ghost amplitude:
\begin{align*}
\mathcal A_{\psi}=&\frac{\vartheta_1(w+\ol w)\vartheta_1(z_0-z_1)}{\vartheta_1(w-z_0)\vartheta_1(w-z_1)\vartheta_1(-\ol w-z_0)\vartheta_1(-\ol w-z_1)\vartheta_1(z_0-z_2)\vartheta_1(z_1-z_2)}
\\&\vartheta_1(\theta_1/2-\theta_2/2+1/2)\vartheta_1(z_1-z_2+\theta_1/2-\theta_2/2-1/2)\\&\vartheta_1(w-\ol w-z_0-z_1-\theta_1/2-\theta_2/2+1/2)\vartheta_1(-z_0+z_2+\theta_1/2+\theta_2/2+1/2)
\end{align*}
In the case of the $\mathbb Z_4$ orbifold some simplifications occur:
\begin{align*}
    &\frac{\vartheta_1(w+\ol w)\vartheta_1(z_0-z_1)}{\vartheta_1(w-z_0)\vartheta_1(w-z_1)\vartheta_1(-\ol w-z_0)\vartheta_1(-\ol w-z_1)\vartheta_1(z_0-z_2)\vartheta_1(z_1-z_2)}
    \\&\vartheta_1(1/2)\vartheta_1(z_1-z_2-1/2)\vartheta_1(w-\ol w-z_0-z_1)\vartheta_1(-z_0+z_2+1)
\end{align*}

%%%%%%%%%%%%%%%%%%%%%%%%%%%%%%%%%%%%%%%%%%%%%%%%%%%%%%%%%%%%%%%%
%%%%%%%%%%%%%%%%%%%%%%%%%%%%%%%%%%%%%%%%%%%%%%%%%%%%%%%%%%%%%%%%
%%%%%%%%%%%%%%%%%%%%%%%%%%%%%%%%%%%%%%%%%%%%%%%%%%%%%%%%%%%%%%%%

\subsubsection{PCO Sub-Case 3A}
H-Momentum Assignment:
$$
\begin{matrix}\mathsf F_w(w):&+&+;&-&-&-;&+\\
\mathsf F_{\ol w}(\ol w):&+&+;&-&-&-;&+\\
A_\mu(z_0):&0&0;&0&0&0;&0\\
\phi^1(z_1):&--&0;&++&0&0;&0\\
\phi^2(z_2):&0&--;&0&++&0;&0\\
\phi^3(z_3):&0&0;&0&0&++;&--\end{matrix}
$$
This assignment pulls down a factor of $(\ol k_1)_{ 0}(\ol k_2)_{ 1}$ and introduces a $\partial Z^1(z_0)$ to the $X$-correlator. H \& Ghost amplitude:
\begin{align*}
\mathcal A_{\psi}=&\frac{\vartheta_1(w+\ol w)}{\vartheta_1(w-z_1)\vartheta_1(w-z_2)\vartheta_1(-\ol w-z_1)\vartheta_1(-\ol w-z_2)}
\\&\vartheta_1(z_1-z_2+\theta_1/2-\theta_2/2+1/2)\vartheta_1(\theta_1/2-\theta_2/2-1/2)\\&\vartheta_1(w-\ol w-z_1-z_2-\theta_1/2-\theta_2/2+1/2)\vartheta_1(\theta_1/2+\theta_2/2+1/2)
\end{align*}
In the case of the $\mathbb Z_4$ orbifold some simplifications occur:
\begin{align*}
    &\frac{\vartheta_1(w+\ol w)}{\vartheta_1(w-z_1)\vartheta_1(w-z_2)\vartheta_1(-\ol w-z_1)\vartheta_1(-\ol w-z_2)}
    \\&\vartheta_1(z_1-z_2+1/2)\vartheta_1(-1/2)\vartheta_1(w-\ol w-z_1-z_2)\vartheta_1(1)
\end{align*}
As $\vartheta_1(1)=0$, this contribution vanishes.
%%%%%%%%%%%%%%%%%%%%%%%%%%%%%%%%%%%%%%%%%%%%%%%%%%%%%%%%%%%%%%%%
%%%%%%%%%%%%%%%%%%%%%%%%%%%%%%%%%%%%%%%%%%%%%%%%%%%%%%%%%%%%%%%%
%%%%%%%%%%%%%%%%%%%%%%%%%%%%%%%%%%%%%%%%%%%%%%%%%%%%%%%%%%%%%%%%

\subsubsection{PCO Sub-Case 3B}
H-Momentum Assignment:
$$
\begin{matrix}\mathsf F_w(w):&+&+;&-&-&-;&+\\
\mathsf F_{\ol w}(\ol w):&+&+;&-&-&-;&+\\
A_\mu(z_0):&0&0;&0&0&0;&0\\
\phi^1(z_1):&0&--;&++&0&0;&0\\
\phi^2(z_2):&--&0;&0&++&0;&0\\
\phi^3(z_3):&0&0;&0&0&++;&--\end{matrix}
$$
This assignment pulls down a factor of $(\ol k_1)_{ 1}(\ol k_2)_{0}$ and introduces a $\partial Z^1(z_0)$ to the $X$-correlator. H \& Ghost amplitude:
\begin{align*}
\mathcal A_{\psi}=&\frac{\vartheta_1(w+\ol w)}{\vartheta_1(w-z_1)\vartheta_1(w-z_2)\vartheta_1(-\ol w-z_1)\vartheta_1(-\ol w-z_2)}
\\&\vartheta_1(\theta_1/2-\theta_2/2+1/2)\vartheta_1(z_1-z_2+\theta_1/2-\theta_2/2-1/2)\\&\vartheta_1(w-\ol w-z_1-z_2-\theta_1/2-\theta_2/2+1/2)\vartheta_1(\theta_1/2+\theta_2/2+1/2)
\end{align*}
In the case of the $\mathbb Z_4$ orbifold some simplifications occur:
\begin{align*}
    &\frac{\vartheta_1(w+\ol w)}{\vartheta_1(w-z_1)\vartheta_1(w-z_2)\vartheta_1(-\ol w-z_1)\vartheta_1(-\ol w-z_2)}
    \\&\vartheta_1(1/2)\vartheta_1(z_1-z_2-1/2)\vartheta_1(w-\ol w-z_1-z_2)\vartheta_1(1)
\end{align*}
As $\vartheta_1(1)=0$, this contribution vanishes.

%%%%%%%%%%%%%%%%%%%%%%%%%%%%%%%%%%%%%%%%%%%%%%%%%%%%%%%%%%%%%%%%
%%%%%%%%%%%%%%%%%%%%%%%%%%%%%%%%%%%%%%%%%%%%%%%%%%%%%%%%%%%%%%%%
%%%%%%%%%%%%%%%%%%%%%%%%%%%%%%%%%%%%%%%%%%%%%%%%%%%%%%%%%%%%%%%%

\subsubsection{PCO Case 4}
H-Momentum Assignment:
$$
\begin{matrix}\mathsf F_w(w):&+&+;&-&-&-;&+\\
\mathsf F_{\ol w}(\ol w):&+&+;&-&-&-;&+\\
A_\mu(z_0):&++&--;&0&0&0;&0\\
\phi^1(z_1):&--&0;&++&0&0;&0\\
\phi^2(z_2):&--&0;&0&++&0;&0\\
\phi^3(z_3):&0&0;&0&0&++;&--\end{matrix}
$$
This assignment pulls down a factor of $( k_0)_{\ol 0}(\ol k_1)_{ 0}( \ol k_2)_{0}$. H \& Ghost amplitude:
\begin{align*}
\mathcal A_{\psi}=&\frac{\vartheta_1(w+\ol w)\vartheta_1(z_1-z_2)}{\vartheta_1(w-z_1)\vartheta_1(w-z_2)\vartheta_1(-\ol w-z_1)\vartheta_1(-\ol w-z_2)\vartheta_1(z_0-z_1)\vartheta_1(z_0-z_2)}
\\&\vartheta_1(z_0-z_2+\theta_1/2-\theta_2/2+1/2)\vartheta_1(-z_0+z_1+\theta_1/2-\theta_2/2-1/2)\\&\vartheta_1(w-\ol w-z_1-z_2-\theta_1/2-\theta_2/2+1/2)\vartheta_1(\theta_1/2+\theta_2/2+1/2)
\end{align*}
In the $\mathbb Z_4$ orbifold some simplifications occur:
\begin{align*}
    &\frac{\vartheta_1(w+\ol w)\vartheta_1(z_1-z_2)}{\vartheta_1(w-z_1)\vartheta_1(w-z_2)\vartheta_1(-\ol w-z_1)\vartheta_1(-\ol w-z_2)\vartheta_1(z_0-z_1)\vartheta_1(z_0-z_2)}
   \\& \vartheta_1(z_0-z_2+1/2)\vartheta_1(-z_0+z_1-1/2)\vartheta_1(w-\ol w-z_1-z_2)\vartheta_1(1)
\end{align*}
As $\vartheta_1(1)=0$, this contribution vanishes.
%%%%%%%%%%%%%%%%%%%%%%%%%%%%%%%%%%%%%%%%%%%%%%%%%%%%%%%%%%%%%%%%
%%%%%%%%%%%%%%%%%%%%%%%%%%%%%%%%%%%%%%%%%%%%%%%%%%%%%%%%%%%%%%%%
%%%%%%%%%%%%%%%%%%%%%%%%%%%%%%%%%%%%%%%%%%%%%%%%%%%%%%%%%%%%%%%%

\section{A Numerical Miracle}\label{app:pi}
\renewcommand{\theequation}{C.\arabic{equation}}

This Appendix provides evidence for 
\begin{equation}
    \int d^2w\frac{\vartheta_1^\prime(0)\vartheta_1(w+\ol w)\vartheta_2(w-\ol w-z_2)\vartheta_2(z_{2})}{|\vartheta_2(w)|^2|\vartheta_1(w-z_2)|^2}=2\pi. \label{eq:miracle}
\end{equation}

The $\tau_2\rightarrow\infty$ limit of \eqref{eq:miracle} is straightforward but somewhat tedious to prove. The first step is applying equations \eqref{eq:theta1} \& \eqref{eq:theta2}:
\begin{equation*}
    \frac{\vartheta_1^\prime(0)\vartheta_1(w+\ol w)\vartheta_2(w-\ol w-z)\vartheta_2(z)}{|\vartheta_2(w)|^2|\vartheta_1(w-z)|^2}\overset{\tau_2\rightarrow\infty}{\longrightarrow}\pi\frac{\sin\big(\pi(w+\ol w)\big)\cos\big(\pi(w-\ol w-z)\big)\cos(\pi z)}{\cos(\pi w)\cos(\pi \ol w)\sin(\pi w^\prime)\sin(\pi \ol w^\prime)}.
\end{equation*}
In the above the notation $w^\prime\equiv w-z$ has been introduced. It is a non-trivial fact that
\begin{equation}
\frac{\sin(w+\ol w)\cos(w-\ol w-z)\cos(z)}{\cos(w)\cos(\ol w)\sin(w^\prime)\sin(\ol w^\prime)}=\tan w+\tan \ol w+\cot w^\prime+\cot\ol w^\prime.
\end{equation}
This can be shown by expressing the r.h.s. in terms of
$$
\tan w=\frac{\sin w}{\cos w},\quad \cot w^\prime=\frac{\cos w\cos z+\sin w\sin z}{\sin w\cos z-\cos w\sin z}\quad\&\quad\cot\ol w^\prime=\frac{\cos\ol w\cos z-\sin\ol w\sin z}{\sin \ol w\cos z+\cos\ol w\sin z}
$$
while the left hand side is decomposed similarly using $\ol z=-z$. Taking advantage of
\begin{align*}
\int dx\tan\big(\pi(x+iy)\big)&=-\frac1\pi(\log\circ\cos)\big(\pi(x+iy)\big),\\\int dx\cot\big(\pi(x+iy)\big)&=\frac1\pi(\log\circ\sin)\big(\pi(x+iy)\big)
\end{align*}
the real part of the integral gives
\begin{multline}
    \int dx\,d\hat y\dots=\\=\frac1\pi\int d\hat y\Big((\log\circ\cot)(w)+(\log\circ\cot)(\ol w)+(\log\circ\cot)(w^\prime)+(\log\circ\cot)(\ol w^\prime)\Big).
\end{multline}
Finally
\begin{equation}
\int_{-\tau_2/2-y}^{\tau_2/2-y} d\hat y (\log\circ\cot)(i\hat y)\overset{\tau_2\rightarrow\infty}{\longrightarrow}   \frac{\pi}4+iy,
\end{equation}
results in the claim. The additional factor of two comes from the implicit definition $d^2w=2dx\,dy$ also adopted by Polchinski \cite{Polchinski:1998rq,Polchinski:1998rr}. 

The $\tau_2\rightarrow0$ limit, on the other hand, is straightforward:
\begin{align}
    \int d^2w\bigg(\cdots\bigg)=&2\int d(\tau_2\omega)dx\frac{-i\vartheta_1^\prime(0)\vartheta_1\big(2i\textstyle{\frac x{\tau_2}}\big)}{\tau_2\big|\vartheta_1\big(i\textstyle{\frac x{\tau_2}-\omega+\nu_2}\big)\big|^2}\Bigg[\frac{\vartheta_4(2\omega-\nu_2)\vartheta_{4}(\nu_2)}{\vartheta_4(0)\big|\vartheta_4(i\textstyle{\frac{x}{\tau_2}}-\omega)\big|^2}\nonumber\\
    &\phantom{
        2\int d(\tau_2\omega)dx\Bigg[
    }\quad\quad\quad\times
    \frac{\exp\big(\pi\tau_2(2\omega-\nu_2)^2\big)\exp(\pi\tau_2\nu_2^2)}{\exp(2\pi\tau_2\omega^2)\exp\big(2\pi\tau_2(\nu_2-\omega)^2\big)}\Bigg]\label{eq:c1}\\
    \approx&2\int d\omega\, dx\frac{-i\vartheta_1^\prime(0)\vartheta_1\big(2i\textstyle{\frac x{\tau_2}}\big)}{\big|\vartheta_1\big(i\textstyle{\frac x{\tau_2}-\omega+\nu_2}\big)\big|^2}\label{eq:c2}\\
    \approx&2\int d\omega\, dx\frac{-i\pi\sin\big(2\pi i\textstyle{\frac x{\tau_2}}\big)}{\big|\sin\big(\pi i\textstyle{\frac x{\tau_2}-\pi\omega+\pi\nu_2}\big)\big|^2}\label{eq:c3}\\
    \approx&4\pi\int d\omega\,dx\frac{e^{2\pi x/\tau_2}}{\big|e^{\pi x/\tau_2}e^{i\pi(\omega-\nu_2)}\big|^2}=2\pi.\label{eq:c4}
\end{align}
In \eqref{eq:c1} $\re(w)=x,\,\im(w)=\tau_2 \omega$ and $\im(z_2)=\tau_2\nu_2$ were used. As $\vartheta_2(1/2)=0$, just dropping $\vartheta_4\big(i\frac x{\tau_2}-\omega\big)$ is somewhat dubious. However, the integrations around $w=z_2$ and $w=1/2$ are essentially identical, as (except for the $z_{12}$ dependence) \eqref{eq:amp_corr_fnl} is symmetric under $z_0\leftrightarrow z_2$. The integration around $w=z_2$ is (relatively) well behaved, as can be seen by inspection of \eqref{eq:c3} and \eqref{eq:c4}.

\begin{figure}[t]
    \centering
    \includegraphics[width=0.9\linewidth]{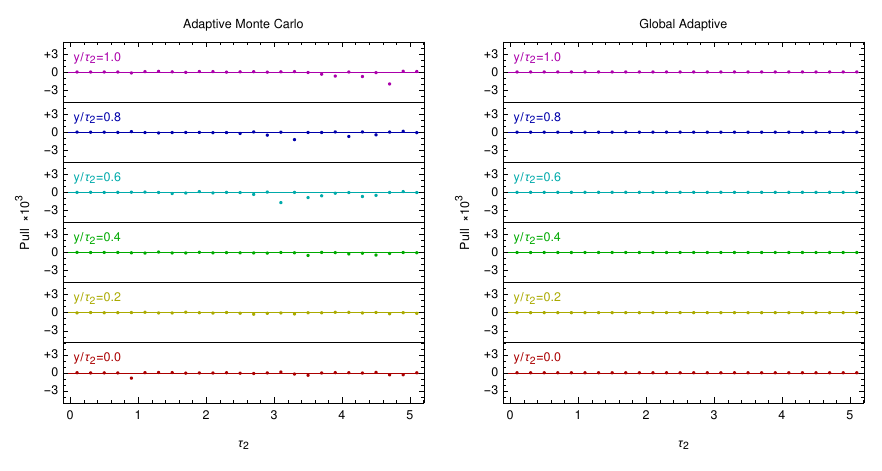}
    \caption{The above plot shows the relative normalised deviation from the value claimed in \eqref{eq:miracle} for different values of $\tau_2$ and $z=iy$ using a Monte-Carlo and a global adaptive method.}
    \label{fig:pi}
\end{figure}

For values $\tau_2\neq0,\infty$, \eqref{eq:miracle} is easily evaluated numerically, which is shown for various values of $z$ in Figure \ref{fig:pi}.

\section{CFT-Toolkit and Identities}\label{app:id}
\renewcommand{\theequation}{D.\arabic{equation}}
\subsection{Classical Contributions \& Conventions}
In this article, the empty disk in the $\theta$-sector is taken to be
$$
\mathcal A_{\theta}=\frac1{2N}\tr[\gamma_\theta]\cdot\tr[\gamma_\theta^\dagger]\int\frac{dt}{2t}\str\Big\{\theta\big(1+(-1)^F\big)q^{L_0}\Big\},\quad q=e^{-\pi t},\quad L_0=\ap(p^2+m^2).
$$
Direct computation then yields precisely \eqref{eq:A_N4}, \eqref{eq:A_N2} and \eqref{eq:A_N1}. The string tension is taken to be $(2\pi \ap)^{-1}$. Therefore, the mass of a string with length $L$ is given by
\be
 m^2=\frac{L^2}{4\pi^2\ap^2}\quad\Rightarrow\quad q^{\ap m^2}=\exp\bigg[-\frac{t}{4\pi}\frac{L^2}{\ap}\bigg].\label{eq:L2_mass_q}
\ee
This is precisely $\exp(-S_{cl})$. This can be seen by substituting \eqref{eq:sol_class} into the worldsheet action:
\begin{align}
    \frac1{2\pi\ap}\int d^2z G_{mn}\partial X^m\ol\partial X^n=&\frac1{2\pi\ap}\int d^2z \big(\partial Z\ol\partial \ol Z+\partial\ol Z\ol\partial Z\big)\nonumber\\
    =&\frac1{2\pi\ap}\int d^2z \,2\bigg[\frac{\ap\tilde T_2}{2U_2}\big|(n+x)+ U(m+y)\big|^2\bigg]\nonumber\\
    =&\frac{\tilde T_2}{\pi U_2}\big|(n+x)+ U(m+y)\big|^2\int_0^{1/2}dx\int_0^{t/2}dy\nonumber\\
    =&\frac{t\tilde T_2}{4\pi U_2}\big|(n+x)+ U(m+y)\big|^2\label{eq:class_int_deriv}
\end{align}
In the first equation \eqref{eq:Gzz} was used, the equation \eqref{eq:sol_class} was used to get the second line, the third line used $d^2z=2 dx\,dy$. Equations \eqref{eq:L2_mass_q} and \eqref{eq:class_int_deriv} agree, once numbers are plugged in (\eg $L=\sqrt{\ap}R_1$ and $n=1,\,m=x=y=0$).
\subsection{\texorpdfstring{$\vartheta$}{Theta}-Functions}\label{app:theta}
Theta functions are taken to be
\begin{align}
\vartheta_\ab(z,\tau)\equiv&\sum_{n\in\mathbb Z}\exp\big[i\pi(n+\alpha/2)^2\tau+2\pi i(n+\alpha/2)(z+\beta/2)\big]\\
=&\exp\big[i\pi\alpha^2\tau/4+\pi i\alpha(z+\beta/2)\big]\vartheta_{(00)}(z+\alpha\tau/2+\beta/2,\tau),\label{eq:theta_def}
\end{align}
in line with the conventions of \cite{Atick:1986rs,Polchinski:1998rq}, but having replaced $\alpha,\beta\leftrightarrow\alpha/2,\beta/2$. They enjoy the following expansions:
\begin{align}
    \vartheta_1(z,\tau)=\vartheta_{(11)}=&-2q^{1/4}\sum_{n=0}^\infty (-1)^nq^{n(n+1)}\sin\pi(2n+1)z\label{eq:theta1}\\
    \vartheta_2(z,\tau)=\vartheta_{(10)}=&2q^{1/4}\sum_{n=0}^\infty q^{n(n+1)}\cos\pi(2n+1)z\label{eq:theta2}\\
    \vartheta_3(z,\tau)=\vartheta_{(00)}=&1+2\sum_{n=1}^\infty q^{n^2}\cos2\pi nz\label{eq:theta3}\\
    \vartheta_4(z,\tau)=\vartheta_{(01)}=&1+2\sum_{n=1}^\infty (-1)^nq^{n^2}\cos2\pi nz\label{eq:theta4}
\end{align}
where $q=e^{\pi i\tau}$. The convention used throughout this article differs by a factor of $(-1)$ for $\vartheta_1$ compared to the \textit{Mathematica} implementation \texttt{EllipticTheta} and the conventions of \cite{Kiritsis:1997hj}. Additionally, \textit{Mathematica} differs by a factor of $\pi$ when it comes to the $z$ argument. Further representations are 
\begin{align}
    \vartheta_1(z,\tau)=&-2q^{1/4}\sin\pi z\prod_{m=1}^\infty(1-q^{2m})(1-e^{2\pi i z}q^{2m})(1-e^{-2\pi i z}q^{2m})\label{eq:theta1P},\\
    \vartheta_2(z,\tau)=&2q^{1/4}\cos\pi z\prod_{m=1}^\infty(1-q^{2m})(1+e^{2\pi i z}q^{2m})(1+e^{-2\pi i z}q^{2m})\label{eq:theta2P},\\
    \vartheta_3(z,\tau)=&\prod_{m=1}^\infty(1-q^{2m})(1+e^{2\pi i z}q^{2m-1})(1+e^{-2\pi i z}q^{2m-1})\label{eq:theta3P},\\
    \vartheta_4(z,\tau)=&\prod_{m=1}^\infty(1-q^{2m})(1-e^{2\pi i z}q^{2m-1})(1-e^{-2\pi i z}q^{2m-1})\label{eq:theta4P}.
\end{align}
The Dedekind $\eta$ function is given by
\begin{equation}
    \eta(\tau)=q^{1/12}\prod_{m=1}^\infty(1-q^{2m})=\bigg(\frac{\vartheta_1^\prime(0)}{-2\pi}\bigg)^{1/3}.
\end{equation}
The usual identities hold when shifting the argument by one or the modular parameter:
\begin{align}
    \vartheta_\ab(z\pm1,\tau)=&\exp(\pi i\alpha)\vartheta_\ab(z,\tau)\label{eq:th_1_shft}\\
    \vartheta_\ab(z\pm\tau,\tau)=&\exp\big[-i\pi(\tau+\beta)\mp2\pi i z\big]\vartheta_\ab(z,\tau)\label{eq:th_tau_shft}.
\end{align}
Using \eqref{eq:theta_def}, it is easy to show the following variants of \eqref{eq:th_1_shft}, \eqref{eq:th_tau_shft}:
\begin{align}
\vartheta\begin{bmatrix}\alpha\\\beta\end{bmatrix}(z\pm\tau/2)=\exp\big(-i\pi\tau/4\mp i\pi (z+\beta/2)\big)\vartheta\begin{bmatrix}\alpha+1\\\beta\end{bmatrix}(z,\tau)\label{eq:th_htau_shft},\\
\vartheta_1(z\pm 1/2,\tau)=\mp\vartheta_2(z,\tau)\quad\&\quad\vartheta_3(z\pm 1/2,\tau)=\vartheta_4(z,\tau)\label{eq:th_h_shft}.
\end{align}
The following identities are useful when performing spin sums: 
\begin{align}
    \sum_{(\alpha\beta)}\eta_{(\alpha\beta)}\prod_{i=1}^4\vartheta_{\alpha\beta}(z_i)=&-2\prod_{i=1}^4\vartheta_1\bigg(\sum_j(-1)^{\delta_{ij}}\frac{z_j}2\bigg)\label{eq:spin_sum},\\
\sum_\nu\delta_\nu\vartheta_\nu^{-1}\Big(\sum_{i=1}^5 z_i\Big)\prod_{i=1}^5\vartheta_\nu(z_i)=&-2\vartheta_1^{-1}\Big(2\sum_{i=1}^5z_i\Big)\prod_{j=1}^5\vartheta_1\Big(\sum_{i\neq j}z_j\Big)\label{eq:sen_atick},
\end{align}
with $\delta_1=\delta_3=1$, $\delta_2=\delta_4=-1$ and $\eta_\ab=(-1)^{\alpha+\beta+\alpha\beta}$. For investigating $\tau\rightarrow0$ limits the following formulas are useful:
\begin{align}
    \vartheta_1(z/\tau,-1/\tau)=&-i\sqrt{-i\tau}\exp(\pi iz^2/\tau)\vartheta_1(z,\tau)\label{eq:th_t_to_l_1}\\
    \vartheta_2(z/\tau,-1/\tau)=&\phantom{-i}\sqrt{-i\tau}\exp(\pi iz^2/\tau)\vartheta_4(z,\tau)\label{eq:th_t_to_l_2}\\
    \vartheta_3(z/\tau,-1/\tau)=&\phantom{-i}\sqrt{-i\tau}\exp(\pi iz^2/\tau)\vartheta_3(z,\tau)\label{eq:th_t_to_l_3}\\
    \vartheta_4(z/\tau,-1/\tau)=&\phantom{-i}\sqrt{-i\tau}\exp(\pi iz^2/\tau)\vartheta_2(z,\tau)\label{eq:th_t_to_l_4}
\end{align}
The equivalent expression for the Dedekind function is
\be
\eta(-1/\tau)=\sqrt{-i\tau}\eta(\tau)\label{eq:eta_t_to_l}.
\ee
\subsection{Poisson Resummations}
\subsubsection{General Formulas}
This appendix proves some useful Poisson resummation formulas, although they are of course well known. The prototypical example is
\be
\sum_{n=-\infty}^\infty e^{-\pi n^2t}=\frac1{\sqrt t}\sum_{k=-\infty}^\infty e^{-\pi k^2/t},\label{eq:poisson_basic}
\ee
which can be proven by Fourier transforming the summand. From it new identities can be derived. As an example, the relation
\be
\sum_{n=-\infty}^\infty n^2e^{-\pi n^2t}=\frac1{\sqrt t}\sum_{k=-\infty}^\infty\bigg(\frac1{2\pi t}-\frac{k^2}{t^2}\bigg)e^{-\pi k^2/t}
\ee
follows from \eqref{eq:poisson_basic} by using a variant of Feynman's trick:
\be
\sum_{n=-\infty}^\infty n^2e^{-\pi n^2t}=-\frac1\pi\frac{d}{dt}\sum_{n=-\infty}^\infty e^{-\pi n^2t}.
\ee
The case of physical interest is
\begin{multline}
\sum_{n,m}\exp\Big\{-\pi\,t\big|(n+x)+\ol U(m+y)\big|^2\Big\}=\\=\frac1{tU_2}\sum_{\ell,k}e^{-2\pi ixk}e^{-2\pi iy\ell}\exp\bigg\{-\frac\pi{U_2^2t}\big|\ell +kU\big|^2\bigg\}.\label{eq:poisson_master}
\end{multline}
\textit{Proof:} It is convenient to first rewrite the modulus squared in terms of real objects:
$$
\big|(n+x)+U(m+y)\big|^2=\big((n+x+U_1(m+y))^2+U_2^2(m+y)^2\big).
$$
Rewriting $\exp(2\pi ink)$ as 
$$
\exp(2\pi ink)=\exp\Big[2\pi ik\big(n+x+U_1(m+y)\big)\Big]\exp\Big[-2\pi ik\big(x+U_1(m+y))\big)\Big]
$$
allows for a convenient change of variable $\tilde n\equiv n+x+U_1(m+y)$:
\begin{align}
  \int_{-\infty}^\infty dn\,e^{2\pi ink}  \exp\big\{-\pi\,t|\dots|^2\big\}=&\int_{-\infty}^\infty d\tilde n\,e^{2\pi i\tilde n k}e^{-\pi\tilde n^2t}\Big(\dots\Big)\nonumber\\
  =&\frac1{\sqrt t}e^{-\pi k^2/t}e^{-\pi U_2^2(m+y)^2 t}e^{-2\pi ik\big(x+U_2(m+y)\big)}\nonumber\\
  =&\frac{e^{-2\pi ikx}}{\sqrt t}e^{-\pi k^2/t}e^{-\pi k^2\frac{U_1^2}{tU_2^2}}e^{-\pi t U_2^2\big((m+y)+ik\frac{U_1}{tU_2^2}\big)^2}.\label{eq:int1}
\end{align}
The second Poisson resummation is now performed similarly to the first one, by first rewriting 
$$
\exp(2\pi i ml)=\exp\bigg[2\pi il\Big((m+y)+ik\frac{U_1}{tU_2^2}\Big)\bigg]\exp\bigg[-2\pi il\Big(y+ik\frac{U_1}{tU_2^2}\Big)\bigg]
$$
and subsequently setting
$$
\tilde m =m+y+ik\frac{U_1}{tU_2^2}.
$$
Thus
\begin{align}
\int_{-\infty}^\infty dm\,e^{2\pi iml}e^{-\pi t U_2^2\big((m+y)+ik\frac{U_1}{tU_2^2}\big)^2}=&e^{-2\pi il\big(y+ik\frac{U_1}{tU_2^2}\big)}\int_{-\infty}^\infty d\tilde m\,e^{2\pi i\tilde ml}e^{-\pi t U_2^2\tilde m^2}\nonumber\\
=&e^{-2\pi ily }e^{2\pi k\frac{U_1}{tU_2^2}}{e^{-\pi \frac{l^2}{ tU_2^2}}}\big({U_2\sqrt t}\big)^{-1}.\label{eq:int2}
\end{align}
Combining \eqref{eq:int1} and \eqref{eq:int2} yields \eqref{eq:poisson_master}.
\subsubsection{Applications}\label{app:poisson_apli}
Writing 
$$
\exp\bigg[-\frac t{4\pi}\frac{\tilde T_2}{U_2}\big|(n+x)+U(m+y)\big|^2\bigg]=\exp\bigg[-\pi t^\prime\big|(n+x)+U(m+y)\big|^2\bigg],\quad t^\prime\equiv\frac{t \tilde T_2}{4\pi^2U_2},
$$
allows direct application of \eqref{eq:poisson_master}. Then
\begin{align}
    \partial_U\sum_{m,n}\exp\big\{\dots\big\}=&-
    \frac{i\pi}{t^{\prime2}U_2^4}\sum_{k,\ell}e^{-2\pi ixk}e^{-2\pi iy\ell}\exp\bigg\{-\frac\pi{U_2^2t^\prime}\big|\ell +kU\big|^2\bigg\}\nonumber\\
    &\times\bigg(-\frac{t^\prime U_2^2}{2\pi}+(\ell+k U_1)(\ell+\ol U k)\bigg).
\end{align}
Similarly:
\begin{align}
    \partial_{t^\prime}\sum_{m,n}\big\{\dots\big\}=&
    \frac1{t^{\prime2}U_2}\sum_{k,\ell}e^{-2\pi ixk}e^{-2\pi iy\ell}\exp\bigg\{-\frac\pi{U_2^2t^\prime}\big|\ell +kU\big|^2\bigg\}\nonumber\\
    &\times\bigg(\pi\frac{\big|\ell +kU\big|^2}{t^{\prime}U_2^2}-1\bigg).
\end{align}
\bibliographystyle{JHEP}
\bibliography{ref}

\end{document}